\documentclass[a4paper,11pt]{article}
\pdfoutput=1
\usepackage{jheppub}
\usepackage{booktabs}
\usepackage{array}
\hypersetup{pdftitle={Strong coupling and renormalizability of massless spin-2 theories with non-derivative self-interactions},pdfauthor={Hiroki Matsui},pdfkeywords={Classical Theories of Gravity, Scattering Amplitudes, Models of Quantum Gravity}}
\newcommand{\LFP}{\mathcal L_{\rm FP}}
\newcommand{\dd}{\partial}
\newcommand{\tb}[1]{[h^{#1}]}
\newcommand{\Vr}{\widehat V}

\title{Strong coupling and renormalizability of massless spin-2 theories with non-derivative self-interactions}

\author[a,b]{Hiroki Matsui}

\affiliation[a]{Osaka Central Advanced Mathematical Institute (OCAMI), Osaka Metropolitan University,\\
3-3-138 Sugimoto, Sumiyoshi-ku, Osaka 558-8585, Japan}
\affiliation[b]{TRIP Headquarters, RIKEN, 
2-1 Hirosawa, Wako, Saitama 351-0198, Japan}

\emailAdd{hiroki.matsui@yukawa.kyoto-u.ac.jp}

\abstract{We investigate whether non-derivative self-interactions of a massless spin-2 field in four-dimensional Minkowski spacetime can yield a unitary, power-counting renormalizable theory free of strong coupling around the vacuum.
With the Fierz--Pauli kinetic term, potentials that depend only on the trace of the field leave the graviton free.
At generic field configurations arbitrarily close to the vacuum, pseudo-linear potentials increase the number of degrees of freedom from two to five, and all other potentials to six.
This strong coupling arises because modes that are pure gauge in the vacuum acquire kinetic terms whose coefficients vanish there.
Non-degenerate kinetic terms without gauge symmetry avoid the strong coupling and make potentials of degree at most four power-counting renormalizable, but the space of states is then indefinite.
Requiring the graviton to remain massless and the unphysical states to decouple through one loop then leaves only theories in which gravitons do not scatter.
Mixed first- and second-class constraints, auxiliary fields, couplings to matter and deformations of the gauge symmetry do not change these conclusions in the cases that we examine.}


\begin{document}
\let\originaltableofcontents\tableofcontents
\renewcommand{\tableofcontents}{\begingroup\renewcommand{\baselinestretch}{1.0}\normalsize\originaltableofcontents\endgroup}
\maketitle
\flushbottom

\section{Introduction}

General relativity, viewed as a quantum theory of a massless spin-2 particle on flat space, is perturbatively non-renormalizable in four dimensions, where its coupling has mass dimension $-1$ \cite{Goroff:1985th}.
Although renormalizability can be restored by adding terms quadratic in the curvature, this comes at the price of a state of negative norm \cite{Stelle:1976gc}.
Moreover, gauge invariance strongly constrains the self-interactions of a massless spin-2 field.
In particular, the linearized diffeomorphisms of the free Fierz--Pauli theory \cite{Fierz:1939ix} can be extended to an interacting theory if the gauge transformations are allowed to depend on the field.
For a single symmetric tensor, a local, Poincar\'e-invariant deformation that preserves this gauge symmetry and has at most two derivatives gives the cubic self-interaction of Einstein gravity.
Apart from a cosmological term, the result is unique up to the overall coupling, field redefinitions and total derivatives \cite{Boulanger:2000rq}.
Related results follow from the Lorentz invariance of the S-matrix \cite{Weinberg:1964ew,Weinberg:1965rz} and from the consistency of nonlinear spin-2 theories \cite{Deser:1969wk,Wald:1986bj}.

A different starting point is to give up this gauge invariance at the level of the interactions and to add a potential, i.e. self-interactions without derivatives, to the Fierz--Pauli kinetic term.
In four dimensions, the cubic and quartic terms of a potential have couplings of mass dimension one and zero, respectively, so that the theory looks renormalizable by dimensional analysis.

For a massive spin-2 field, such potentials have long been studied, and it is known that a generic potential leads to a sixth, ghostlike degree of freedom, the Boulware--Deser ghost \cite{Boulware:1972yco}.
Using a helicity decomposition, the authors of ref.~\cite{Folkerts:2011ev} found a two-parameter family of ghost-free cubic interactions whose derivative structure differs from that of general relativity.
With the Fierz--Pauli kinetic term, the potentials built from the pseudo-linear terms, which are the elementary symmetric polynomials of the eigenvalues of the field, preserve the constraints that eliminate the Boulware--Deser ghost \cite{Hinterbichler:2013eza}.
With the Einstein--Hilbert kinetic term, the corresponding ghost-free potentials are those of de Rham, Gabadadze and Tolley (dRGT) \cite{deRham:2010ik,deRham:2010kj,Hassan:2011hr}.
A toy model of a massive spin-2 field with the pseudo-linear terms was proposed in ref.~\cite{Ohara:2014vua}.
Its couplings have non-negative mass dimension, but the longitudinal projectors give terms in the propagator that grow as $k^2$ at large momentum, obstructing ordinary power counting \cite{Ohara:2014vua,Ohara:2014yta}.
With the coupling to a vector field proposed in ref.~\cite{Ohara:2014vua}, the propagator of the spin-2 field decays as $1/k^2$, at the price of a ghost.
The stability of the vacua of the theory without the vector field was analysed in ref.~\cite{Ohara:2014yta}.
Furthermore, a potential for a symmetric tensor field with the Fierz--Pauli kinetic term appears in models of spontaneous Lorentz violation \cite{Kostelecky:2009zr}, in which the vacuum is not Lorentz invariant.

A motivation for considering a strictly massless spin-2 field comes from the ultraviolet behaviour of massive spin-2 theories.
The longitudinal polarizations of a massive spin-2 particle, i.e. those of helicity $0$ and $\pm1$, grow with the energy $E$ as $E^2$ and $E$, respectively.
This leads to rapidly growing tree-level amplitudes even when the couplings have non-negative mass dimension.
For a single massive spin-2 particle in four dimensions at fixed scattering angle, Lorentz invariance, locality, crossing symmetry and tree-level unitarity imply that the four-point amplitudes cannot all grow more slowly than $E^6$ unless they vanish \cite{Bonifacio:2018vzv}.
Both dRGT and pseudo-linear massive gravity saturate this bound \cite{Bonifacio:2018vzv}.
Adding a finite number of healthy scalars and vectors as exchanged particles does not improve it \cite{Bonifacio:2019mgk}.
In the free massless theory, on the other hand, only the two states of helicity $\pm2$ propagate.
Can one then avoid the obstruction associated with the longitudinal polarizations by starting directly from a massless spin-2 field while retaining non-derivative interactions with couplings of non-negative mass dimension?

However, the massless theory has a difficulty of its own.
For a massive spin-2 field, the challenge is to eliminate the sixth degree of freedom while retaining the five physical polarizations.
For a massless spin-2 field, the corresponding challenge is to keep only the two physical polarizations of the graviton in the presence of interactions.
Cubic and higher-order terms of a potential leave the quadratic action at the vacuum unchanged.
Away from the vacuum, however, the Hessian of the potential can give kinetic terms to the modes that are pure gauge in the quadratic theory.
Since these kinetic terms vanish as the field tends to zero, the elimination of the constraints can become singular in this limit.
We use \emph{strong coupling around the vacuum} to mean that the number of local degrees of freedom on arbitrarily weak solutions differs from that of the quadratic theory in the vacuum.
The kinetic terms of the gauge modes help diagnose this effect, but the count requires a constraint analysis.
This criterion assigns no scattering scale and implies no general statement about hyperbolicity.

In this paper, we investigate whether this strong coupling can be avoided and a renormalizable interacting theory can be obtained without higher derivatives.
To this end, we consider tuning the potential, modifying the Fierz--Pauli kinetic term, mixing first- and second-class constraints, introducing auxiliary fields and multipliers, and deforming the gauge symmetry.
We assume Lorentz invariance of the action and of the vacuum, locality and a finite number of fields.
In our search for renormalizable interactions, we restrict each term to at most two derivatives and the couplings to non-negative mass dimension.

We require the following four properties.
First, there should be no strong coupling around the vacuum, i.e. the number of local degrees of freedom on all sufficiently weak solutions should agree with that in the vacuum.
We count local degrees of freedom at regular points of the constraint surface, excluding spatial zero modes.
By arbitrarily weak solutions, we mean a family for which the field and its first derivatives can be made arbitrarily small on an open spacetime region, which may depend on the solution.
We specify separately where decay at spatial infinity leads to a stronger conclusion.
Second, the theory should be renormalizable by power counting after reduction of non-dynamical variables and any admissible gauge fixing.
That is, the vertex couplings must have non-negative mass dimension, and the propagators of the fields entering the vertices must fall at least as fast as $1/k^2$ at large Euclidean momentum.
Third, the theory should be unitary, i.e. physical states must have positive norm and the interactions must preserve the physical state space, including any quotient by null states.
Fourth, the graviton should interact, since a free graviton satisfies the other three requirements trivially.
Our purpose is to clarify precisely where each construction fails.

Our main results are as follows.

(i) \emph{Constraints and weak solutions.}
For the Fierz--Pauli kinetic term, we classify analytic potentials that preserve the Lorentz-invariant vacuum and the massless spin-2 spectrum of the quadratic theory (section~\ref{sec:pot}).
Potentials that depend only on the trace leave the graviton free.
For every nonzero pseudo-linear potential, including the purely quartic one, we construct weak local solutions with five degrees of freedom.
For every remaining potential, we construct weak local solutions with six degrees of freedom and an indefinite kinetic energy.
For potentials of degree at most four, we also prescribe two crossed waves, in the spatial transverse traceless form, as the entire first-order field and ask whether they can be continued order by order.
The field equations obstruct this continuation at seventh order or earlier, except for two families that admit free waves.

(ii) \emph{Perturbative unitarity.}
Modifying the kinetic term can give all ten components propagators that decay as $1/k^2$, so that potentials of degree at most four are renormalizable by power counting, but the space of states is then indefinite.
In section~\ref{sec:gf}, we test whether the interactions preserve the physical helicities.
For the single-tensor theories considered there, requiring the transverse null states to decouple and the graviton to keep a regular massless pole through one loop leaves only potentials for which gravitons do not scatter.

(iii) \emph{Constraints, extra fields and symmetries.}
We examine mixed first- and second-class constraints and auxiliary fields in section~\ref{sec:mixed}, couplings to matter in section~\ref{sec:gf} and local deformations of the gauge transformations in section~\ref{sec:gauge}.
For the kinetic terms that are invariant under transverse diffeomorphisms (TDiff) and have a dynamical trace, we find seven degrees of freedom on weak local solutions for every potential in our class that is not a function of the trace.
None of the constructions examined satisfies all four requirements.
We also find that, for a nonzero quadratic trace term, a single reduced potential, obtained by eliminating the trace, governs both the wave expansion and the invariance of the potential under deformed TDiff.

Our analysis builds on the little-group arguments of refs.~\cite{Weinberg:1964ev,vanderBij:1981ym}, the classification of the quadratic actions of a symmetric tensor field \cite{VanNieuwenhuizen:1973fi,Alvarez:2006uu,Naruko:2018akp}, and the canonical analysis of potentials in massive spin-2 theories \cite{Boulware:1972yco,Hinterbichler:2013eza}.
Comelli, Nesti and Pilo \cite{Comelli:2014classification} classified non-derivative deformations of Einstein gravity with unbroken spatial rotations by their nonlinear constraint count and compared it with perturbations about symmetric backgrounds.
In contrast, we keep the kinetic term quadratic and impose Lorentz invariance.
The pseudo-linear interactions of exclusively massless fields in ref.~\cite{Bonifacio:2018pseudolinear} preserve the linear gauge symmetry up to a total derivative and occur in dimensions above four.
Here, we allow a potential to break that symmetry in four dimensions and compare the local constraint count with the order at which prescribed waves cease to solve the perturbative equations.
Our approach also complements the on-shell studies of refs.~\cite{Benincasa:2007xk,McGady:2013sga}, which constrain the interactions of massless particles through the consistency of four-point amplitudes constructed from three-point amplitudes.
Working directly with the action, we retain independent contact interactions and examine whether a consistent perturbative S-matrix exists in the first place, by testing the decoupling of unphysical states at tree level and at one loop.

The rest of the present paper is organized as follows.
In section~\ref{sec:fp}, we fix the notation and recall the role of the little group.
In section~\ref{sec:pot}, we consider pure potentials, and in section~\ref{sec:mixed}, mixed constraints and auxiliary fields.
In section~\ref{sec:gf}, we discuss modified kinetic terms and couplings to matter.
In section~\ref{sec:gauge}, we investigate whether a deformed gauge symmetry can protect a potential.
In section~\ref{sec:actions}, we compare three representative actions.
Section~\ref{sec:disc} is devoted to a discussion of the limitations of our results and of what remains possible.
Appendix~\ref{app:weak} constructs the weak solutions with six and five degrees of freedom.
Appendix~\ref{app:dirac} gives the method used to check the quadratic constraint counts in table~\ref{tab:quad}.
Appendix~\ref{app:rg} gives the one-loop renormalization of a family of modified Fierz--Pauli theories.

\section{Fierz--Pauli theory}\label{sec:fp}

In this section, we fix the notation and briefly review the role of the little group.

\subsection{Action}

Throughout this paper, we use the metric $\eta_{\mu\nu}={\rm diag}(-1,1,1,1)$.
The field $h_{\mu\nu}$ is a symmetric tensor of mass dimension one. We write $h=h^\mu{}_\mu$ for its trace and $\tb{n}$ for the trace of the $n$-th power of $h^\mu{}_\nu$ for $n\ge2$. For example, $\tb{2}=h_{\mu\nu}h^{\mu\nu}$, whereas $h^2$ is the square of the trace.
The massless Fierz--Pauli Lagrangian is given by
\begin{equation}\label{eq:LFP}
\LFP=-\tfrac12\dd_\lambda h_{\mu\nu}\dd^\lambda h^{\mu\nu}+\dd^\mu h_{\mu\nu}\dd_\lambda h^{\lambda\nu}-\dd^\mu h_{\mu\nu}\dd^\nu h+\tfrac12\dd_\mu h\,\dd^\mu h ,
\end{equation}
which is invariant under $\delta h_{\mu\nu}=\dd_\mu\xi_\nu+\dd_\nu\xi_\mu$.
The transformations with $\dd\!\cdot\!\xi=0$ are the linearized transverse diffeomorphisms (TDiff).
The general Lorentz-invariant kinetic term with two derivatives, which we call the modified Fierz--Pauli kinetic term, is written as
\begin{equation}\label{eq:Lkin}
\mathcal L_{\rm kin}(\beta,a,b)=-\tfrac12\dd_\lambda h_{\mu\nu}\dd^\lambda h^{\mu\nu}+\beta\,\dd^\mu h_{\mu\nu}\dd_\lambda h^{\lambda\nu}-a\,\dd^\mu h_{\mu\nu}\dd^\nu h+\tfrac b2\,\dd_\mu h\,\dd^\mu h ,
\end{equation}
with $\LFP=\mathcal L_{\rm kin}(1,1,1)$.
The kinetic term \eqref{eq:Lkin} is invariant under TDiff if and only if $\beta=1$, while $a$ and $b$ affect only the spin-0 components of the field (section~\ref{sec:genkin}).
In this paper, we consider the following Lagrangian:
\begin{equation}\label{eq:L}
\mathcal L=\mathcal L_{\rm kin}(\beta,a,b)-V(h_{\mu\nu})+\mathcal L_{\rm aux}[h_{\mu\nu},\Phi],
\end{equation}
where $\Phi$ stands for auxiliary fields.
The kinetic term is chosen differently in the following sections, since each of them tests a different way of avoiding the strong coupling.
Sections~\ref{sec:pot} and \ref{sec:mixed} focus on the Fierz--Pauli kinetic term, $\beta=a=b=1$, and on the effects of potentials and auxiliary fields.
Section~\ref{sec:quad} also varies $\beta$, $a$ and $b$ to examine other constraint structures.
Section~\ref{sec:gf} tests the decoupling of unphysical states when $\beta\neq1$ and $D_0\neq0$, with $D_0$ defined in \eqref{eq:D0R}.
These two conditions ensure that the two-derivative kinetic operator is invertible at generic momentum.
In section~\ref{sec:gauge}, we consider mainly the kinetic terms with $\beta=1$, since a deformation of the gauge symmetry requires a gauge symmetry of the free theory.

We consider potentials that are stationary at the origin and keep the spin-2 sector massless there.
Up to an additive constant, the general Lorentz-invariant potential of this kind with couplings of non-negative mass dimension is
\begin{equation}\label{eq:V}
V=\tfrac u2h^2+a_1h^3+a_2h\tb{2}+a_3\tb{3}+b_1h^4+b_2h^2\tb{2}+b_3\tb{2}^2+b_4h\tb{3}+b_5\tb{4},
\end{equation}
with $[u]=2$, $[a_i]=1$ and $[b_i]=0$. The $u$ term preserves TDiff.
Two families play a special role, namely the functions of the trace, $V=U(h)$, and the pseudo-linear potentials, which are linear combinations of the elementary symmetric polynomials $e_n$ of the eigenvalues of $h^\mu{}_\nu$ \cite{Hinterbichler:2013eza}.
Since $e_2=\tfrac12(h^2-\tb{2})$ is the Fierz--Pauli mass term, the pseudo-linear terms contained in \eqref{eq:V} are $e_3=\tfrac16(h^3-3h\tb{2}+2\tb{3})$ and $e_4=\det h^\mu{}_\nu=\tfrac1{24}(h^4-6h^2\tb{2}+3\tb{2}^2+8h\tb{3}-6\tb{4})$.

We count the degrees of freedom by the Dirac procedure \cite{Henneaux:1992ig}.
For a system with $N$ field components, $F$ first-class and $S$ second-class constraints, the number of degrees of freedom is given by $N-F-S/2$, and hereafter we denote the numbers of constraints by $(F,S)$.
The Lagrangian \eqref{eq:LFP} has $(8,0)$ and two degrees of freedom, while adding the $u$ term with $u\neq0$ gives $(7,2)$ and again two degrees of freedom.

\subsection{Helicities}\label{sec:hel}

We next recall why the polarization tensor of a massless graviton is defined only up to a redundancy.
A massless particle of helicity $\pm2$ and momentum $k$ has the polarization $\varepsilon^{(\pm)}_{\mu\nu}=e^\pm_\mu e^\pm_\nu$ with $k\!\cdot\!e^\pm=0=e^\pm\!\cdot\!e^\pm$.
The elements of the little group that act as translations move the polarization vectors along the momentum, $e^\pm\to e^\pm+c\,k$, so that we have
\begin{equation}\label{eq:null}
\varepsilon^{(\pm)}\ \to\ \varepsilon^{(\pm)}+c\,(k\,e^\pm+e^\pm k)+c^2\,k\,k .
\end{equation}
Suppose that $h_{\mu\nu}$ were a tensor operator on a positive-definite space of states on which the Poincar\'e group acts unitarily. Its matrix element between the vacuum and the one-particle state, which is proportional to $\varepsilon_{\mu\nu}$, would then have to be invariant, in contradiction with \eqref{eq:null}.
A covariant description must therefore identify polarization tensors that differ by these shifts.
For both helicities together, these shifts span precisely $k_\mu\zeta_\nu+\zeta_\mu k_\nu$ with $k\!\cdot\!\zeta=0$, which is the on-shell form of TDiff \cite{Weinberg:1964ev,vanderBij:1981ym}.
Within the class of quadratic tensor actions \eqref{eq:Lkin}, TDiff is the minimal symmetry compatible with a healthy massless spin-2 spectrum \cite{Alvarez:2006uu}.

The same statement can be expressed in terms of amplitudes. If the physical states form a positive-definite space that is preserved by the S-matrix, an amplitude $\mathcal M^{\mu\nu}\varepsilon_{\mu\nu}$ with an external graviton cannot depend on the representative of the polarization, so that we have
\begin{equation}\label{eq:ward}
k_\mu\mathcal M^{\mu\nu}\zeta_\nu=0\qquad\text{for all }\zeta\text{ with }k\!\cdot\!\zeta=0,
\end{equation}
when the other external states are physical.

An unbroken, anomaly-free TDiff gauge symmetry guarantees \eqref{eq:ward} for physical amplitudes.
Without such a symmetry, we must test this condition directly, as we do in section~\ref{sec:gf}.
Moreover, the little-group argument fixes only the on-shell equivalence of polarizations, not the constraints that implement it off shell, especially in the presence of auxiliary fields or an indefinite space of states.
We therefore analyse the constraints of the actions in sections~\ref{sec:pot} and \ref{sec:mixed}.

\section{Potential interactions and strong coupling}\label{sec:pot}

In this section, we consider the Fierz--Pauli kinetic term with a potential and without auxiliary fields, i.e. $\mathcal L_{\rm aux}=0$.
The action is given by
\begin{equation}
S=\int d^4x\,\bigl[\LFP-V(h_{\mu\nu})\bigr].
\end{equation}
We assume that the potential is a Lorentz-invariant analytic function of $h_{\mu\nu}$ near the origin, i.e. a convergent power series in $h$, $\tb{2}$, $\tb{3}$ and $\tb{4}$. It contains no constant or linear terms, and its quadratic part is $\tfrac u2h^2$.
Although the polynomial \eqref{eq:V} is the case of interest for renormalizability, the larger class is needed in section~\ref{sec:aux}.

Varying the action with respect to $h_{\mu\nu}$ and neglecting boundary terms, we obtain
\begin{equation}
\delta S=\int d^4x\,\biggl(\frac{\delta S_{\rm FP}}{\delta h_{\mu\nu}}-\frac{\dd V}{\dd h_{\mu\nu}}\biggr)\delta h_{\mu\nu},
\end{equation}
where $S_{\rm FP}=\int d^4x\,\LFP$.
With $\mathcal E^{\mu\nu}=\delta S_{\rm FP}/\delta h_{\mu\nu}$ and the source $J^{\mu\nu}=\dd V/\dd h_{\mu\nu}$, the field equations read $\mathcal E^{\mu\nu}=J^{\mu\nu}$.
Since the gauge invariance of $S_{\rm FP}$ implies the identity $\dd_\mu\mathcal E^{\mu\nu}=0$, every solution satisfies
\begin{equation}\label{eq:bianchi}
\dd_\mu J^{\mu\nu}=0,\qquad J^{\mu\nu}=\frac{\dd V}{\dd h_{\mu\nu}} .
\end{equation}
In the free Fierz--Pauli theory, $J^{\mu\nu}$ vanishes identically, and hence \eqref{eq:bianchi} places no restriction on the field.
In the presence of a potential, however, $J^{\mu\nu}$ is a function of the field itself, and \eqref{eq:bianchi} becomes four conditions on the field.
Since the potential contains no derivatives, they can be written as
\begin{equation}
\frac{\partial^2 V}
{\partial h_{\mu\nu}\partial h_{\rho\sigma}}
\partial_\mu h_{\rho\sigma}=0.
\end{equation}
Thus, we obtain four first-order differential equations whose coefficients are determined entirely by the Hessian of the potential.
In particular, if the potential starts at cubic order, these equations are absent at linear order around the vacuum, although they can become non-trivial on arbitrarily weak backgrounds.
The same Hessian determines the quadratic form along the gauge directions of the Fierz--Pauli kinetic term.
These four conditions and this Hessian play a central role throughout this section.

This section is organized as follows.
In section~\ref{sec:Z}, we examine the rank of this quadratic form in the vacuum and on weak backgrounds.
In section~\ref{sec:class}, we show by means of the canonical analysis that six degrees of freedom are present wherever the matrix of second derivatives of $V$ with respect to $h_{0\mu}$ is invertible, and that only two families of potentials avoid this at all configurations.
In section~\ref{sec:trace}, we examine these two exceptional families.
In section~\ref{sec:six}, we show that, for every other potential, six degrees of freedom with indefinite kinetic energy are present on weak solutions.
In section~\ref{sec:wave}, we test whether arbitrary spatial transverse traceless waves can be continued as formal power series for a potential of degree at most four.
The results are summarized in table~\ref{tab:fam} at the end of this section.

\subsection{Kinetic terms of the gauge modes}\label{sec:Z}

We first restrict the action to the gauge directions of the Fierz--Pauli kinetic term.
This gives a simple test for a change in rank before imposing the constraints.
Since \eqref{eq:LFP} is gauge invariant, the shift $h_{\mu\nu}=\bar h_{\mu\nu}+\dd_\mu\xi_\nu+\dd_\nu\xi_\mu$ of a configuration $\bar h_{\mu\nu}$ changes $\LFP-V$, up to a total derivative, by
\begin{equation}
\mathcal L_\xi=V(\bar h_{\mu\nu})-V(\bar h_{\mu\nu}+\dd_\mu\xi_\nu+\dd_\nu\xi_\mu).
\end{equation}
All four fields $\xi_\mu$ enter the potential through their derivatives.
For $u\neq0$, only shifts with $\dd\!\cdot\!\xi=0$ are gauge transformations of the full quadratic action in the vacuum.
Expanding to second order in $\xi_\mu$, we obtain
\begin{equation}
\mathcal L_\xi=-2J^{\mu\nu}(\bar h)\,\dd_\mu\xi_\nu-2\,\dd_\mu\xi_\nu\,\frac{\dd^2V}{\dd h_{\mu\nu}\dd h_{\rho\sigma}}\bigg|_{\bar h}\dd_\rho\xi_\sigma+O(\xi^3).
\end{equation}
On any solution $\bar h_{\mu\nu}$, the first term is a total derivative, since $-2J^{\mu\nu}\dd_\mu\xi_\nu=-2\dd_\mu(J^{\mu\nu}\xi_\nu)+2\xi_\nu\dd_\mu J^{\mu\nu}$ and the last term vanishes by \eqref{eq:bianchi}.
The second term gives the quadratic form in the derivatives of $\xi_\mu$.

Varying $\mathcal L_\xi$ with respect to $\xi_\nu$ gives \eqref{eq:bianchi} at the shifted configuration. To first order in $\xi_\mu$, this equation reads
\begin{equation}
\dd_\mu J^{\mu\nu}(\bar h)+2\dd_\mu\biggl[\frac{\dd^2V}{\dd h_{\mu\nu}\dd h_{\rho\sigma}}\bigg|_{\bar h}\dd_\rho\xi_\sigma\biggr]=0 .
\end{equation}
Thus, the four conditions \eqref{eq:bianchi} can contain second derivatives of $\xi_\mu$.
Keeping only the terms with two derivatives on $\xi_\sigma$,
and using $\dd_\mu\dd_\rho\xi_\sigma=-k_\mu k_\rho\xi_\sigma$
for a plane wave $\xi_\sigma\propto e^{ik_\lambda x^\lambda}$,
we obtain
\begin{equation}
2\,\frac{\dd^2V}{\dd h_{\mu\nu}\dd h_{\rho\sigma}}
\bigg|_{\bar h}\dd_\mu\dd_\rho\xi_\sigma
=-2Z^{\nu\sigma}(k;\bar h)\,\xi_\sigma ,
\end{equation}
where the kinetic matrix restricted to the gauge directions is
\begin{equation}\label{eq:Z}
Z^{\nu\sigma}(k;\bar h)\equiv k_\mu k_\rho\,
\frac{\dd^2V}{\dd h_{\mu\nu}\dd h_{\rho\sigma}}
\bigg|_{\bar h} .
\end{equation}
In particular, setting $k_\mu=\delta_\mu^0$ in \eqref{eq:Z} selects $\mu=\rho=0$, so that the terms of $\mathcal L_\xi$ quadratic in the time derivatives are $-2Z^{\nu\sigma}\dot\xi_\nu\dot\xi_\sigma$.
The rank of this matrix counts the independent combinations of velocities in the restricted quadratic form, whereas the kinetic matrix after eliminating the constraints requires a separate calculation.
We now examine how the rank of $Z$ changes as we move away from the vacuum.

In the vacuum, $J^{\mu\nu}$ vanishes and only the term $\tfrac u2h^2$ contributes at second order in $\xi_\mu$, so that
\begin{equation}
\mathcal L_\xi=-2u\,(\dd\!\cdot\!\xi)^2+O(\xi^3),\qquad
Z^{\nu\sigma}(k;0)=u\,k^\nu k^\sigma .
\end{equation}
For $k_\mu\neq0$, the rank of $Z$ is zero if $u=0$ and one otherwise.
In either case, the three transverse directions $k^\mu\xi_\mu=0$ have no kinetic term in the vacuum.

Away from the vacuum, the cubic and quartic terms of $V$ contribute to $Z^{\nu\sigma}$ at first and second order in the background, respectively.
For the potential \eqref{eq:V}, we find
\begin{equation}\label{eq:Z1}
\begin{aligned}
Z^{\nu\sigma}(k;\bar h)={}&\bigl[u+(6a_1+a_2)\bar h\bigr]k^\nu k^\sigma+a_2\bar h\,k^2\eta^{\nu\sigma}\\
&+\bigl(2a_2+\tfrac32a_3\bigr)\bigl(k^\nu\bar h^{\sigma\rho}+k^\sigma\bar h^{\nu\rho}\bigr)k_\rho\\
&+\tfrac32a_3\bigl(k^2\bar h^{\nu\sigma}+\eta^{\nu\sigma}k_\mu\bar h^{\mu\rho}k_\rho\bigr)+O(\bar h^2),
\end{aligned}
\end{equation}
where $\bar h$ is the trace of the background, and the terms denoted by $O(\bar h^2)$ are quadratic in the components of $\bar h_{\mu\nu}$ and come from the quartic potential.
For example, at $k_\mu=\delta_\mu^0$, the term $a_2h\tb{2}$ contributes $-a_2\bar h\,\delta^{ij}$ to $Z^{ij}$, and hence $2a_2\bar h\,\dot\xi_i\dot\xi_i$ to $\mathcal L_\xi$.
This kinetic term of the spatial gauge modes vanishes in the vacuum and changes sign with the trace of the background.

For a fixed timelike $k_\mu$, the rank of $Z$ is four at generic configurations near the vacuum, except for two families of potentials, as we show in sections~\ref{sec:class} and \ref{sec:trace}.
For a generic potential, the rank therefore jumps from at most one in the vacuum to four in every neighbourhood of it.
The two exceptions are the following.
For a function of the trace, $V=U(h)$, we have $Z^{\nu\sigma}=U''(\bar h)\,k^\nu k^\sigma$, so that the rank is at most one.
For a nonzero combination $V=c_3e_3+c_4e_4$ of the pseudo-linear terms, we have $Z^{\nu\sigma}k_\sigma=0$, and the rank is generically three.

The appearance of a kinetic term, however, does not necessarily imply that an additional degree of freedom propagates, since the constraints may still eliminate it.
For instance, for $u\neq0$, the rank of $Z$ is one in the vacuum, but the quadratic action still has only two degrees of freedom, as for $u=0$ (section~\ref{sec:fp}).
Similarly, for $V=a_1h^3$ with $a_1\neq0$, the rank of $Z$ increases from zero to one when $\bar h\neq0$.
In this case, \eqref{eq:bianchi} gives $\dd^\nu(h^2)=0$, which requires the trace to be locally constant and hence prevents it from propagating.
The number of propagating degrees of freedom thus has to be determined by the constraint analysis.

We call the vacuum strongly coupled when additional degrees of freedom survive the constraints on solutions arbitrarily close to the vacuum but are absent from the quadratic theory there.
Sections~\ref{sec:trace} and \ref{sec:six} establish this for every potential that is not a function of the trace.
This criterion gives no estimate of a scattering scale.

This change in the number of degrees of freedom matters for power counting around the vacuum.
A mode that is pure gauge in the quadratic theory has no propagator before gauge fixing.
If the vertices involve this mode and break the corresponding symmetry, imposing a gauge condition of the free theory can change the theory.
We must therefore first determine which fields remain after the constraints are imposed and any residual gauge freedom is fixed.
Only then can we test whether the propagators of the fields that enter the vertices fall off as $1/k^2$ at large momentum.

\subsection{Canonical constraints and classification of potentials}\label{sec:class}

In this subsection, we make the counting precise by means of the canonical analysis.
We show that if the number of degrees of freedom of $\LFP-V$ is smaller than six at all configurations near the origin, then $V$ is a function of the trace or a combination of pseudo-linear terms.
We first recall the constraints of the Fierz--Pauli theory, then show how the potential changes them, and finally solve the resulting condition on the potential.

We decompose $h_{\mu\nu}$ into $h_{00}$, $h_{0i}$ and $h_{ij}$ and define
\begin{equation}
D_{ij}=\dot h_{ij}-\dd_i h_{0j}-\dd_j h_{0i},\qquad C=\dd_i\dd_j h_{ij}-\nabla^2 h_{ii}.
\end{equation}
Up to a total derivative, we have
\begin{equation}\label{eq:Lcan}
\begin{aligned}
\LFP&=\tfrac12\bigl(D_{ij}D_{ij}-D_{ii}^2\bigr)-\mathcal H_s-h_{00}\,C,\\
\mathcal H_s&=\tfrac12(\dd_k h_{ij})^2-(\dd_i h_{ij})^2-\tfrac12(\dd_i h_{kk})^2+\dd_i h_{ij}\,\dd_j h_{kk}.
\end{aligned}
\end{equation}
The momenta conjugate to $h_{0\mu}$ vanish, $\pi_{0\mu}\approx0$, while those conjugate to $h_{ij}$ are $\pi_{ij}=D_{ij}-\delta_{ij}D_{kk}$. Taking the trace gives $\pi_{kk}=-2D_{kk}$, and hence $D_{ij}=\pi_{ij}-\tfrac12\delta_{ij}\pi_{kk}\equiv(G\pi)_{ij}$. We use the same notation, $(GX)_{ij}=X_{ij}-\tfrac12\delta_{ij}X_{kk}$, for any symmetric spatial tensor $X_{ij}$, and denote the divergence of the momenta by $j_i=\dd_j\pi_{ij}$. The Hamiltonian density of $\LFP-V$ is
\begin{equation}\label{eq:ham}
\mathcal H=\tfrac12\pi_{ij}(G\pi)_{ij}+\mathcal H_s+h_{00}\,C-2h_{0i}j_i+V .
\end{equation}
In the Fierz--Pauli theory, $h_{00}$ and $h_{0i}$ are Lagrange multipliers, and their equations, $C\approx0$ and $j_i\approx0$, are four secondary constraints on $(h_{ij},\pi_{ij})$.
Together with the four primary constraints $\pi_{0\mu}\approx0$, they form eight first-class constraints, and there are no second-class constraints, so that $(F,S)=(8,0)$.
The number of degrees of freedom is therefore $10-8=2$, which corresponds to the two helicities of the massless graviton.

In the presence of a potential, the four primary constraints remain unchanged, whereas the secondary constraints become
\begin{equation}\label{eq:sec}
\chi_0\equiv C+\frac{\dd V}{\dd h_{00}}\approx0,\qquad \chi_i\equiv-2j_i+\frac{\dd V}{\dd h_{0i}}\approx0 .
\end{equation}
Since $C$ and $j_i$ do not depend on $h_{0\mu}$, the Poisson brackets of the secondary constraints with the primary ones are given by the Hessian of the potential,
\begin{equation}\label{eq:W}
\{\chi_\mu,\pi_{0\nu}\}=\frac{\dd\chi_\mu}{\dd h_{0\nu}}=\frac{\dd^2V}{\dd h_{0\mu}\,\dd h_{0\nu}}\equiv W_{\mu\nu} ,
\end{equation}
where we have suppressed the spatial delta function.
Here, we differentiate with respect to the four independent components $h_{00}$ and $h_{0i}$. Each variation of $h_{0i}$ also varies $h_{i0}$, so that each spatial index gives a factor of two relative to \eqref{eq:Z}. For $k_\mu=\delta_\mu^0$, we thus have
\begin{equation}\label{eq:WZ}
W_{00}=Z^{00},\qquad W_{0i}=2Z^{0i},\qquad W_{ij}=4Z^{ij} ,
\end{equation}
and, in particular, $W$ and $Z$ have the same rank.

Where $\det W\neq0$, the four equations \eqref{eq:sec} can be solved locally for $h_{0\mu}$ in terms of $h_{ij}$ and $\pi_{ij}$.
Therefore, they impose no constraints on the six canonical pairs $(h_{ij},\pi_{ij})$.
Moreover, the preservation of the secondary constraints in time determines the velocities $\dot h_{0\mu}$, which are the multipliers of the primary constraints in the total Hamiltonian, so that no further constraint arises.
All eight constraints are then second class, which gives $(F,S)=(0,8)$ and $10-8/2=6$ degrees of freedom.
It follows that a necessary condition for fewer than six degrees of freedom at all configurations near the origin is
\begin{equation}\label{eq:detW}
\det W(h_{\mu\nu})\equiv0 .
\end{equation}

Since \eqref{eq:detW} must hold at all configurations near the origin, it holds in particular on those for which $h^\mu{}_\nu$ is diagonal, with eigenvalues $x_0=-h_{00}$ and $x_i=h_{ii}$ (no sum).
As we show below, this already restricts the potential to the two families.
On these configurations, we have $h=\sum_\mu x_\mu$ and $\tb{n}=\sum_\mu x_\mu^n$, so that $V=v(x)$ is a symmetric function of the four eigenvalues.
We denote its derivatives with respect to the eigenvalues by subscripts, e.g. $v_0=\dd v/\dd x_0$.

Since $V$ is invariant under reflections of the spatial axes, $W$ is diagonal on these configurations, and its first entry is $W_{00}=v_{00}$.
To evaluate $W_{ii}$, we set $h_{0i}=h_{i0}=\epsilon$ for one value of $i$ and keep the other components fixed.
The two affected eigenvalues are then the roots of $(x_0-\lambda)(x_i-\lambda)+\epsilon^2=0$ and are shifted by
\begin{equation}\label{eq:shift}
\delta x_0=-\delta x_i=-\frac{\epsilon^2}{x_0-x_i}+O(\epsilon^4) .
\end{equation}
Expanding $v(x)$ to second order in $\epsilon$, we thus obtain
\begin{equation}\label{eq:Wdiag}
W_{00}=v_{00},\qquad W_{ii}=-2\,\frac{v_0-v_i}{x_0-x_i}\quad(\text{no sum}),
\end{equation}
where the second expression is understood by continuity for $x_0=x_i$.
Since these entries are analytic and their product vanishes identically by \eqref{eq:detW}, one of them must vanish identically, which leads to two cases.
If $v_0\equiv v_i$, all four first derivatives are equal by symmetry, and hence $V$ depends only on the sum of the eigenvalues, i.e. $V=U(h)$.
On the other hand, if $v_{00}\equiv0$, $v$ is affine in each variable and is therefore a linear combination of the $e_n$.
The prescribed quadratic part and the absence of constant and linear terms then leave only $c_3e_3+c_4e_4$.
These identities extend beyond diagonal fields.
At distinct real $x_\mu$, the Jacobian of the first four power sums, $24\prod_{\mu<\nu}(x_\nu-x_\mu)$, is nonzero.
The invariants thus range over an open set, and since $V$ is analytic in them, the identities hold throughout a neighbourhood of the origin, including fields that cannot be diagonalized by a Lorentz transformation.
For every other potential, we have $\det W\neq0$ on an open dense set of configurations, and six degrees of freedom are present there.
In the following, we refer to the functions of the trace and the pseudo-linear terms as the two exceptional families.

\subsection{The two exceptional families}\label{sec:trace}

In this subsection, we examine the two exceptional families, for which $\det W$ vanishes identically.
We show that the functions of the trace keep two degrees of freedom but leave the graviton free, whereas the pseudo-linear terms give five degrees of freedom on weak backgrounds.

\emph{Functions of the trace.}
For $V=U(h)$, we have $J^{\mu\nu}=U'(h)\,\eta^{\mu\nu}$, and \eqref{eq:bianchi} gives $\dd^\nu U'(h)=U''(h)\,\dd^\nu h=0$.
If $U$ is nonzero, $U'$ is not constant by the assumptions on the potential, and the level sets of this analytic function of one variable are locally discrete.
Consequently, $h$ is constant on each connected solution domain, even where $U''(h)=0$.
If the field decays at spatial infinity, we have $h=0$ and $J^{\mu\nu}=0$, and the equations coincide with those of the free Fierz--Pauli theory in the gauge $h=0$, reached by a transformation with $2\,\dd\!\cdot\!\xi=-h$.

For the canonical count, we first consider the regular region $U''(h)\neq0$.
Since $h=-h_{00}+h_{ii}$ does not depend on $h_{0i}$, the only non-vanishing entry of $W$ is $W_{00}=U''(h)$, and the secondary constraints \eqref{eq:sec} are $C-U'(h)\approx0$ and $j_i\approx0$.
The preservation of $j_i\approx0$ in time gives one further constraint, $\dd_iU'(h)\approx0$, which fixes the trace up to a constant where $U''(h)\neq0$.
Its Poisson bracket with $\pi_{00}$ does not vanish there, so that two of the nine constraints are second class, and its preservation in time only determines $\dot h_{00}$.
Thus, we have $(F,S)=(7,2)$ and $10-7-2/2=2$ degrees of freedom where $U''(h)\neq0$.
For $u\neq0$ and the above boundary condition, the nine constraints are equivalent to the eight constraints of the free theory together with $h\approx0$.
For $u=0$, the constraint on $U'(h)$ is irregular at $h=0$, where the quadratic action has $(F,S)=(8,0)$, but the level-set argument still applies to the nonlinear equations.
In either case, the trace potential leaves the graviton free. For $V=0$, we recover the free Fierz--Pauli theory everywhere.

\emph{Pseudo-linear terms.}
For $V=c_3e_3+c_4e_4$ with $(c_3,c_4)\neq(0,0)$, we find five degrees of freedom on a regular part of the constraint surface.
The potential is affine in $h_{00}$ and quadratic in $h_{0i}$. In terms of the spatial matrix $(h_{ij})$, it reads
\begin{equation}\label{eq:pseudoP}
\begin{gathered}
V=c_3\det(h_{ij})-h_{00}\,P+h_{0i}A_{ij}h_{0j},\\
P=c_3\,e_2(h_{ij})+c_4\det(h_{ij}),\qquad A_{ij}=\frac{\dd P}{\dd h_{ij}},
\end{gathered}
\end{equation}
so that $W_{00}=W_{0i}=0$ and $W_{ij}=2A_{ij}$.
Where $A$ is invertible, $W$ has rank three, and the equations for $h_{0i}$ in \eqref{eq:sec} give $A_{ij}h_{0j}=j_i$, i.e. $h_{0i}=(A^{-1})_{ij}j_j$.
Thus, they no longer impose the three constraints $j_i\approx0$ of the free theory, but pair with the corresponding primary constraints to form six second-class constraints.
On the other hand, $h_{00}$ still appears linearly and remains a multiplier for the constraint $\chi_0=C-P\approx0$ of \eqref{eq:sec}.
Substituting the solution for $h_{0i}$, the Hamiltonian becomes $H_0+\int d^3x\,h_{00}\,\chi_0$, where $H_0$ contains $-j_i(A^{-1})_{ik}j_k$.

The constraint $\chi_0$ depends only on $h_{ij}$, so that its bracket with itself vanishes, and its preservation in time gives a further constraint, $\mathcal T\approx0$, which does not contain $h_{00}$.
To determine whether the preservation of $\mathcal T$ imposes another constraint on $(h_{ij},\pi_{ij})$ or fixes $h_{00}$, we compute the bracket of $\mathcal T$ with $\chi_0$ smeared with a test function $\phi$. We find
\begin{equation}\label{eq:pseudoT}
\mathcal T=\{\chi_0,H_0\}=-\dd_ij_i-A_{ij}(G\pi)_{ij}+2w_i(A^{-1})_{ik}j_k,\qquad
\Bigl\{\mathcal T(\mathbf x),\int\!\phi\,\chi_0\Bigr\}=-\mathcal J\,\phi(\mathbf x),
\end{equation}
with $w_i=\dd_jA_{ij}$ and
\begin{equation}\label{eq:Jdef}
\mathcal J=A_{ij}(GA)_{ij}+\dd_i\dd_jA_{ij}-2w_i(A^{-1})_{ik}w_k .
\end{equation}
Here, all derivatives of the test function $\phi$ cancel.
Setting $\phi=h_{00}$, we obtain $\dot{\mathcal T}=\{\mathcal T,H_0\}-h_{00}\mathcal J\approx0$.
Where $\mathcal J\neq0$, this condition determines $h_{00}$, and its preservation in time determines $\dot h_{00}$, so that no further constraint arises.

The second-class pair $(\chi_0,\mathcal T)$ removes one of the six canonical pairs $(h_{ij},\pi_{ij})$, which leaves five degrees of freedom.
In the full phase space, $\pi_{00}$ and the condition that determines $h_{00}$ are second class as well. Together with $\chi_0$, $\mathcal T$ and the six constraints associated with $h_{0i}$, this gives $(F,S)=(0,10)$ and $10-10/2=5$ degrees of freedom.
The matrix $A_{ij}=c_3(h_{kk}\delta_{ij}-h_{ij})+c_4[\operatorname{adj}(h_{kl})]_{ij}$ vanishes in the vacuum, where the quadratic theory has only two degrees of freedom.
As in the massive theory \cite{Hinterbichler:2013eza}, the pseudo-linear terms remove the sixth degree of freedom.
Where $\det A\neq0$ and $\mathcal J\neq0$, however, three additional degrees of freedom remain relative to the vacuum.

We first verify these regularity conditions on an explicit solution for the cubic term.
Let us consider $c_4=0$, take a static diagonal field that depends on $x^3$ alone, and denote the eigenvalues of $h^\mu{}_\nu$ by $x_\mu(x^3)$.
For such a field and an arbitrary potential, the field equations reduce to
\begin{equation}\label{eq:plane}
x_{\bar\mu}''=v_{\bar\mu}-\tfrac12\,(v_0+v_1+v_2)\quad(\bar\mu=0,1,2),\qquad v_3=0 ,
\end{equation}
where a prime denotes the derivative with respect to $x^3$, and the last equation is $\mathcal E^{33}=J^{33}$.
For the cubic term, $V=c_3\,[x_0x_1x_2+x_3\,e_2(x_0,x_1,x_2)]$ is linear in $x_3$, so that the last equation is the constraint $e_2(x_0,x_1,x_2)=0$ and leaves $x_3$ undetermined.
Using this constraint, we can write the other three equations as
\begin{equation}\label{eq:plx}
x_{\bar\mu}''=c_3\,\bigl(x_{\bar\mu}^2-h\,x_{\bar\mu}\bigr)\qquad(\bar\mu=0,1,2),
\end{equation}
where $h=x_0+x_1+x_2+x_3$ is the trace of the field.
The constraint has to hold at every $x^3$. Differentiating it twice and three times and using \eqref{eq:plx}, we find that the terms with $h$ cancel, and we obtain in turn
\begin{equation}\label{eq:plcons}
2\,e_2(x_0',x_1',x_2')=3c_3\,x_0x_1x_2,\qquad (x_0x_1x_2)'=0 .
\end{equation}
We restrict to the branch on which the constant product $x_0x_1x_2=\kappa^3$ is nonzero.
On this branch, the next derivative fixes $x_3$.

The two algebraic conditions can be solved in terms of a single function $\theta(x^3)$.
Dividing the constraint by $\kappa^3$ gives $1/x_0+1/x_1+1/x_2=0$, and the three cosines $\cos(\theta+2\pi\bar\mu/3)$ add up to zero, while their product is $\tfrac14\cos3\theta$.
We therefore take $1/x_{\bar\mu}$ proportional to these cosines, with a factor that is fixed by $x_0x_1x_2=\kappa^3$, and the first relation of \eqref{eq:plcons} then determines $\theta'$.
For $c_3\kappa<0$, the solution is given by
\begin{equation}\label{eq:pl}
\begin{gathered}
x_{\bar\mu}=\frac{\kappa\,(\tfrac14\cos3\theta)^{1/3}}{\cos(\theta+2\pi\bar\mu/3)}\quad(\bar\mu=0,1,2),\qquad
x_3=\frac{3\kappa}{(2\cos3\theta)^{2/3}},\\
\theta'=\Bigl(\frac{|c_3\kappa|}{2^{5/3}}\Bigr)^{1/2}(\cos3\theta)^{2/3},
\end{gathered}
\end{equation}
where $|\theta|<\pi/6$, and we have chosen $\theta'>0$. The first three functions can be assigned to $x_0$, $x_1$ and $x_2$ in any order.
They satisfy $x_{\bar\mu}'=-\kappa\,(|c_3\kappa|/2)^{1/2}\tan(\theta+2\pi\bar\mu/3)$ and $x_{\bar\mu}''=c_3x_{\bar\mu}^2$, and the comparison with \eqref{eq:plx} gives $h=0$, which is the expression for $x_3$ in \eqref{eq:pl}.
Thus, the field is traceless as a consequence of the field equations, and each of $x_0$, $x_1$, $x_2$ obeys $x'^2=\tfrac23c_3(x^3-\tfrac14\kappa^3)$.
At $\theta=0$, the eigenvalues are $\kappa\,(4^{-1/3},-2^{1/3},-2^{1/3};\,3\cdot2^{-2/3})$.
The field is of the order of $\kappa$ and varies over distances of the order of $|c_3\kappa|^{-1/2}$.
The field diverges as $\theta\to\pm\pi/6$, and integrating \eqref{eq:pl} gives the distance from $\theta=0$ to either singularity as $2^{5/6}\sqrt{\pi}\,\Gamma(1/6)/[6\Gamma(2/3)\sqrt{|c_3\kappa|}]$.
As $\kappa\to0$, however, this distance grows without bound, and the field and its derivatives become arbitrarily small on every bounded region.

On this solution, we have $\pi_{ij}=0$ and $h_{0i}=0$, and the matrix $A_{ij}=c_3(h_{kk}\delta_{ij}-h_{ij})$ is diagonal with the entries $A_{11}=-c_3(x_0+x_1)$, $A_{22}=-c_3(x_0+x_2)$ and $A_{33}=c_3(x_1+x_2)=-c_3\kappa^3/x_0^2$.
Then, \eqref{eq:Jdef} reduces to $\mathcal J=3A_{33}''-2A_{33}'^2/A_{33}$, and we obtain
\begin{equation}\label{eq:plJ}
\det A=-c_3^3\kappa^3,\qquad
\mathcal J=\frac{c_3^2\,\kappa^3\,(5\kappa^3-2x_0^3)}{3\,x_0^4} ,
\end{equation}
where $\mathcal J$ is positive, because $x_{\bar\mu}^3/\kappa^3=\tfrac14[1-3\tan^2(\theta+2\pi\bar\mu/3)]\le\tfrac14$ whichever of the three functions is assigned to $x_0$.
Thus, $\det A\neq0$ and $\mathcal J\neq0$ throughout the solution for every $\kappa\neq0$.

To include $c_4\neq0$, we construct static, spherically symmetric solutions on an annulus in appendix~\ref{app:radial}.
For every nonzero combination $c_3e_3+c_4e_4$, the fields and their first derivatives can be made arbitrarily small there while $\det A$ and $\mathcal J$ remain nonzero.
Hence, the count $(F,S)=(0,10)$ is realized on weak local solutions throughout the pseudo-linear family.
Thus, of the two exceptional families, only the functions of the trace keep two local degrees of freedom throughout a neighbourhood of the vacuum, and they leave the graviton free.

\subsection{Additional degrees of freedom on weak backgrounds}\label{sec:six}

In this subsection, we consider the potentials outside the two exceptional families.
For these potentials, we have $\det W\neq0$ at generic configurations, and the constraints leave six degrees of freedom there (section~\ref{sec:class}).
A generic configuration, however, need not lie on a solution of the field equations.
To establish strong coupling, we therefore have to show that configurations with $\det W\neq0$ occur on solutions arbitrarily close to the vacuum.
A constant configuration does not suffice in general, since the Fierz--Pauli term $\mathcal E^{\mu\nu}$ vanishes on it while the source $J^{\mu\nu}$ need not vanish, and we thus consider solutions that depend on the coordinates.
We show below that such local solutions exist, that the kinetic energy is indefinite on them and that the reduced Hamiltonian is singular in the vacuum limit.

\emph{Existence of weak solutions.}
We first give a solution in closed form for a simple quartic potential, and then describe the construction for a general potential.
Let us consider
\begin{equation}\label{eq:VI2}
V=g\,\bigl(\tb{2}-\tfrac14h^2\bigr)^2,\qquad g>0,
\end{equation}
which is the potential \eqref{eq:V} with $b_1=\tfrac1{16}g$, $b_2=-\tfrac12g$, $b_3=g$ and all other couplings equal to zero.
Since $\tb{2}-\tfrac14h^2$ is the square of the traceless part of the field, the action is invariant under $h_{\mu\nu}\to h_{\mu\nu}+c\,\eta_{\mu\nu}$ with a constant $c$.
Thus, every constant Lorentz-invariant configuration $h_{\mu\nu}=c\,\eta_{\mu\nu}$ is a solution, and since the potential is quartic in the traceless part, the quadratic action around it is the free Fierz--Pauli action.
We look for a static solution that depends on $x^3$ alone and deviates from $c\,\eta_{\mu\nu}$ in two diagonal components,
\begin{equation}\label{eq:exact}
h_{\mu\nu}=c\,\eta_{\mu\nu}+q(x^3)\,{\rm diag}(0,1,-1,0).
\end{equation}
The eigenvalues of $h^\mu{}_\nu$ are then $x_0=x_3=c$, $x_1=c+q$ and $x_2=c-q$, so that $\tb{2}-\tfrac14h^2=2q^2$, $v_1=-v_2=8g\,q^3$ and $v_0=v_3=0$.
Thus, the last equation of \eqref{eq:plane} holds identically, and the other three reduce to the single equation $q''=8g\,q^3$.
A solution is given by
\begin{equation}\label{eq:qsol}
q(x^3)=\frac{q_0}{1-2\sqrt g\,q_0\,x^3}
\end{equation}
with a constant $q_0$.
On this solution, \eqref{eq:W} gives
\begin{equation}\label{eq:Wex}
W=g\,q^2\,{\rm diag}(6,-16,-16,-16),\qquad\det W=-24576\,g^4q^8 .
\end{equation}
Therefore, for $q_0\neq0$, we have $\det W\neq0$ and $(F,S)=(0,8)$ at every point of the solution.
The solution diverges at $x^3=1/(2\sqrt g\,q_0)$ and is thus a local one.
As $q_0\to0$, however, this point moves to infinity, and the solution approaches $c\,\eta_{\mu\nu}$ on every bounded region.
Thus, there are six local degrees of freedom on solutions arbitrarily close to each constant solution, although the quadratic action around each constant solution describes only a free massless graviton.

For a general potential outside the two exceptional families, we construct static solutions that pass through a prescribed weak diagonal configuration at one point.
Here, we outline the construction, and the details are given in appendix~\ref{app:weak}.
We choose a constant diagonal configuration $\bar x$ at which both $W$ and the Hessian of $V$ with respect to $h_{3\mu}$ are invertible.
Such configurations exist arbitrarily close to zero.
We then use one spatial coordinate, $x^3$, as the evolution coordinate and prescribe on the surface $x^3=0$ data that equal $\bar x$ at the origin.
The four equations $\mathcal E^{3\mu}=J^{3\mu}$ contain no second derivatives with respect to $x^3$ and thus constrain these data.
The second derivatives of the components $h_{3\mu}$, which the Fierz--Pauli equations leave undetermined, are supplied by the potential through \eqref{eq:bianchi}.
The Cauchy--Kowalevski theorem \cite{John:1982} then gives an analytic solution near the origin, and the identity $\dd_\mu\mathcal E^{\mu\nu}=0$ ensures that the constraints hold away from $x^3=0$.
The solution is static with $h_{0i}=0$, and at the origin the field equals $\bar x$ and its first derivatives vanish.

Thus, for every $\epsilon>0$, we obtain a static solution on a ball on which $|h_{\mu\nu}|$ and $|\dd_\lambda h_{\mu\nu}|$ are smaller than $\epsilon$ and $\det W\neq0$.
The radius may depend on $\epsilon$, and the construction gives no uniform bound on all higher derivatives.
On such a solution, the theory has $(F,S)=(0,8)$ and six degrees of freedom, whereas the quadratic action at $h_{\mu\nu}=0$ has two.
Thus, the rank change of section~\ref{sec:Z} occurs on arbitrarily weak local solutions.

We comment on the sense in which the six degrees of freedom are counted.
The coordinate $x^3$ is only a device for producing exact solutions, and nothing has been assumed about the evolution in time.
The restriction of a static solution to a surface of constant time gives initial data, with $\pi_{ij}=0$, that satisfy \eqref{eq:sec} and on which the eight constraints are second class.
Near these data, $h_{ij}$ and $\pi_{ij}$ can be varied freely, with $h_{0\mu}$ determined by \eqref{eq:sec}, and the count of six degrees of freedom is to be understood in this sense.
However, we have not examined whether the evolution in time of perturbations of these data is well posed.
Appendix~\ref{app:onecoord} also discusses the conditions for solutions depending on $x^3$ alone or on time alone.

\emph{Indefinite kinetic energy.}
We now show that the kinetic energy of these six degrees of freedom is indefinite.
On one of the static solutions constructed above, let us vary the momenta by $p_{ij}$ at fixed $h_{ij}$ and denote the resulting variation of $h_{0\mu}$ by $\delta h_{0\mu}$.
To second order in these variations, \eqref{eq:ham} gives $\tfrac12p_{ij}(Gp)_{ij}-2\,\delta h_{0i}\,\dd_jp_{ij}+\tfrac12\,\delta h_{0\mu}W_{\mu\nu}\,\delta h_{0\nu}$, and there are no terms of first order, since $\pi_{ij}=0$ and $h_{0i}=0$ on the solution.
The variation of \eqref{eq:sec} gives $W_{\mu\nu}\,\delta h_{0\nu}=2\,\delta_\mu^i\,\dd_jp_{ij}$.
Eliminating $\delta h_{0\mu}$ by means of this relation, we obtain the part of the reduced Hamiltonian that is quadratic in $p_{ij}$,
\begin{equation}\label{eq:H2}
H_2[p]=\int d^3x\,\Bigl[\tfrac12p_{ij}(Gp)_{ij}-2\,\dd_jp_{ij}\,(W^{-1})_{ik}\,\dd_lp_{kl}\Bigr].
\end{equation}
The first term is the kinetic energy of the Fierz--Pauli theory, and the second term is due to the potential.
To show that $H_2$ has no definite sign, let us take a smooth function $\psi$ supported in the ball and set $p^{\rm T}_{ij}=\dd_i\dd_j\psi-\delta_{ij}\nabla^2\psi$ and $p^{\rm L}_{ij}=\dd_i\dd_j\psi$.
Then, we have $\dd_jp^{\rm T}_{ij}=0$, $Gp^{\rm T}=p^{\rm L}$ and $\int d^3x\,p^{\rm T}_{ij}p^{\rm L}_{ij}=0$.
Thus, $H_2[p^{\rm T}]$ vanishes, the second term of \eqref{eq:H2} contributes only at second order in $\lambda$, and we obtain
\begin{equation}
H_2[p^{\rm T}+\lambda\,p^{\rm L}]=\lambda\int d^3x\,p^{\rm L}_{ij}p^{\rm L}_{ij}+O(\lambda^2),
\end{equation}
which, for small $\lambda$, has the sign of $\lambda$.
In the Fierz--Pauli theory, the form $\tfrac12p_{ij}(Gp)_{ij}$ is indefinite as well, but the constraints $j_i\approx0$ and $C\approx0$ and the accompanying gauge conditions remove the directions in which it is negative.
In the present case, however, these constraints have become equations for $h_{0\mu}$, so that all $p_{ij}$ are admissible, and the kinetic energy of the six degrees of freedom has no definite sign.

\emph{Strong coupling and boundary conditions.}
The second term of \eqref{eq:H2} shows how the reduction becomes singular.
On the static solutions with $h_{0i}=0$, time reversal gives $W_{0i}=0$, so that the spatial block of $W^{-1}$ is the inverse of $W_{ij}=4Z^{ij}$.
From \eqref{eq:Z1} at $k_\mu=\delta_\mu^0$, we obtain
\begin{equation}\label{eq:Wbb}
W_{ij}=-4a_2\,h\,\delta_{ij}-6a_3\bigl(h_{ij}-h_{00}\,\delta_{ij}\bigr)+O(h^2),
\end{equation}
which vanishes at least linearly with the field, and at least quadratically for $a_2=a_3=0$.
Thus, the norm of the inverse spatial block diverges as the solution approaches the vacuum.
For example, on \eqref{eq:qsol} the second term of the integrand of \eqref{eq:H2} is $(\dd_jp_{ij})^2/(8g\,q^2)$.
However, this singularity does not imply that every additional mode has a vanishing kinetic eigenvalue after reduction.
To see this, we freeze the coefficients at one point of \eqref{eq:qsol} and take the spatial momentum $(0,0,K)$.
In the variables $X=(p_{11}+p_{22})/\sqrt2$ and $Y=p_{33}$, the momentum Hessian of \eqref{eq:H2} is
\[
 \begin{pmatrix}
 0&-1/\sqrt2\\
 -1/\sqrt2&1/2+K^2/(4gq^2)
 \end{pmatrix}.
\]
Its determinant is $-1/2$, so that for $K\neq0$ one eigenvalue tends to zero and the other diverges as $q\to0$.
The inverse has the same qualitative behaviour. This local calculation leaves the spectrum of the inhomogeneous solution undetermined.

Finally, we comment on the boundary conditions at spatial infinity.
The solutions constructed above are local, and the construction leaves open whether six degrees of freedom are also present on solutions that vanish at spatial infinity.
One can, however, satisfy the initial constraints with compactly supported data.
For $u\neq0$, let us take small, smooth $h_{ij}$ of compact support at a moment of time symmetry, with $\pi_{ij}=h_{0i}=0$.
The equations for $h_{0i}$ in \eqref{eq:sec} hold identically.
For sufficiently small data in $C^2$, the implicit function theorem gives a compactly supported $h_{00}$ from the remaining equation, with $h_{00}=h_{kk}-C/u$ to first order.
Outside the two exceptional families, such data can have $\det W\neq0$ on an open set, since the second derivatives entering $C$ can be prescribed at a point independently of $h_{ij}$.
Their evolution, however, need not be regular.
The preservation of the equations for $h_{0i}$ in time requires
\begin{equation}\label{eq:bdot}
W_{ij}\,\dd_0 h_{0j}=-2\,\dd_kJ^{ki}.
\end{equation}
Where $W_{ij}$ degenerates, this equation can be solved for $\dd_0h_{0j}$ only if the right-hand side lies in the range of $W_{ij}$.
For smooth compactly supported data, both sides vanish at the boundary of the support, so that the range condition there is automatic.
A difficulty can arise if $(W^{-1})_{ij}\dd_kJ^{kj}$ becomes unbounded on approaching the boundary, or if the rank changes in the interior.
Therefore, the existence of compactly supported initial data does not settle whether they admit a regular evolution with six degrees of freedom, and we leave this question open.

\subsection{Perturbation theory around the vacuum}\label{sec:wave}

We now ask whether a prescribed spatial transverse traceless solution of the free equations can be continued to a solution of the full equations as a formal power series in its amplitude $\epsilon$.
This tests the classical expansion used to generate tree amplitudes with external gravitons.
For a potential of degree at most four, only two families admit such a continuation for every wave, and in both cases a free continuation exists.
We call them families (A) and (B), to distinguish them from the two exceptional families of section~\ref{sec:trace}.
For every other potential of this degree, the expansion of two crossed waves breaks down at seventh order or earlier.

The argument proceeds in four steps.
We introduce the reduced potential, derive the condition that the first nonlinear order imposes on the free wave, test this condition on two crossed plane waves, and determine the potentials that pass the test.

\emph{Reduced potential.}
The obstruction again comes from the four conditions \eqref{eq:bianchi}.
For $u\neq0$, the linearized equations and spatial decay fix the first-order trace to zero.
At higher orders, the gradient part of \eqref{eq:bianchi} determines the trace order by order, while any remaining part restricts the wave itself.
To separate the two parts, we write $t_{\mu\nu}=h_{\mu\nu}-\tfrac14\eta_{\mu\nu}h$ for the traceless part of the field and $I_n$ for the trace of the $n$-th power of $t^\mu{}_\nu$, so that $I_2=t_{\mu\nu}t^{\mu\nu}$.
The traces of the powers of $h^\mu{}_\nu$ are then given by
\begin{equation}\label{eq:map}
\begin{gathered}
\tb{2}=I_2+\tfrac14 h^2,\qquad
\tb{3}=I_3+\tfrac34h I_2+\tfrac1{16}h^3,\\
\tb{4}=I_4+h I_3+\tfrac38 h^2 I_2+\tfrac1{64}h^4 ,
\end{gathered}
\end{equation}
and the potential \eqref{eq:V} is written as
\begin{equation}\label{eq:Vtr}
\begin{aligned}
V={}&\tfrac u2h^2+\bigl(a_1+\tfrac14a_2+\tfrac1{16}a_3\bigr)h^3
  +\bigl(a_2+\tfrac34a_3\bigr)h I_2+a_3 I_3\\
&+\bigl[b_1+\tfrac14b_2+\tfrac1{16}(b_3+b_4)+\tfrac1{64}b_5\bigr]h^4\\
&+\bigl(b_2+\tfrac12b_3+\tfrac34b_4+\tfrac38b_5\bigr)h^2 I_2
  +(b_4+b_5)h I_3+b_3 I_2^2+b_5 I_4 .
\end{aligned}
\end{equation}
We decompose the source in the same way,
\begin{equation}\label{eq:Jsplit}
J^{\mu\nu}=y\,\eta^{\mu\nu}+\left.\frac{\dd V}{\dd t_{\mu\nu}}\right|_h,\qquad
y=\left.\frac{\dd V}{\dd h}\right|_t ,
\end{equation}
where the derivative with respect to $t_{\mu\nu}$ is taken within the space of traceless tensors, so that the second term is traceless and $y=\tfrac14J^\mu{}_\mu$.
For $u\neq0$, we have $y=u\,h+\dots$, where the dots denote terms of second and higher order in the field, and the condition $y=0$ determines the trace near the origin as a function of the traceless part, $h=h_*(t)=O(t^2)$.
We define the ``reduced potential'' by
\begin{equation}\label{eq:Vred}
\Vr(t)=V\bigl(t,h_*(t)\bigr)=\sum_{m\ge3}\Vr_m(t),
\end{equation}
where $\Vr_m$ is homogeneous of degree $m$ in $t_{\mu\nu}$.
It is the potential of the traceless part that remains after the trace has been eliminated by the condition $y=0$.
Since the derivative of $V$ with respect to the trace vanishes at $h=h_*(t)$, the traceless part of $J^{\mu\nu}$ is equal to $\dd\Vr/\dd t_{\mu\nu}$ there.
Away from $y=0$, the difference between the two is an analytic function of $t_{\mu\nu}$ and $y$ that vanishes both at $y=0$ and at $t_{\mu\nu}=0$.
Thus, \eqref{eq:bianchi} takes the form
\begin{equation}\label{eq:bw}
\dd_\mu\Bigl[\frac{\dd\Vr}{\dd t_{\mu\nu}}+y\,\bigl(\eta^{\mu\nu}+O(t)\bigr)\Bigr]=0 ,
\end{equation}
where $O(t)$ denotes an analytic tensor that vanishes at $t_{\mu\nu}=0$ for all sufficiently small $y$.
At the first order at which the first term is nonzero, the second term is a pure gradient and can compensate only a gradient.

\emph{Condition on the free wave.}
Let us consider a formal solution $h_{\mu\nu}=\sum_{k\ge1}\epsilon^kh^{(k)}_{\mu\nu}$ on a time interval, where the $h^{(k)}_{\mu\nu}$ are smooth and vanish at spatial infinity.
We take the first-order term $h^{(1)}_{\mu\nu}$ to be a transverse traceless solution of the free equations with $h^{(1)}_{0\mu}=0$ and smooth Cauchy data of compact support, i.e. a superposition of free gravitational waves.
Then, we have $y^{(1)}=u\,h^{(1)}=0$.
Let $\Vr_m$ be the first non-vanishing term of \eqref{eq:Vred}, so that the first term of \eqref{eq:bw} starts at order $\epsilon^{m-1}$.
At each order $k<m-1$, if $y^{(l)}=0$ for all $l<k$, \eqref{eq:bw} reduces to $\dd^\nu y^{(k)}=0$, and thus $y^{(k)}=0$ because of the decay at spatial infinity.
At order $m-1$, we obtain
\begin{equation}\label{eq:obst}
\dd_\mu\,\frac{\dd\Vr_m}{\dd t_{\mu\nu}}\bigl(h^{(1)}\bigr)+\dd^\nu y^{(m-1)}=0 .
\end{equation}
Thus, the divergence of the tensor $\dd\Vr_m/\dd t_{\mu\nu}$, evaluated on the free wave, has to be a gradient.
We note that this is a condition on the free wave alone, since no propagator enters it and the corrections $h^{(k)}_{\mu\nu}$ with $1<k<m-1$ drop out of it.
If the free wave violates it, the expansion fails at order $m-1$.

The test fixes the spatial transverse traceless representative at first order.
One could also add a linearized gauge term $\dd_\mu\xi_\nu+\dd_\nu\xi_\mu$ of order $\epsilon$, with $\dd\!\cdot\!\xi=0$ for $u\neq0$, in which case the leading nonlinear condition would have to be solved for $\xi_\mu$ together with the wave.
We leave this possibility and nonanalytic continuations open, and make no claim of convergence of the formal series.

\emph{Two crossed waves.}
For $u\neq0$, a single transverse traceless plane wave passes the necessary test \eqref{eq:obst}.
Indeed, the field depends only on $k_\lambda x^\lambda$ and its polarization is transverse to $k_\mu$, so that the first term of \eqref{eq:obst} is a gradient.
Therefore, we test the condition on two crossed waves.
In coordinates $(x^0;x^1,x^2,x^3)$, we take the only nonzero components to be
\begin{equation}\label{eq:packet}
h^{(1)}_{11}=-h^{(1)}_{22}=\cos(x^3-x^0),\qquad
h^{(1)}_{23}=h^{(1)}_{32}=\cos(x^1-x^0),
\end{equation}
i.e. one wave that propagates along $x^3$ and one that propagates along $x^1$.
On these waves, we have $I_2=2[\cos^2(x^3-x^0)+\cos^2(x^1-x^0)]$, $I_3=-3\cos(x^3-x^0)\cos^2(x^1-x^0)$ and $I_4=\tfrac12I_2^2$.
The plane waves \eqref{eq:packet} do not have Cauchy data of compact support, but on an open region of spacetime they coincide with a solution that does, which is sufficient for testing \eqref{eq:obst}.
Indeed, with $P_{ij}=\delta_{ij}\nabla^2-\dd_i\dd_j$, the operator $P_{ik}P_{jl}-\tfrac12P_{ij}P_{kl}$ maps symmetric tensors to transverse traceless ones and multiplies a transverse traceless plane wave of momentum $\mathbf p$ by $|\mathbf p|^4$.
For both the field and its initial time derivative, we divide the data of each wave by $|\mathbf p|^4$, multiply by a smooth compactly supported cutoff equal to one on a ball and apply this operator.
The resulting solution agrees with \eqref{eq:packet} locally because of the finite propagation speed.

In \eqref{eq:Vtr}, the term $b_5 I_4$ is independent of the trace, and hence $\Vr-b_5 I_4$ depends only on $I_2$ and $I_3$.
Thus, $\Vr_m$ is a combination of the monomials $I_2^jI_3^k$ with $2j+3k=m$, together with $I_4$ for $m=4$.
The simplest case, $\Vr_4\propto I_2^2$, shows how the condition fails.
Since the wave is transverse, the first term of \eqref{eq:obst} is then proportional to $t^{\mu\nu}\dd_\mu I_2$, whose only non-vanishing components on \eqref{eq:packet} are
\begin{equation}\label{eq:ex4}
\begin{aligned}
t^{\mu1}\dd_\mu I_2&=-2\cos(x^3-x^0)\,\sin2(x^1-x^0),\\
t^{\mu2}\dd_\mu I_2&=-2\cos(x^1-x^0)\,\sin2(x^3-x^0).
\end{aligned}
\end{equation}
This vector has no time component, so that, if it were a gradient, $y^{(3)}$ would have to be independent of time, whereas the spatial components of the vector depend on time.
Hence, it is not a gradient.
The obstruction arises because each wave is transverse to its own momentum but not to that of the other wave.

For the general case, we denote the two cosines in \eqref{eq:packet} by $f$ and $g$, respectively, and the spatial block of the wave by $H$.
For $P=\Vr_m$, regarded as a polynomial in $I_2$, $I_3$ and $I_4$ with partial derivatives denoted by subscripts, the spatial block of its derivative before projection to traceless tensors is
\[
 Y=2P_{I_2}H+3P_{I_3}H^2+4P_{I_4}H^3 .
\]
We differentiate before imposing $I_4=I_2^2/2$ on the wave.
Since the projection changes the divergence only by a gradient, \eqref{eq:obst} requires the unprojected divergence to be a gradient.
This divergence has zero time component, so that, if it is a gradient, its spatial components are independent of time.
Its first two spatial components are $g'\dd_g Y_{11}$ and $f'\dd_f Y_{32}$, where a prime denotes the derivative of a cosine with respect to its argument.
Time independence on an open set extends to the plane waves everywhere by analyticity of the trigonometric polynomials.
At each spatial point, each component vanishes at some time, when the corresponding sine vanishes.
Thus, both must vanish identically, and since the two phases are independent, $\dd_gY_{11}=\dd_fY_{32}=0$ as polynomial identities.

For each basis monomial, we form a column from the coefficients of $f^i g^{m-2-i}$ in $\dd_gY_{11}$ followed by those in $\dd_fY_{32}$, in each case with $i=0,\ldots,m-2$.
The following table gives, for each degree, a minor that uses all columns and the listed rows, numbered from zero.
\[
\begin{array}{clcr}
 m & \text{basis} & \text{rows} & \text{determinant}\\ \hline
 3 & I_3           & 2   & -3\\
 4 & I_2^2,I_4     & 1,4 & 128\\
 5 & I_2 I_3       & 4   & -12\\
 6 & I_2^3,I_3^2   & 1,3 & -3456\\
 7 & I_2^2 I_3     & 2   & -48\\
 8 & I_2^4,I_2 I_3^2 & 1,3 & -27648
\end{array}
\]
Since the determinants are nonzero, the columns are independent in each degree, and the identities force $\Vr_m$ to vanish.
Hence, a first nonzero $\Vr_m$ with $m\le8$ obstructs the expansion of the crossed waves at order $m-1$.

\emph{Potentials without obstruction.}
We now determine the potentials \eqref{eq:V} for which $\Vr_m$ vanishes for all $m\le8$, so that the test wave meets no obstruction through seventh order.
We first assume $u\neq0$.
From \eqref{eq:Vtr}, the stationary trace is $h_*(t)=-(a_2+\tfrac34a_3)I_2/u+O(t^3)$, and the first terms of the reduced potential are given by
\begin{equation}\label{eq:W34}
\Vr_3=a_3 I_3,\qquad
\Vr_4=\biggl[b_3-\frac{(a_2+\tfrac34a_3)^2}{2u}\biggr] I_2^2+b_5 I_4 .
\end{equation}
Their vanishing requires $a_3=b_5=0$ and $b_3=a_2^2/(2u)$.
Under these conditions, the next term is $\Vr_5=-a_2b_4 I_2 I_3/u$, and we distinguish two cases.

If $a_2=0$, we have $\Vr_5=0$ and $\Vr_6=-b_4^2 I_3^2/(2u)$, so that $b_4$ must vanish as well.
This leaves family (A) below.

If $a_2\neq0$, the condition $\Vr_5=0$ requires $b_4=0$.
Completing the square in \eqref{eq:V}, we can then write the potential as
\begin{equation}\label{eq:csq}
V=\frac u2\left(h+\frac{b_2}{a_2}h^2+\frac{a_2}{u}\tb{2}\right)^2
  +\left(a_1-\frac{u b_2}{a_2}\right)h^3
  +\left(b_1-\frac{u b_2^2}{2a_2^2}\right)h^4 .
\end{equation}
At the stationary trace, $h_*(t)=-(a_2/u)I_2+O(t^4)$, the expression inside the square is of order $h_*^2$ by the condition $y=0$, so that the square contributes to $\Vr$ only from order eight.
The cubic term outside the square therefore gives
\begin{equation}
\Vr_6=\left(a_1-\frac{u b_2}{a_2}\right)\left(-\frac{a_2}{u}\right)^3 I_2^3 .
\end{equation}
If this coefficient vanishes, the expression inside the square is of order $h_*^3$, and we have
\begin{equation}
\Vr_7=0,\qquad
\Vr_8=\left(b_1-\frac{u b_2^2}{2a_2^2}\right)\left(\frac{a_2}{u}\right)^4 I_2^4 .
\end{equation}
Thus, both coefficients outside the square must vanish, which leaves family (B) below.

For $u\neq0$, continuation of the localized wave of \eqref{eq:packet} through order seven thus requires the potential to belong to one of the two families
\begin{align}
\text{(A)}\qquad V&=\tfrac u2h^2+a_1h^3+b_1h^4+b_2h^2\tb{2},\label{eq:famA}\\
\text{(B)}\qquad V&=\tfrac u2\bigl(h+\kappa h^2+\gamma\tb{2}\bigr)^2,\qquad\gamma\neq0 ,\label{eq:famB}
\end{align}
where $\kappa=b_2/a_2$ and $\gamma=a_2/u$ in family (B).
In both families, the reduced potential vanishes identically, and the expansion then exists to all orders for every transverse traceless $h^{(1)}_{\mu\nu}$.

The two families have a common characterization.
For $u\neq0$, every potential can be written as
\begin{equation}\label{eq:square}
V=\Vr(t)+\tfrac u2\,\mathcal C^2,\qquad \mathcal C=h+O(h^2),
\end{equation}
with an analytic function $\mathcal C$ of $h_{\mu\nu}$, because $V-\Vr$ vanishes to second order at $h=h_*(t)$.
Thus, the reduced potential vanishes identically if and only if $V$ is a perfect square of this form.
In family (A), we have $\mathcal C=h\,[1+2(a_1h+b_1h^2+b_2\tb{2})/u]^{1/2}$, and in family (B), $\mathcal C$ is the polynomial in parentheses in \eqref{eq:famB}.
For such a potential, the source is $J^{\mu\nu}=u\,\mathcal C\,\dd\mathcal C/\dd h_{\mu\nu}$, which vanishes where $\mathcal C=0$, and the existence of the expansion can be seen directly.
In family (A), every term contains the trace at least twice, so that $J^{\mu\nu}$ is proportional to $h$, and every solution of the free equations in the gauge $h=0$ solves the full equations.
In family (B), we start with the free Fierz--Pauli wave and impose $\mathcal C=0$ order by order by a transformation with only $\xi_0$ nonzero.
At each order $n\ge2$, the change in $\mathcal C^{(n)}$ is $-2\dd_0\xi_0^{(n)}$, so that a time integral cancels the known source while preserving spatial decay on a finite time interval.
On these solutions, the source vanishes, and the waves do not interact.

For $u=0$, the trace cannot be adjusted at lowest order, and the first nonlinear term of $\dd_\mu J^{\mu\nu}$ has to vanish on the free wave itself.
At order two, the degree-three test above forces $a_3=0$.
The remaining $a_2\dd^\nu I_2$ on \eqref{eq:packet} must also vanish, which gives $a_2=0$.
The cubic potential is now proportional to $h^3$, so that its source first contributes at order four or higher.
At order three the degree-four test gives $b_3=b_5=0$, and the remaining $b_4\dd^\nu I_3$ requires $b_4=0$.
This leaves family (A) with $u=0$, for which free transverse traceless waves are exact solutions.
In particular, for the pseudo-linear terms the expansion fails at second order for $c_3\neq0$ and at third order for $c_3=0$, $c_4\neq0$.

Thus, for the potential \eqref{eq:V}, every prescribed spatial transverse traceless wave admits a formal continuation if and only if the potential belongs to family (A) or (B). In both cases, it admits a free continuation.
For $u\neq0$, this is equivalent to $\Vr\equiv0$.
In all other cases, the test wave \eqref{eq:packet} encounters an obstruction at seventh order or earlier.

\emph{Comparison with the count of degrees of freedom.}
Family (A) with $b_2\neq0$ and family (B) admit a free continuation although they depend on more than the trace, while section~\ref{sec:six} gives weak static solutions of both families with six local degrees of freedom.
At $h_{0i}=0$, the spatial block of \eqref{eq:W} is $W_{ij}=-4b_2\,h^2\delta_{ij}$ for (A) and $W_{ij}=-4u\gamma\,\mathcal C\,\delta_{ij}$ for (B), so that its invertibility requires $h\neq0$ and $\mathcal C\neq0$, respectively, whereas the free continuations have $h=0$ and $\mathcal C=0$.

Suitable decay at spatial infinity selects the free branch.
For $u\neq0$, we write $J^{\mu\nu}=\sigma M^{\mu\nu}$, where $\sigma=h$ in (A) and $\sigma=\mathcal C$ in (B).
In both cases, $M^{\mu\nu}$ is analytic in the fields with $M^{\mu\nu}(0)=u\eta^{\mu\nu}$ and hence invertible for sufficiently weak fields.
Equation~\eqref{eq:bianchi} then gives
\[
 \dd_\lambda\sigma=-B_\lambda\sigma,\qquad
 B_\lambda=(M^{-1})_{\lambda\nu}\dd_\mu M^{\mu\nu}.
\]
If $M$ remains invertible along a path to spatial infinity and $B_\lambda dx^\lambda$ is absolutely integrable there, $\sigma\to0$ implies $\sigma=0$ all along the path.
Along a spatial ray on a weak solution, it suffices to have $h_{\mu\nu}=O(r^{-\delta})$ and all first derivatives $O(r^{-1-\delta})$ as $r=|\mathbf x|\to\infty$, with $\delta>0$.
The vanishing of $\sigma$ then extends along finite paths throughout the connected region of invertibility, where the equations reduce to the free Fierz--Pauli equations with $\sigma=0$.
Likewise, for weak one-coordinate fields of the form \eqref{eq:plane}, $v_3=\sigma M^{33}=0$ already forces $\sigma=0$.
The construction of appendix~\ref{app:static} avoids this restriction by using data that depend on $x^1$.
The transport argument need not apply to family (A) with $u=0$.

The count in the vacuum, the perturbative expansion and the count on nearby solutions are thus three different pieces of information.
In summary, with the Fierz--Pauli kinetic term and without auxiliary fields, only the functions of the trace keep two degrees of freedom throughout a neighbourhood of the vacuum, and they leave the graviton free.
Every other potential admits arbitrarily weak local solutions with five or six degrees of freedom.
For \eqref{eq:V}, the formal continuation of prescribed spatial transverse traceless waves either fails for the crossed waves at a finite order or admits a free branch for all waves.
These results are summarized in table~\ref{tab:fam}.

\begin{table}[t]
\centering\small
\setlength{\tabcolsep}{3pt}
\begin{tabular}{@{}lcccl@{}}
\toprule
potential & rank of $Z$ & vacuum & weak fields & expansion \\
\midrule
$V=0$ & $0\to0$ & $(8,0)$, 2 & $(8,0)$, 2 & free \\
$U(h)$, $u\neq0$ & $1\to1$ & $(7,2)$, 2 & $(7,2)$, 2 & free \\
$U(h)\not\equiv0$, $u=0$ & $0\to1$ & $(8,0)$, 2 & $(7,2)$, 2 & free \\
$c_3e_3+c_4e_4\not\equiv0$ & $0\to3$ & $(8,0)$, 2 & $(0,10)$, 5 & fails at order 2 or 3 \\
(A) with $b_2\neq0$, (B) & $\{0,1\}\to4$ & $(8,0)$ or $(7,2)$, 2 & $(0,8)$, 6 & free branch \\
remaining $V$ in \eqref{eq:V} & $\{0,1\}\to4$ & $(8,0)$ or $(7,2)$, 2 & $(0,8)$, 6 & fails by order 7 \\
\bottomrule
\end{tabular}
\caption{Potentials added to the Fierz--Pauli action. The rank of \eqref{eq:Z} for timelike $k_\mu$ is given in the vacuum and at generic weak fields. The next two columns give $(F,S)$ and the local number of degrees of freedom in the quadratic vacuum theory and on regular weak backgrounds. For nonzero $U(h)$, the latter count assumes $U''(h)\neq0$. For the pseudo-linear terms, it holds on the annular solutions of appendix~\ref{app:radial}, and for the last two rows on the static solutions of section~\ref{sec:six}. In these rows, the alternatives in the vacuum correspond to $u=0$ and $u\neq0$, respectively. The last row excludes all trace potentials. The final column concerns formal continuation of prescribed spatial transverse traceless waves. Failure is tested on the localized waves of \eqref{eq:packet}.}
\label{tab:fam}
\end{table}

\section{Mixed constraints and auxiliary fields}\label{sec:mixed}

In section~\ref{sec:pot}, the strong coupling arose because a potential turns the first-class constraints of the Fierz--Pauli theory into second-class constraints on weak backgrounds.
In this section, we investigate whether this strong coupling can be avoided by changing the constraint structure of the free theory or by adding auxiliary fields.
We consider three possibilities.
In section~\ref{sec:quad}, we examine quadratic actions of $h_{\mu\nu}$ alone in which first-class constraints are replaced by second-class ones, and find that a healthy massless graviton is obtained only with TDiff.
In section~\ref{sec:aux}, we consider algebraic auxiliary fields and a scalar multiplier, and examine when their elimination leaves an interaction of the graviton.
In section~\ref{sec:mixing}, we show that quadratic derivative mixing with a scalar preserves TDiff and that mixing with a single vector gives indefinite energy whenever it breaks TDiff.

\subsection{Constraint structures of the quadratic action}\label{sec:quad}

In this subsection, we ask whether the quadratic action of $h_{\mu\nu}$ alone can describe a healthy massless graviton with a constraint structure other than that of the Fierz--Pauli theory.
Since the number of degrees of freedom is $10-F-S/2$, a necessary condition for two degrees of freedom is $2F+S=16$, i.e. $(F,S)=(8,0)$, $(7,2)$, $(6,4)$, \dots, $(0,16)$.
The Fierz--Pauli theory realizes $(8,0)$, and $(7,2)$ with the $u$ term.
One may ask whether the pairs with $F<7$, in which more of the gauge redundancy is replaced by second-class constraints, can be realized as well.
To answer this question, we consider the kinetic term \eqref{eq:Lkin} with the mass term $-\tfrac u2h^2$, for which representative cases are listed in table~\ref{tab:quad} (see also refs.~\cite{VanNieuwenhuizen:1973fi,Alvarez:2006uu,Naruko:2018akp}).
For each case, the table gives the constraints, the number of degrees of freedom and whether the theory is healthy. The counting is described in appendix~\ref{app:dirac}.
Here, we call a theory healthy if all its propagating modes have positive energy, real frequencies and simple poles.
\begin{table}[t]
\centering\small
\setlength{\tabcolsep}{5pt}
\begin{tabular}{@{}llc@{}}
\toprule
quadratic action & $(F,S)$, d.o.f. & healthy \\
\midrule
Fierz--Pauli, $\beta=a=b=1$ & $(8,0)$, 2 & yes \\
Fierz--Pauli $-\tfrac u2h^2$ & $(7,2)$, 2 & yes \\
$\beta=1$, $a=\tfrac12$, $b=\tfrac38$ (TDiff and Weyl) & $(8,0)$, 2 & yes \\
the same with $-\tfrac u2h^2$ & $(7,2)$, 2 & yes \\
$\beta=1$, $a=1$, $b=0$ (TDiff) & $(7,0)$, 3 & yes, one extra scalar \\
$\beta=1$, $a=b=\tfrac12$ (TDiff) & $(7,0)$, 3 & no, one mode of negative energy \\
$\beta=a=0$, $b>\tfrac14$ & $(0,0)$, 10 & no, four modes of negative energy \\
$\beta=a=0$, $b<\tfrac14$ & $(0,0)$, 10 & no, three modes of negative energy \\
$\beta=a=0$, $b=\tfrac14$ & $(1,0)$, 9 & no, three modes of negative energy \\
$\beta=\tfrac12$, $a=\tfrac23$, $b=-\tfrac37$ & $(0,0)$, 10 & no, negative energy and a higher-order pole \\
Fierz--Pauli with Fierz--Pauli mass & $(0,10)$, 5 & yes, massive \\
\bottomrule
\end{tabular}
\caption{Constraint structure of Lorentz-invariant quadratic actions for $h_{\mu\nu}$ alone. We take $u=0$ unless the trace term is shown, in which case $u\ne0$. The last row has a positive Fierz--Pauli mass squared. Section~\ref{sec:gf} gives the signature of the kinetic form for $\beta=a=0$ and general $b$.}
\label{tab:quad}
\end{table}
We find that, among these cases, a massless spectrum that contains only helicity $\pm2$ is obtained only for $(8,0)$ and $(7,2)$, both of which have $\beta=1$.
In all the other cases, additional modes propagate or the graviton is massive.
The table can be understood from the following two facts, which concern the kinetic terms with and without TDiff, respectively.

\emph{Kinetic terms with TDiff.}
For $\beta=1$, the kinetic term is invariant under TDiff, and we have
\begin{equation}\label{eq:Delta}
\begin{gathered}
\mathcal L_{\rm kin}(1,a,b)=\LFP\bigl[h_{\mu\nu}+\tfrac12(a-1)\eta_{\mu\nu}h\bigr]+\tfrac12\Delta\,\dd_\mu h\,\dd^\mu h,\\
\Delta=b-\tfrac12(3a^2-2a+1).
\end{gathered}
\end{equation}
For $\Delta=0$, this is the Fierz--Pauli kinetic term for the field in brackets.
For $a\neq\tfrac12$, this field differs from $h_{\mu\nu}$ only by a rescaling of the trace.
For $a=\tfrac12$, it is the traceless part of $h_{\mu\nu}$, so that the kinetic term does not contain the trace and is invariant under Weyl transformations as well.
In both cases, only the two helicities $\pm2$ propagate.
For $\Delta\neq0$, the trace is an additional scalar, whose kinetic energy is positive for $\Delta<0$ and negative for $\Delta>0$.
This accounts for the first six rows of table~\ref{tab:quad}, in which $\Delta=0$ for the first four, $\Delta=-1$ for the fifth and $\Delta=\tfrac18$ for the sixth.

\emph{Kinetic terms without TDiff.}
For $\beta\neq1$, TDiff is lost and generically all ten components propagate.
The fact that some of them are not healthy can be seen in the helicity-$\pm1$ sector.
Let us consider a standing wave of helicity $\pm1$ with wave number $k$ along $x^3$, namely $h_{13}=v(t)\cos kx^3$ and $h_{01}=w(t)\sin kx^3$, with all other components equal to zero.
The Lagrangian $\mathcal L_{\rm kin}(\beta,a,b)-\tfrac u2h^2$ averaged over $x^3$ is then given, up to a total derivative, by
\begin{equation}\label{eq:hel1}
L=\tfrac12\bigl(\dot v-k\,w\bigr)^2+\tfrac12(\beta-1)\bigl(\dot w+k\,v\bigr)^2 ,
\end{equation}
independently of $a$, $b$ and $u$, since the trace of this field vanishes.
For $\beta=1$, it is invariant under $v\to v+k\lambda$, $w\to w+\dot\lambda$ with an arbitrary function $\lambda(t)$, and the sector is pure gauge.
For $\beta\neq1$, both $v$ and $w$ are dynamical, and for solutions proportional to $e^{-i\omega t}$ the characteristic polynomial of their equations is $(\beta-1)(\omega^2-k^2)^2$.
The sector is then never healthy.
For $\beta=0$, it consists of two oscillators whose energies have opposite signs, while for the other values of $\beta$ the pole is double and there are solutions that grow linearly in time.
Moreover, the Hamiltonian of \eqref{eq:hel1}, $\tfrac12p_v^2+\tfrac{p_w^2}{2(\beta-1)}+k\,(w\,p_v-v\,p_w)$, depends on $v$ and $w$ only linearly and is therefore indefinite for every $\beta\neq1$.
This includes $\beta>1$, where both terms of \eqref{eq:hel1} are positive.
This is the helicity-1 part of the statement of ref.~\cite{Alvarez:2006uu} that stability and the absence of ghosts require TDiff.

\emph{Potentials for the kinetic terms with TDiff.}
We next ask which parts of the argument of section~\ref{sec:pot} apply to other kinetic terms with $\beta=1$.
The field equations of $\mathcal L_{\rm kin}(1,a,b)-V$ imply, in place of \eqref{eq:bianchi},
\begin{equation}\label{eq:bianchiT}
\dd_\mu J^{\mu\nu}=\dd^\nu\bigl[(a-1)\,\dd_\mu\dd_\rho h^{\mu\rho}+(a-b)\,\Box h\bigr] ,
\end{equation}
so that the divergence of the source is now a gradient.
For $a=b=1$, the right-hand side vanishes, and \eqref{eq:bianchi} is recovered.
For a transverse parameter, the change of the action still comes entirely from the potential, and the quadratic form \eqref{eq:Z} on the directions $k\!\cdot\!\zeta=0$ vanishes in the vacuum.
For $k_\mu=\delta_\mu^0$, the corresponding block of \eqref{eq:W} is $W_{ij}=4Z^{ij}$.
By \eqref{eq:Wdiag} and permutation symmetry, this block is generically invertible on diagonal fields unless $V=U(h)$. For the pseudo-linear terms, it equals $2A_{ij}$.
The implications for the constraints depend on the kinetic term.

Let $H_{\mu\nu}$ denote the field in brackets in \eqref{eq:Delta}.
For $\Delta=0$ and $a\ne\tfrac12$, the change of variables to $H_{\mu\nu}$ is invertible and preserves the assumed form of the quadratic potential, so that the classification of section~\ref{sec:pot} applies in these variables.
For $\Delta=0$ and $a=\tfrac12$, the trace is absent from the kinetic term. Its equation is $\dd V/\dd h=0$ at fixed traceless part, and for $u\ne0$ the remaining potential is precisely \eqref{eq:Vred}.
In particular, a perfect square \eqref{eq:square} leaves a free traceless field even though $W_{ij}$ need not vanish off the constraint surface.

For $\Delta\ne0$, we can use $H_{ij}$, $h$ and $h_{0i}$ as independent variables, since $H_{00}=H_{ii}-(2a-1)h$ and $H_{0i}=h_{0i}$.
By \eqref{eq:Lcan} and \eqref{eq:Delta}, the velocity Hessian for $(H_{ij},h)$ is invertible and the free Hamiltonian is linear in $h_{0i}$.
Thus, only the three momenta of $h_{0i}$ are primary constraints, and their brackets with the three secondary constraints give $W_{ij}$ up to a sign.
Where this block is invertible, all six constraints are second class and seven degrees of freedom remain.
Such points occur on weak local solutions for every potential that is not a function of the trace. Indeed, for spatially homogeneous diagonal fields, the off-diagonal equations hold by reflection symmetry, and the four diagonal equations are regular ordinary differential equations.
We can therefore prescribe arbitrarily small diagonal initial values with invertible $W_{ij}$ and vanishing initial velocities.

For $V=U(h)$, the equations obtained from \eqref{eq:Delta} have the form $\mathcal E^{\mu\nu}[H]=\eta^{\mu\nu}B$ for a scalar $B$.
By the Fierz--Pauli identity, $B$ is constant, hence zero for fields and derivatives that vanish at spatial infinity.
The remaining scalar equation is $-\Delta\,\Box h=U'(h)$.
Thus, for $\Delta<0$, the graviton is free and the scalar has positive kinetic energy, with mass squared $-u/\Delta$ at the vacuum.

\emph{Little-group argument.}
The need for a gauge redundancy in the free theory does not depend on the form of the action, since it also follows from the little-group argument of section~\ref{sec:hel}.
Let us consider a free theory with a positive-definite space of physical states on which the Poincar\'e group acts unitarily.
Suppose that the field itself is a Lorentz-covariant tensor operator on this physical space, as would be the case for a local tensor field quantized there with only second-class constraints.
As demonstrated in ref.~\cite{Weinberg:1964ev}, a field that transforms in the representation $(A,B)$ of the Lorentz group has non-vanishing matrix elements only between the vacuum and massless one-particle states of helicity $B-A$.
A symmetric tensor transforms in the representation $(1,1)\oplus(0,0)$ and thus creates no particle of helicity $\pm2$.
A description of the helicity-$\pm2$ pole by a covariant $h_{\mu\nu}$ thus requires a redundancy, which by \eqref{eq:null} includes the on-shell shifts $k_\mu\zeta_\nu+\zeta_\mu k_\nu$ with $k\!\cdot\!\zeta=0$.
Adding auxiliary fields cannot evade the argument if eliminating the constraints would still leave $h_{\mu\nu}$ as a local covariant operator on the physical space.
A related restriction follows from ref.~\cite{Weinberg:1980kq} when there is a Lorentz-covariant conserved energy-momentum tensor whose charges generate translations on physical states.
Neither argument fixes the off-shell algebra of constraints in an enlarged field space.
In the following two subsections, we therefore examine how this redundancy is realized in explicit theories with additional fields.

\subsection{Algebraic auxiliary fields and multipliers}\label{sec:aux}

Here, we return to the Fierz--Pauli kinetic term and consider auxiliary fields with an invertible algebraic Hessian and then a scalar multiplier that fixes the trace as a function of the traceless part.
In the first case, elimination gives a potential for $h_{\mu\nu}$ alone, while in the second the interaction is governed by the restriction of the potential to the constraint surface.

\emph{Elimination of algebraic fields.}
Let us consider a potential $V(h_{\mu\nu},\chi)$ that depends on auxiliary fields $\chi$.
If its Hessian with respect to $\chi$ is non-degenerate at the origin, the equations $\dd V/\dd\chi=0$ and the vanishing of the momenta of $\chi$ are second-class constraints.
Eliminating $\chi$ then gives an analytic Lorentz-invariant potential $V_{\rm eff}(h_{\mu\nu})$.
The classification of section~\ref{sec:class} applies provided the origin remains stationary and the quadratic part is still of the form $\tfrac12u_{\rm eff}h^2$.
The seventh-order bound of section~\ref{sec:wave} assumes in addition that $V_{\rm eff}$ has degree at most four.
The count of degrees of freedom can also be obtained without eliminating $\chi$.
Like the components $h_{0\mu}$, the fields $\chi$ have vanishing conjugate momenta, so that $W$ is replaced by the matrix of second derivatives of $V$ with respect to $(h_{0\mu},\chi)$.
Where this matrix is invertible, all constraints are second class and six degrees of freedom propagate, whatever the number of auxiliary fields.
Therefore, algebraic fields can lower the count only where this matrix is degenerate.
The degenerate cases that we examine below are a scalar multiplier and a perfect square, and we do not attempt a classification.

\emph{Three examples.}
The following three examples illustrate what algebraic fields can and cannot achieve.
First, an auxiliary field can make a function of the trace look like a potential with non-trace vertices, i.e. vertices that do not depend on the trace alone.
For example, we take an auxiliary scalar of dimension two with potential $V+\chi\,(d_1h+d_2h^2+d_3\tb{2})+\tfrac12\chi^2$, for which the effective potential is $V-\tfrac12(d_1h+d_2h^2+d_3\tb{2})^2$.
It reduces to a function of the trace only if $a_2=d_1d_3$, $a_3=0$, $b_2=d_2d_3$, $b_3=\tfrac12d_3^2$, $b_4=b_5=0$.
The parent potential is then a perfect square plus $U(h)$, which shows that its non-trace vertices are artefacts of the choice of variables.

Second, auxiliary fields can postpone the breakdown of the expansion of section~\ref{sec:wave}.
In general, $V_{\rm eff}$ is not a polynomial, and the order at which the expansion breaks down is no longer bounded by seven.
For instance, for a scalar $\chi$ of dimension one, the potential
\begin{equation}
V=\tfrac{u_1}2\bigl(h-\gamma_1I_2\bigr)^2+\tfrac{u_2}2\bigl(\chi-\gamma_2h^2\bigr)^2+\delta\,\chi^4
\end{equation}
contains, when the squares are expanded, only couplings of non-negative dimension.
For $u_1u_2\ne0$, eliminating $\chi$ and the trace at their stationary values gives $\chi=\gamma_2h^2+\dots$ and $h=\gamma_1I_2+\dots$, so that the two squares vanish at lowest order and only the last term contributes.
For $\delta\gamma_1\gamma_2\ne0$, the reduced potential starts with $\Vr_{16}=\delta\,(\gamma_2\gamma_1^2)^4I_2^8$, which obstructs the expansion with the first-order term \eqref{eq:packet} at order 15.
Indeed, as in \eqref{eq:ex4}, the first term of \eqref{eq:obst} is proportional to $t^{\mu\nu}\dd_\mu I_2^7$ on these waves. It has no time component and depends on time, so that it is not a gradient.

Third, auxiliary fields can also remove the breakdown, but in the following example the waves are then free.
For a scalar $\chi$ of dimension zero with the potential
\begin{equation}\label{eq:detex}
V=\tfrac u2h^2+\tfrac12\Lambda^4\chi^2-g\,\chi\,\det h^\mu{}_\nu ,\qquad
V_{\rm eff}=\tfrac u2h^2-\frac{g^2}{2\Lambda^4}\,\bigl(\det h^\mu{}_\nu\bigr)^2 ,
\end{equation}
all couplings have non-negative dimension.
For $u\ne0$ and $g\ne0$, the reduced potential starts with $\Vr_8=-(g^2/2\Lambda^4)(\det t)^2$, where $\det t=\tfrac18(I_2^2-2I_4)$.
However, a field with $h_{0\mu}=0$ and $h=0$ has $\det h^\mu{}_\nu=0$. Both contributions to $J^{\mu\nu}$ then vanish, so that every free wave in this gauge is an exact solution.
The condition \eqref{eq:obst} is satisfied trivially, because $\Vr_8$ vanishes to second order on these fields.
Thus, for potentials beyond quartic order, a non-vanishing reduced potential is not sufficient for an obstruction, and we do not have a classification of the analytic potentials for which the expansion exists.
The example is of the same kind as the families (A) and (B), in that the potential is quadratic in functions that vanish on the free waves, which are $h$ and $\det h^\mu{}_\nu$ in the present case.
The waves do not interact, and since $V_{\rm eff}$ is neither a function of the trace nor pseudo-linear, we have $\det W\neq0$ at generic weak configurations.

\emph{Scalar multiplier.}
Next, we consider a scalar multiplier $\sigma$ that imposes the nonlinear constraint $\mathcal C=0$, where $\mathcal C=h+O(h^2)$ is a function of $h_{\mu\nu}$.
The Lagrangian is $\mathcal L=\LFP-\sigma\,\mathcal C$, and the preceding argument does not apply to it, because the action is linear in $\sigma$.
The field equations are $\mathcal C=0$ and $\mathcal E^{\mu\nu}=\sigma M^{\mu\nu}$, where $M^{\mu\nu}=\dd\mathcal C/\dd h_{\mu\nu}=\eta^{\mu\nu}+O(h)$.
Thus, the source is $J^{\mu\nu}=\sigma M^{\mu\nu}$, and the condition \eqref{eq:bianchi} becomes
\begin{equation}\label{eq:transport}
\dd_\mu\bigl(\sigma M^{\mu\nu}\bigr)=0,\qquad\text{that is,}\qquad \dd_\nu\sigma=-\sigma\,(M^{-1})_{\nu\rho}\,\dd_\mu M^{\mu\rho}.
\end{equation}
On a connected region where $M$ is invertible, integration along any curve determines $\sigma$ from its value at one point. Thus, $\sigma$ vanishes everywhere or nowhere on the region.
Suppose that along a curve to spatial infinity the fields approach the vacuum, $\mathcal E^{\mu\nu}\to0$ and the coefficient of $\sigma$ in \eqref{eq:transport} contracted with the tangent is absolutely integrable.
Then $\sigma\to0$ there, and the finite integrating factor implies $\sigma=0$ throughout the region.
The tensor then solves the free equations with the nonlinear gauge condition $\mathcal C=0$.

For $\sigma\ne0$, the five equations for $h_{0\mu}$ and $\sigma$ are generically invertible on the constraint surface if this surface differs from $h=0$.
Indeed, on a diagonal field, $\mathcal C=0$ fixes the eigenvalue $x_0$ as a function of $x_i$, since $\mathcal C_0=\dd\mathcal C/\dd x_0$ is close to one.
The Hessian of $\sigma\mathcal C$ in $(h_{00},\sigma)$ has determinant $-\mathcal C_0^2$. By \eqref{eq:Wdiag}, the entry for $h_{0i}$ vanishes identically only if $\mathcal C_i=\mathcal C_0$ on the surface, i.e. $\dd x_0/\dd x_i=-1$.
By permutation symmetry, this would hold for every $i$, giving $h=0$.
Thus, where the Hessian is invertible, there are ten second-class constraints on eleven fields, leaving six degrees of freedom.
For $\mathcal C=h\,B$ with $B=1+O(h)$, the factor $B$ can instead be absorbed in $\sigma$, leaving the linear constraint $h=0$.

\emph{Multiplier with a potential.}
Let us now add a potential to the multiplier, $\mathcal L=\LFP-V-\sigma\,\mathcal C$.
The condition \eqref{eq:bianchi} then reads $\dd_\mu(J^{\mu\nu}+\sigma M^{\mu\nu})=0$ with $J^{\mu\nu}=\dd V/\dd h_{\mu\nu}$, so that $\sigma=0$ is in general no longer a solution.
Since $\mathcal C=h+O(h^2)$, the constraint fixes the trace as an analytic function of the traceless part, $h=h_{\mathcal C}(t)=O(t^2)$, and we can write $V=V_{\mathcal C}(t)+Q\,\mathcal C$, where $V_{\mathcal C}(t)=V(t,h_{\mathcal C}(t))$ is the restriction of the potential to the surface $\mathcal C=0$ and $Q$ is an analytic function of $h_{\mu\nu}$.
With $\sigma'=\sigma+Q$, the multiplier term is $-\sigma'\mathcal C$ and only $V_{\mathcal C}$ remains. For $V_{\mathcal C}=0$, we recover the preceding case.
For $V_{\mathcal C}\neq0$, the source is $\dd V_{\mathcal C}/\dd t_{\mu\nu}+\sigma'M^{\mu\nu}$.
We take the perturbative coefficients of $\sigma'$ to vanish at spatial infinity, so that the lower-order integration constants vanish.
The argument leading to \eqref{eq:obst} then applies with $\sigma'$ in place of $y$ and $V_{\mathcal C}$ in place of $\Vr$.
For the potential \eqref{eq:V} and $\mathcal C=h+\kappa h^2+\gamma\tb{2}$, we find
\begin{equation}\label{eq:VC34}
V_{\mathcal C,3}=a_3 I_3,\qquad
V_{\mathcal C,4}=\bigl[b_3-\gamma\bigl(a_2+\tfrac34a_3\bigr)+\tfrac u2\gamma^2\bigr] I_2^2+b_5 I_4 .
\end{equation}
For $\gamma=0$, the branch through the origin is $h_{\mathcal C}=0$, so that these two terms exhaust the restriction.
For $\gamma\ne0$, we use $I_2=-[h+(\kappa+\gamma/4)h^2]/\gamma$ on the surface in \eqref{eq:Vtr} and obtain
\[
 V_{\mathcal C}=P_4(h)+[a_3+(b_4+b_5)h]I_3+b_5I_4,\qquad h=h_{\mathcal C}(t),
\]
where $P_4$ has degree at most four. Since $h_{\mathcal C}=-\gamma I_2+O(t^4)$ and $I_2,I_3,I_4$ are independent invariants, a nonzero restriction has a first nonzero term of degree at most eight.
This term is of the form tested in section~\ref{sec:wave}.
Therefore, either the potential has the form $Q\,\mathcal C$ and is absorbed in the multiplier, or the expansion with the first-order term \eqref{eq:packet} fails at seventh order or earlier.
For example, a function of the trace with $u\neq0$, which leaves the graviton free in the absence of the constraint, obstructs the expansion at third order for $\gamma\neq0$, because the constraint replaces the trace by $-\gamma I_2+\dots$.

When $V_{\mathcal C}\ne0$, we can also count the degrees of freedom on weak solutions.
For fields that depend on time alone, the reduction of appendix~\ref{app:weak} applies with $V+\sigma\,\mathcal C$ in place of $V$.
For a diagonal field with the eigenvalues $x_\mu$ of $h^\mu{}_\nu$, the constraint fixes $x_0$, the equation for $h_{00}$ fixes $\sigma$, and the spatial eigenvalues obey the equations of \eqref{eq:hom} with the potential $v_{\mathcal C}(x_i)$, which is $V_{\mathcal C}$ evaluated on these fields.
By \eqref{eq:Wdiag}, the matrix of second derivatives of $V+\sigma\,\mathcal C$ with respect to $(h_{0\mu},\sigma)$ then has the entries $W_{ii}=2\,(\dd v_{\mathcal C}/\dd x_i)/(x_0-x_i)$ and an invertible block for $h_{00}$ and $\sigma$.
Since $v_{\mathcal C}$ is symmetric in the $x_i$, these entries are nonzero at generic points unless $V_{\mathcal C}$ vanishes, and six degrees of freedom then propagate on solutions arbitrarily close to the vacuum, as in section~\ref{sec:six}.
For instance, adding $-\sigma h$ to the pseudo-linear terms gives $V_{\mathcal C}=\tfrac13c_3I_3+c_4\det t$ and raises the number of degrees of freedom from the five of section~\ref{sec:trace} to six, because $\chi_0\approx0$ then determines $\sigma$ and no longer constrains $(h_{ij},\pi_{ij})$.

\emph{Perfect squares.}
Returning to $V=0$, we note that adding a function of $\sigma$ alone to the potential leaves \eqref{eq:transport} unchanged.
If its second derivative is nonzero, we can eliminate $\sigma$ locally and obtain a potential that depends only on $\mathcal C$, as in the case of the algebraic auxiliary fields considered above.
For example, adding $-\sigma^2/(2u)$ gives the perfect square $V=\tfrac u2\,\mathcal C^2$ after eliminating $\sigma$, of which family (B) is the polynomial case.
In this case, \eqref{eq:bianchi} is the transport equation \eqref{eq:transport} with $\sigma$ replaced by $u\,\mathcal C$.
Under the boundary and integrability conditions following \eqref{eq:transport}, we have $\mathcal C=0$ and the square imposes a nonlinear gauge condition on the free equations.
If $\mathcal C$ depends on the traceless part, however, the same theory has six degrees of freedom on the weak local solutions of section~\ref{sec:six}, which need not satisfy the boundary conditions used in the transport argument.

We also note that the additional degrees of freedom of a perfect-square potential can be removed by a compensating change of the kinetic term.
The action
\begin{equation}\label{eq:comp}
\mathcal L=\LFP\bigl[h_{\mu\nu}+\tfrac14\eta_{\mu\nu}\,(\mathcal C-h)\bigr]-\tfrac u2\,\mathcal C^2
\end{equation}
has a modified kinetic term and, for $u\ne0$, two degrees of freedom near the vacuum.
However, it is the trace theory of section~\ref{sec:trace} in different variables.
Indeed, the tensor in the argument of $\LFP$ has trace $\mathcal C$, and since $\mathcal C=h+O(h^2)$, the change of variables from $h_{\mu\nu}$ to this tensor is locally invertible near the vacuum.
In the new variables, the graviton is free, and the non-trace vertices of \eqref{eq:comp} are again artefacts of the choice of variables.

\subsection{Derivative mixing with auxiliary fields}\label{sec:mixing}

In this subsection, we ask whether a mixing with auxiliary fields through derivatives can remove the transverse gauge symmetry while retaining a healthy massless graviton.
We consider local Lorentz-invariant quadratic actions with at most two derivatives, with tensor part $\LFP-\tfrac u2 h^2$ and one additional scalar or vector. We allow the additional field to have a kinetic term of its own.

For $k^2\ne0$, we use the decomposition of the fields into components of spin 2, 1 and 0 with respect to the momentum $k$ \cite{VanNieuwenhuizen:1973fi}.
The kinetic matrix of a Lorentz-invariant quadratic action is block diagonal in this decomposition, i.e. it does not mix components of different spin.
The transverse gauge modes $k_\mu\xi_\nu+\xi_\mu k_\nu$ with $k\!\cdot\!\xi=0$ are the spin-1 component of $h_{\mu\nu}$, and the Fierz--Pauli kinetic term and the $u$ term vanish on them.
Thus, these modes are affected only by a mixing with a spin-1 component of the auxiliary field.

\emph{Scalar.}
A scalar has no spin-1 component and mixes only with the spin-0 components, so that every mixing with a scalar preserves TDiff.

\emph{Vector.}
For a single vector, the relevant component is transverse to $k$. We take the tensor and vector amplitudes along $k_\mu\xi_\nu+\xi_\mu k_\nu$ and $\xi_\mu$, respectively, with $k\!\cdot\!\xi=0$.
With no overall factor of $\tfrac12$, the spin-1 block of the quadratic form per unit $\xi\!\cdot\!\xi$ is
\begin{equation}\label{eq:block}
\begin{pmatrix}0&m\\ m^*&K_A\end{pmatrix},\qquad m=-\tfrac i2\,c_1\,k^2 ,
\end{equation}
where $c_1$ is the coefficient of $\dd^\mu h_{\mu\nu}A^\nu$ and $K_A$ is the transverse vector coefficient. The other mixing, $\dd_\nu h\,A^\nu$, drops out.
The first diagonal entry vanishes because the gauge modes have no kinetic term of their own.
For $c_1=0$, TDiff is unbroken. For $c_1\ne0$, the determinant is $-|m|^2$, so that even a simultaneous transformation of $A_\mu$ cannot restore the symmetry at generic momentum.

Since the spin decomposition becomes singular on the light cone, we determine the sign of the energy by returning to the standing wave of \eqref{eq:hel1}, with $k$ now denoting its spatial wave number.
Adding $A_1=A(t)\sin kx^3$ and writing $g=c_1/2\ne0$, we obtain
\[
 L=\tfrac12(\dot v-kw)^2-gA(\dot w+kv)
       +\tfrac{\rho}{2}\dot A^2-\tfrac12D(k)A^2 ,
\]
where $\rho$ and $D(k)$ specify the transverse part of the vector action.
For $\rho\ne0$, the primary constraint $p_w+gA\approx0$ and its preservation condition $-kp_v+gp_A/\rho\approx0$ have Poisson bracket $g^2/\rho$.
For $\rho=0$, the two primary constraints $p_w+gA\approx0$ and $p_A\approx0$ have bracket $g$.
In both cases, the Hamiltonian on the constraint surface is
\[
 H_{\rm red}=\tfrac12(1+\rho k^2/g^2)p_v^2
          +kwp_v-kvp_w+\frac{D(k)}{2g^2}p_w^2 .
\]
The four variables in this expression can be varied independently.
For $k\ne0$, we can set $p_w=0$, keep $p_v\ne0$ fixed and vary $w$ to obtain either sign.
Thus, the helicity-1 sector has indefinite energy whenever this mixing breaks TDiff.

\emph{Other multiplets.}
For a multiplet with several spin-1 components of the same parity as $\xi_\mu$, $m$ becomes a row vector and $K_A$ a matrix.
Where $K_A$ is invertible, the block has a null direction with a nonzero tensor component if and only if $m\,K_A^{-1}m^\dagger=0$.
This is a test at generic momentum, and for a local symmetry the compensating transformation of the other fields must also be local.
A classification of such multiplets remains open.

In summary, TDiff is necessary for a healthy massless graviton in the single-tensor theory and in the quadratic scalar and vector extensions considered here.
For algebraic fields, the relevant potentials are those obtained by elimination or, in the multiplier example, by restriction to the constraint surface.
Another possibility is to give up the gauge symmetry of the free theory together with the positivity of its space of states, which we consider in the next section.

\section{Modified kinetic terms and perturbative unitarity}\label{sec:gf}

In sections~\ref{sec:pot} and \ref{sec:mixed}, we mainly considered kinetic terms with a gauge symmetry, for which a potential gives the gauge modes kinetic terms that vanish in the vacuum.
Here, we consider the modified Fierz--Pauli kinetic terms with $\beta\neq1$ and $D_0\neq0$, where $D_0$ is the determinant of the scalar kinetic matrix defined in \eqref{eq:D0R}.
In this domain, the propagator falls as $1/k^2$ at large Euclidean momentum, and the potential is renormalizable by power counting.
However, the space of states is indefinite, and we ask whether the amplitudes are well defined on the two physical helicities.
We find that, through one loop, the necessary condition \eqref{eq:ward} and the requirement of a regular massless pole leave only potentials for which the gravitons do not scatter.

This section is organized as follows.
In section~\ref{sec:rho}, we introduce the simplest kinetic term of this kind and formulate the condition for the decoupling, which we call the transverse test.
We apply this test at tree level in section~\ref{sec:tree} and at one loop in section~\ref{sec:loop}, and extend the results to the general kinetic term in section~\ref{sec:genkin}.
In section~\ref{sec:quot}, we consider a stronger condition, which can be imposed for the de Donder kinetic term.
Finally, we consider the couplings to matter in sections~\ref{sec:matter} and \ref{sec:spectral}.

\subsection{A kinetic term without constraints}\label{sec:rho}

In this subsection, we introduce the simplest member of this class, discuss its renormalization and formulate a necessary condition on the amplitudes.

\emph{Kinetic term.}
The helicity-1 Hamiltonian in section~\ref{sec:quad} is indefinite for $\beta\neq1$.
In a covariantly gauge-fixed theory, a subsidiary condition can nevertheless select a positive-definite physical space after the null states are divided out.
This suggests comparing our kinetic terms with those obtained by gauge fixing.
Indeed, in our notation, the gauge-fixed Lagrangian
\begin{equation}\label{eq:gf}
\mathcal L_0=\LFP-\frac{1}{2\alpha}\bigl(\dd^\mu h_{\mu\nu}-\gamma\,\dd_\nu h\bigr)^2
\end{equation}
is \eqref{eq:Lkin} with
\begin{equation}\label{eq:gfmap}
\beta=1-\frac{1}{2\alpha},\qquad a=1-\frac{\gamma}{\alpha},\qquad b=1-\frac{\gamma^2}{\alpha},
\end{equation}
so that a kinetic term with $\beta\neq1$ is the Fierz--Pauli one with a gauge-fixing term, up to the coefficient of $(\dd_\mu h)^2$.
We first consider the simplest case, $\beta=a=0$, which leaves $b$ as the only free kinetic coefficient, and treat the general kinetic term in section~\ref{sec:genkin}.
The Lagrangian becomes
\begin{equation}\label{eq:Lrho}
\mathcal L=-\tfrac12\dd_\lambda h_{\mu\nu}\dd^\lambda h^{\mu\nu}+\tfrac b2\,\dd_\mu h\,\dd^\mu h-V,\qquad b\neq\tfrac14 .
\end{equation}
For $b=\tfrac12$, the kinetic term agrees with \eqref{eq:gf} at $\alpha=\gamma=\tfrac12$, i.e. in de Donder gauge.
In momentum space, the kinetic operator is $-k^2G$ with $G=\mathbf 1-b\,\eta\,\eta$, i.e. $(Gh)_{\mu\nu}=h_{\mu\nu}-b\,\eta_{\mu\nu}h$.
For $b\neq\tfrac14$, $G$ is invertible, and all ten components have a $1/k^2$ propagator.
The form $G$ has six positive and four negative directions for $b>\tfrac14$, and seven and three for $b<\tfrac14$, where the three components $h_{0i}$ are negative for all $b$.
Thus, the kinetic form is indefinite for every $b$.

\emph{Renormalizability.}
In this class, the couplings of \eqref{eq:V} have non-negative mass dimensions.
There are no constraints, and the number of degrees of freedom is the same at all configurations, so that the strong coupling of section~\ref{sec:pot} is absent.
The Lagrangian \eqref{eq:Lrho} describes a theory of ten scalar fields with a Lorentz-invariant metric in field space, whose divergences are polynomials in $h_{\mu\nu}$ built with $G^{-1}$ and $\eta$.
We have computed the one-loop renormalization of the quartic couplings and found that it closes on the five invariants of \eqref{eq:V} (appendix~\ref{app:rg}).

This closure is due to a symmetry of \eqref{eq:Lrho}.
Since no index of the field is contracted with a derivative, the action is invariant under Lorentz transformations of the indices of $h_{\mu\nu}$ at fixed $x$, in addition to those of spacetime, and the counterterms respect both.
The only kinetic counterterms are the two terms of \eqref{eq:Lrho}, so that the $\beta$ and $a$ terms of \eqref{eq:Lkin} are not generated.
Apart from a vacuum energy, the counterterms without derivatives are the invariants of \eqref{eq:V}, a term linear in $h$, and the term $\tfrac w2\tb{2}$, which gives the traceless components a mass.
The family is thus closed under renormalization once the last two terms are admitted.
At one loop, the linear term is generated when $u$ and the cubic couplings are present.
The mass term is not generated for a function of the trace, nor when $u$ and the cubic couplings vanish, but it is generated in general (appendix~\ref{app:rg}).
We impose renormalization conditions on the tadpole and the mass term to keep the vacuum at the origin and the graviton massless, whenever this is possible.
It remains to test the amplitudes.

\emph{Physical states.}
Let us first consider the free de Donder theory, $\beta=a=0$, $b=\tfrac12$ and $u=0$.
Of the ten polarizations, six satisfy the subsidiary condition $k^\mu(\varepsilon_{\mu\nu}-\tfrac12\eta_{\mu\nu}\varepsilon)=0$ and form the physical subspace.
Four of these, the polarizations $k_\mu\zeta_\nu+\zeta_\mu k_\nu$, are null states, i.e. they have zero norm and are orthogonal to the whole subspace.
The quotient by these states consists of the two transverse traceless states.
For the interacting theory to be unitary, the interactions have to respect this structure, i.e. the null states must decouple from the amplitudes of the physical states.
In a gauge theory, the Ward identity guarantees this, whereas a potential is not the gauge-fixed form of a gauge-invariant interaction.
Therefore, no symmetry guarantees the decoupling, which becomes a condition on the couplings and has to be tested.

\emph{Transverse test.}
Hereafter, we refer to the requirement \eqref{eq:ward} as the ``transverse test'', i.e. an amplitude whose other legs are transverse traceless has to vanish when one leg has the polarization $k\zeta+\zeta k$ with $k\!\cdot\!\zeta=0$.
By section~\ref{sec:hel}, this condition is necessary for Lorentz-covariant amplitudes written in terms of transverse traceless representatives to be well defined on helicity states.
Indeed, a little-group transformation changes a representative by terms of the form \eqref{eq:null}, and these must decouple.
The test applies for any $b$ in \eqref{eq:Lrho} and assumes a regular massless pole for the helicities $\pm2$.
In extending it to section~\ref{sec:genkin}, we do not assume that the usual LSZ reduction applies to components with multiple poles.
Passing the test alone does not establish unitarity.

\emph{Conventions.}
In terms of the trace $h$ and the traceless part $t_{\mu\nu}$ of section~\ref{sec:wave}, the kinetic form is
\begin{equation}
t_{\mu\nu}t^{\mu\nu}+\frac{h^2}{4r},\qquad r=\frac{1}{1-4b}.
\end{equation}
The term $\tfrac u2h^2$ in \eqref{eq:V} then gives the trace propagator $-4ir/(q^2+4ru-i0)$.
Hereafter, amplitudes are given for the interaction $-V$ with the overall factor $i$ removed.

\subsection{Production of unphysical states at tree level}\label{sec:tree}

In this subsection, we apply the transverse test to the tree amplitudes of \eqref{eq:Lrho}.
We show that it leaves only the family \eqref{eq:tr} below, for which all tree amplitudes of gravitons vanish.

\emph{Three points.}
First, we consider the three-point amplitudes.
For real momenta, three massless particles are on shell only in collinear configurations, and we therefore take complex momenta.
With two transverse traceless legs $\varepsilon_1$, $\varepsilon_2$ and the third leg $k_3\zeta+\zeta k_3$, the cubic vertices give
\begin{equation}\label{eq:W3}
\mathcal M_3=-6a_3\,\zeta\!\cdot\!(\varepsilon_1\varepsilon_2+\varepsilon_2\varepsilon_1)\!\cdot\!k_3-4a_2\,(k_3\!\cdot\!\zeta)\,\varepsilon_1^{\mu\nu}\varepsilon_{2\mu\nu} .
\end{equation}
The coupling $a_1$ does not contribute, since its vertex contains only the trace, and the second term vanishes for $k_3\!\cdot\!\zeta=0$.
Thus, the couplings $a_1$ and $a_2$ pass the transverse test at three points, while $a_3$ fails it.
For instance, in an orthonormal frame $(\hat T,\hat X,\hat Y,\hat Z)$ with timelike $\hat T$, we take
\[
 \begin{aligned}
 k_1&=\hat T+\hat Z,\quad k_2=\hat X+i\hat Y,\quad k_3=-k_1-k_2,\\
 e_1&=\hat X-i\hat Y,\qquad e_2=\hat T-\hat Z+k_2 .
 \end{aligned}
\]
These momenta are null and $e_j^2=k_j\!\cdot\!e_j=0$ for $j=1,2$.
Choosing $\varepsilon_j=e_j e_j$ and $\zeta=k_3$ gives $\mathcal M_3=96a_3$.
The four-point test below also excludes $a_3$ using real momenta.
For general $\zeta$, which is the case appropriate to the de Donder quotient, $a_2$ fails as well, because $h\,\tb{2}$ produces the quantum of the trace.

\emph{Four and more points.}
Next, we consider amplitudes with four and more legs.
We find that, for the potential \eqref{eq:V}, all connected tree amplitudes with transverse traceless external legs pass the transverse test if and only if
\begin{equation}\label{eq:tr}
V=U(h)+b_2h^2\tb{2} ,
\end{equation}
and these amplitudes then vanish for three or more legs.
The couplings $a_2$, $a_3$, $b_3$ and $b_5$ are excluded at four points and $b_4$ at six points, while the converse follows from a counting of the trace legs.

To prove necessity, we use the same orthonormal frame.
For two vectors $n$ and $n'$, we write $nn'$ for the tensor $n_\mu n'_\nu$, $D_{nn'}=nn-n'n'$ and $S_{nn'}=nn'+n'n$.
We take four momenta $k_i=E\ell_i$ with $\ell=(\hat T+\hat Z,\ \hat T-\hat Z,\ -\hat T-\hat X,\ -\hat T+\hat X)$ and the two sets of polarizations
\begin{equation}\label{eq:sets}
A=(D_{\hat X\hat Y},\,D_{\hat X\hat Y},\,D_{\hat Z\hat Y},\,\ell_4\ell_4),\qquad
B=(D_{\hat X\hat Y},\,\ell_2\ell_2,\,S_{\hat Z\hat Y},\,S_{\hat Z\hat Y}).
\end{equation}
Each set contains a null leg of the form tested in \eqref{eq:ward}, namely the fourth leg of $A$ and the second leg of $B$, and three spatial transverse traceless legs.
As a result, we obtain
\begin{equation}\label{eq:MAB}
\mathcal M_A=-16b_3-\frac{9a_3^2}{E^2}+\frac{2r\,(4a_2+3a_3)^2}{2E^2+4ru},\qquad
\mathcal M_B=8b_5-\frac{18a_3^2}{E^2}.
\end{equation}
These amplitudes vanish for all $E$ only if $a_3=b_5=0$, and then $a_2=b_3=0$.
Indeed, the two terms of $\mathcal M_B$ depend differently on $E$, which gives $b_5=0$ and $a_3=0$, and $\mathcal M_A$ then reduces to $-16b_3+32r\,a_2^2/(2E^2+4ru)$.

The choice of null leg in \eqref{eq:sets} matters.
For spatial transverse traceless representatives in a common frame, the four-point determinant vertex $e_4$ vanishes with one insertion $k\zeta+\zeta k$ for a spatial transverse vector $\zeta$.
Indeed, none of the three spatial tensors supplies a time index, so that the fourth tensor would have to supply both.
However, the little group also requires the decoupling of the $kk$ direction, which does have a $00$ component, and both sets in \eqref{eq:sets} test it.

After imposing the four-point conditions, we consider the first contribution of $b_4$ to amplitudes with traceless external legs.
The part $h\,I_3$ of its vertex contains a single trace, which must be attached to an internal line.
The first such tree is the exchange between two of these vertices at six points.
For $\ell=(2(\hat T+\hat Z),\ 2(\hat T-\hat Z),\ -\hat T-\hat X,\ -\hat T+\hat X,\ -\hat T-\hat Y,\ -\hat T+\hat Y)$ and the polarizations
$(D_{\hat X\hat Y},D_{\hat X\hat Y},S_{\ell_3\hat Z},D_{\hat Z\hat Y},D_{\hat Z\hat X},S_{\hat Z\hat X})$, in which the third leg is null, the only contribution is the exchange of the trace between two vertices $b_4$ in the channel $125|346$, i.e. with the legs 1, 2, 5 attached to one vertex and the legs 3, 4, 6 to the other, and we obtain
\begin{equation}\label{eq:MC}
\mathcal M_C=\frac{144\,r\,b_4^2}{4ru-8E^2},
\end{equation}
so that $b_4=0$.

To prove the converse, we note that every vertex of \eqref{eq:tr} has at least two legs of the trace.
A tree with $v$ vertices has only $2(v-1)$ ends of internal lines, fewer than the required $2v$.
Thus, all the tree amplitudes with traceless external legs vanish.

The family \eqref{eq:tr} coincides with family (A) of section~\ref{sec:wave}.
Family (B) also admits free classical waves, so that this observation does not establish an equivalence of the two tests.
We discuss the general kinetic term in section~\ref{sec:genkin}.

\subsection{One loop}\label{sec:loop}

On the family \eqref{eq:tr}, the tree amplitudes of gravitons vanish, and the first non-trivial test is at one loop.
In this subsection, we show that it excludes the coupling $b_2$.
The only vertex that couples the trace to the traceless part is $-b_2h^2t_{\mu\nu}t^{\mu\nu}$, and four traceless legs require two such vertices and a loop of the trace.
For the polarizations $A$, the two non-vanishing channels give
\begin{equation}\label{eq:bubble}
\begin{gathered}
\mathcal M_A^{(1)}=\frac{256\,r^2b_2^2}{16\pi^2}\,\mathcal{B}(2E^2)+\text{local terms},\\
\mathcal{B}(Q^2)=-\int_0^1dz\,\log\frac{4ru+z(1-z)Q^2-i0}{\mu^2},
\end{gathered}
\end{equation}
where $\mu$ is the renormalization scale.
Since the fourth leg of the set $A$ is null, the transverse test requires this amplitude to vanish.
However, the function $\mathcal{B}(2E^2)$ is not a polynomial in $E^2$, so that no local counterterm cancels it for all energies.
Therefore, we obtain $b_2=0$.
We note that the dependence on $\mu$ is that of the counterterm for $b_3$, in agreement with the term $64r^2b_2^2$ of $32\pi^2\beta_{b_3}$ in appendix~\ref{app:rg}.
In other words, the coupling $b_2$ generates $b_3$, which is excluded by \eqref{eq:MAB}.
Thus, the transverse test through one loop leaves $V=U(h)$, for which the traceless part of $h_{\mu\nu}$ is a free field.

\subsection{The general kinetic term}\label{sec:genkin}

We now extend the analysis to the kinetic term \eqref{eq:Lkin} with $\beta\neq1$ and $D_0\neq0$, for which the propagator need not be diagonal in the indices of the field.
The argument is the same for all such kinetic terms except at $\beta=\tfrac23$, which we treat separately at the end of this subsection.

\emph{Propagator.}
We define $\theta_{\mu\nu}=\eta_{\mu\nu}-k_\mu k_\nu/k^2$ and $\omega_{\mu\nu}=k_\mu k_\nu/k^2$, and denote by $P^2$ and $P^1$ the projectors onto the spin-2 and spin-1 components of a symmetric tensor \cite{VanNieuwenhuizen:1973fi}.
In momentum space, $-2\,[\mathcal L_{\rm kin}(\beta,a,b)-\tfrac u2h^2]$ is a quadratic form in $h_{\mu\nu}$.
It equals $k^2$ on the spin-2 component and $(1-\beta)\,k^2$ on the spin-1 component, while on the two spin-0 components, $\theta^{\mu\nu}h_{\mu\nu}/\sqrt3$ and $\omega^{\mu\nu}h_{\mu\nu}$, it is given by the matrix
\begin{equation}\label{eq:K0}
\begin{gathered}
K_0=\begin{pmatrix}(1-3b)\,k^2+3u&\sqrt3\,[(a-b)\,k^2+u]\\[1mm]\sqrt3\,[(a-b)\,k^2+u]&(1+2a-2\beta-b)\,k^2+u\end{pmatrix},\\
\det K_0=D_0(k^2)^2+(4-6\beta)\,u k^2,
\end{gathered}
\end{equation}
where $D_0$ and, for $D_0\neq0$, the generalization of $r$ are given by
\begin{equation}\label{eq:D0R}
D_0=1+2a-3a^2-4b-2\beta\,(1-3b),\qquad r=\frac{1-\tfrac32\beta}{D_0}.
\end{equation}
The condition $\beta\neq1$ ensures invertibility of the spin-1 block at $k^2\neq0$, but not the large-momentum falloff of the scalar propagator.
For instance, at $\beta=a=0$, $b=\tfrac14$ and $u\neq0$, the trace is an algebraic variable even though there is no gauge symmetry.
For $D_0\neq0$, the determinant in \eqref{eq:K0} is $D_0\,k^2(k^2+4ru)$.
Suppressing the overall factor $-i$ and the pole prescription, we obtain
\begin{equation}\label{eq:propgen}
\Pi=\frac{P^2}{k^2}+\frac{P^1}{(1-\beta)\,k^2}+K_0^{-1},
\end{equation}
where every term is $O(1/k^2)$ at large Euclidean momentum.
Contracting both index pairs with the metric gives the trace propagator $\eta\!:\!\Pi\!:\!\eta=4r/(k^2+4ru)$, where each colon denotes a double contraction, as in $\varepsilon\!:\!\varepsilon'=\varepsilon^{\mu\nu}\varepsilon'_{\mu\nu}$.
For the family \eqref{eq:Lrho}, setting $\beta=a=0$ gives $D_0=1-4b$ and $r=1/(1-4b)$ as before.

\emph{Four points.}
With \eqref{eq:propgen}, the amplitudes of the two sets of polarizations of section~\ref{sec:tree} become
\begin{equation}\label{eq:MABgen}
\mathcal M_B=8b_5-\frac{9\,(2-\beta)}{1-\beta}\,\frac{a_3^2}{E^2},\qquad
\mathcal M_A\big|_{a_3=0}=-16b_3+\frac{32r\,a_2^2}{2E^2+4ru},
\end{equation}
and for $a_3\neq0$ the second one contains in addition
\begin{equation}
-\frac{9a_3^2}{E^2}+\frac{2r\,(24a_2a_3+9a_3^2)}{2E^2+4ru}-\frac{9a_3^2\,\bigl[(2a^2-4b\beta+\beta)\,E^2+2\beta u\bigr]}{D_0\,E^2\,(2E^2+4ru)} .
\end{equation}
For $\beta\neq2$, the two different energy dependences in $\mathcal M_B$ give $b_5=a_3=0$.
To cover $\beta=2$ as well, we vary the scattering angle and let
\[
n=\sin\vartheta\,\hat X+\cos\vartheta\,\hat Z,\qquad
d=\sin\vartheta\,\hat Z-\cos\vartheta\,\hat X .
\]
In set $B$, we take $\ell_3=-\hat T-n$, $\ell_4=-\hat T+n$ and $\varepsilon_3=\varepsilon_4=S_{d\hat Y}$, with $0<\vartheta<\pi$.
The current from legs 1 and 2 vanishes, and in each crossed channel both currents have zero projection on the two scalar tensors.
Removing the factor $3a_3$, we write $J_{ij}=\varepsilon_i\varepsilon_j+\varepsilon_j\varepsilon_i$ and $q_{ij}=k_i+k_j$.
The two crossed contractions give
\[
 \sum_{ij|kl=13|24,\,14|23}
 \frac{J_{ij}\!:\!P\!:\!J_{kl}}{q_{ij}^2}
 =-\frac{1}{E^2}\begin{cases}
  2 & (P=\mathbf 1),\\
  \sin^2\vartheta & (P=P^1(q_{ij})).
 \end{cases}
\]
Using \eqref{eq:propgen} and including the contact term, we obtain
\[
 \mathcal M_B(\vartheta)=8b_5\sin^2\vartheta-
 \frac{9a_3^2}{E^2}\left(2+\frac{\beta}{1-\beta}\sin^2\vartheta\right).
\]
This reproduces \eqref{eq:MABgen} at $\vartheta=\pi/2$.
At $\beta=2$, $\mathcal M_B(\pi/4)=4b_5-9a_3^2/E^2$ fixes both couplings to zero.
In all cases, $\mathcal M_A$ then gives $b_3=r a_2=0$.
On the line $\beta=2a$, which contains \eqref{eq:Lrho}, the trace of the field couples only to the trace of its source, and $a_2$ enters through $(4a_2+3a_3)^2$ as in section~\ref{sec:tree}.
Thus, for $r\neq0$, the conditions at four points are the same for all kinetic terms, i.e. $a_2=a_3=b_3=b_5=0$.

\emph{Six points and one loop.}
Suppose first that $r\neq0$.
The count of internal line ends in section~\ref{sec:tree} still excludes trees on the family \eqref{eq:tr}, even when the trace mixes with the traceless part.
At six points, two $b_4$ vertices require both ends of the exchanged line to be traces.
Likewise, after setting $b_4=0$, the two $b_2$ vertices at one loop require all four ends of the two internal lines to be traces.
Thus, \eqref{eq:MC} and \eqref{eq:bubble} retain their form with $r$ as in \eqref{eq:D0R},
\begin{equation}
\mathcal M_C=\frac{144\,r\,b_4^2}{4ru-8E^2},\qquad
\mathcal M_A^{(1)}=\frac{256\,r^2b_2^2}{16\pi^2}\,\mathcal{B}(2E^2)+\text{local terms}.
\end{equation}
Therefore, for every kinetic term with $r\neq0$, the transverse test leaves \eqref{eq:tr} at tree level and $V=U(h)$ at one loop.
As a check, we have also evaluated sample five- and six-point trees by building off-shell currents recursively using the inverse of the ten-component quadratic form.

\emph{The case $\beta=\tfrac23$.}
At $\beta=\tfrac23$, we require $a\neq\tfrac13$, and we have $r=0$.
This case is exceptional because of a symmetry of the traceless kinetic term.
We show that the tree amplitudes then test only $a_3$, $b_3$ and $b_5$, that $a_2$ and $b_4$ are excluded at one loop, and that the gravitons of the remaining family \eqref{eq:tr} do not scatter at any order.
For this value, the kinetic term of the traceless part, $-\tfrac12\dd_\lambda t_{\mu\nu}\dd^\lambda t^{\mu\nu}+\tfrac23(\dd^\mu t_{\mu\nu})^2$, is invariant under
\begin{equation}\label{eq:chisym}
\delta t_{\mu\nu}=\bigl(\dd_\mu\dd_\nu-\tfrac14\eta_{\mu\nu}\Box\bigr)\chi .
\end{equation}
The mode $\chi$ enters the quadratic action only through the mixing of the traceless part with the trace, $(\tfrac13-a)\,\dd^\mu t_{\mu\nu}\dd^\nu h$.
Its equation is $\Box^2h=0$ even in the presence of a source coupled only to the trace.
In this case $D_0=-\tfrac13(3a-1)^2$, the free trace--trace propagator vanishes, and the propagator between the trace and $h_{\mu\nu}$ is given by
\begin{equation}\label{eq:mixprop}
\eta\!:\!\Pi=\frac{1}{(1-3a)\,k^2}\Bigl(\eta_{\mu\nu}-\frac{4k_\mu k_\nu}{k^2}\Bigr),
\end{equation}
which is traceless, and for $u\neq0$ the two poles of $K_0^{-1}$ coincide in a double pole at $k^2=0$.

Now, let us count the trace legs of the vertices in a diagram with traceless external legs.
Each of them must be connected to an internal line, and each internal line can end on at most one of them, since the trace has no two-point function.
In a tree, this is possible only if at least one vertex contains no trace.
Therefore, for $\beta=\tfrac23$, all tree amplitudes vanish once $a_3=b_3=b_5=0$, whatever $a_1$, $a_2$, $b_1$, $b_2$ and $b_4$ are.
For the family \eqref{eq:tr}, every vertex has at least as many trace legs as traceless legs.
Each trace leg must be joined to a traceless one, leaving none for external gravitons.
Hence, the graviton amplitudes vanish at every loop order in this expansion.
Thus, the couplings $a_2$ and $b_4$ are first tested at one loop, in diagrams in which every vertex carries one trace, and both are excluded there, as we now show.

First, we consider the coupling $a_2$.
With one graviton on a traceless leg, the vertex $a_2\,h\,t_{\mu\nu}t^{\mu\nu}$ is bilinear in the trace and the traceless part.
Two such vertices connected by two lines \eqref{eq:mixprop} give a one-loop self-energy.
Including the mass counterterm, the quadratic form of the transverse traceless components becomes
\begin{equation}\label{eq:selfen}
k^2+w-\frac{16\,a_2^2}{3\,(1-3a)^2}\;\frac{\log(\mu^2/k^2)+{\rm const}}{16\pi^2},
\end{equation}
where the mass term in the potential is $\tfrac w2\tb{2}$.
Both lines of the loop are massless for every $u$, and the logarithm is singular at $k^2=0$.
A mass counterterm changes only the constant, and in the notation of \eqref{eq:flow2} the loop gives $16\pi^2\mu\,dw/d\mu=\tfrac{32}{3}\,a_2^2/(1-3a)^2$.
For $a_2\neq0$, no local mass counterterm restores a regular zero of the transverse traceless inverse two-point function at $k^2=0$ through one loop.
The logarithm dominates the tree term in the infrared, and this fixed-order calculation does not determine the exact infrared spectrum.
The loop contribution to the trace two-point function is
\begin{equation}\label{eq:trace1loop}
\eta\!:\!\Pi\!:\!\eta\,\Big|_{\rm 1\ loop}=\frac{64\,a_2^2}{16\pi^2\,(1-3a)^4}\;\frac{\log(\mu^2/k^2)+{\rm const}}{k^4} ,
\end{equation}
where we have separated the local mass insertion in the inverse propagator.
At first order in $w$, \eqref{eq:mixprop} gives an additional contribution $-12w/[(1-3a)^2(k^2)^2]$ to the trace propagator.
Its running cancels the scale dependence of \eqref{eq:trace1loop}, leaving the momentum logarithm.
Thus, the trace propagator no longer vanishes for $a_2\ne0$.

Having set $a_2=0$, we next consider $b_4$ and apply the transverse test.
With two gravitons on traceless legs, the part $b_4\,h\,t_\mu{}^\nu t_\nu{}^\lambda t_\lambda{}^\mu$ of the vertex is again bilinear in the trace and the traceless part, and two such vertices, connected by two lines \eqref{eq:mixprop}, give a four-graviton amplitude at one loop,
\begin{equation}\label{eq:b4loop}
\begin{aligned}
\mathcal M^{(1)}={}&\frac{12\,b_4^2}{16\pi^2(1-3a)^2}\log\frac{\mu^2}{(k_1+k_2)^2}\\
&\times\bigl[(\varepsilon_1\varepsilon_2+\varepsilon_2\varepsilon_1)\!:\!(\varepsilon_3\varepsilon_4+\varepsilon_4\varepsilon_3)
-(\varepsilon_1\!:\!\varepsilon_2)(\varepsilon_3\!:\!\varepsilon_4)\bigr]\\
&+\text{two crossed channels}+\dots,
\end{aligned}
\end{equation}
where $(\varepsilon_i\varepsilon_j)^{\mu\nu}=\varepsilon_i^{\mu\lambda}\varepsilon_{j\,\lambda}{}^\nu$ and the dots stand for terms without a logarithm.
No other diagram contributes at this order, and the tadpole of the vertex vanishes.

The logarithmic coefficients in \eqref{eq:selfen}--\eqref{eq:b4loop} can be found from the angular average of two mixed propagators.
For a Euclidean unit vector $n$, we set $Q=\mathbf 1-4nn^{\mathsf T}$.
For symmetric $M$ and $N$, one has
\[
 \big\langle(Q\!:\!M)(Q\!:\!N)\big\rangle
 =\tfrac43\bigl[M\!:\!N-\tfrac14{\rm tr}(M)\,{\rm tr}(N)\bigr].
\]
The two vertices give factors $(2a_2)^2$ or $(3b_4)^2$.
For \eqref{eq:trace1loop}, the two external mixed propagators supply the additional contraction $\operatorname{tr}(Q^2)=12$.
This gives the respective numerical factors $16/3$, $64$ and $12$.
At nonzero Euclidean channel momentum, the massless bubble is infrared finite, so that its ultraviolet divergence fixes the logarithm.
The dependence on $\mu$ is that of counterterms for $b_5$ and $b_3$,
\begin{equation}\label{eq:beta23}
32\pi^2\beta_{b_5}=\frac{24\,b_4^2}{(1-3a)^2},\qquad 32\pi^2\beta_{b_3}=-\frac{6\,b_4^2}{(1-3a)^2}\qquad\text{on } a_3=b_3=b_5=0,
\end{equation}
which we have also obtained from the one-loop effective potential, and thus the coupling $b_4$ generates the two couplings that are excluded at tree level.
For set $A$, the polarization factors in \eqref{eq:b4loop} are $0,-1,-1$ in the order $12|34$, $13|24$, $14|23$.
Together they give the term
\[
 -\frac{24 b_4^2}{16\pi^2(1-3a)^2}\log\frac{\mu^2}{2E^2}
\]
in this null amplitude.
Its energy dependence cannot be removed by a local counterterm, so that $b_4=0$.

Therefore, for $\beta=\tfrac23$, the requirement of a massless graviton and the transverse test through one loop leave only the family \eqref{eq:tr}, in which the gravitons do not scatter at any order.
We note that this kinetic term has no constraints, and that its helicity-1 sector is indefinite, like that of every kinetic term with $\beta\neq1$ (section~\ref{sec:quad}).

\subsection{The complete quotient}\label{sec:quot}

The transverse test involves only the null states with $k\!\cdot\!\zeta=0$.
For $\beta=a=0$, $b=\tfrac12$ and $u=0$, one can require more, namely that the amplitudes descend to the quotient of the free de Donder theory, whose null vectors are $k\zeta+\zeta k$ with arbitrary $\zeta$.
In this subsection, we impose this stronger condition at four points.
Using the four momenta of section~\ref{sec:tree}, we choose the null polarizations $S_{\ell_i\hat T}=\ell_i\hat T+\hat T\ell_i$.
After imposing the conditions from \eqref{eq:MAB}, we obtain
\begin{equation}
\begin{aligned}
\mathcal M(D_{\hat X\hat Y},D_{\hat X\hat Y},D_{\hat Z\hat Y},S_{\ell_4\hat T})&=12b_4,\\
\mathcal M(D_{\hat X\hat Y},D_{\hat X\hat Y},S_{\ell_3\hat T},S_{\ell_4\hat T})&=-32b_2,\\
\mathcal M(S_{\ell_1\hat T},S_{\ell_2\hat T},S_{\ell_3\hat T},S_{\ell_4\hat T})&=-384b_1-\frac{1728a_1^2}{E^2},
\end{aligned}
\end{equation}
where in each amplitude the couplings excluded by the preceding ones are set to zero.
Thus, on the complete quotient, all cubic and quartic couplings vanish already at tree level, since the couplings of the trace, $a_1$ and $b_1$, are compatible with the transverse condition but not with the general one.

Thus, for $\beta\neq1$ and $D_0\neq0$, no potential in \eqref{eq:V} gives nonzero graviton scattering while passing the transverse test and retaining a regular massless graviton pole through one loop.

\subsection{Matter couplings of non-negative mass dimension}\label{sec:matter}

In this subsection, we consider the same questions for the couplings of $h_{\mu\nu}$ to matter.
Since the field has dimension one, a coupling with a coefficient of non-negative dimension contains $h_{\mu\nu}$ once together with a matter operator of dimension at most three, twice with an operator of dimension at most two, or three times with a field of dimension one, derivatives included.
In particular, the operator $h_{\mu\nu}T^{\mu\nu}$, which couples the field to an energy-momentum tensor, has dimension five and is not among them.
We consider examples without derivatives and with one derivative in turn.
We use the canonical dimensions of the fields here.
For instance, with a Proca field the longitudinal part of the propagator does not fall as $1/k^2$, so that the dimensions of the couplings alone do not establish renormalizability.

\emph{Couplings without derivatives.}
The couplings without derivatives are potentials that depend on the matter fields, and an example with a real scalar is given by
\begin{equation}\label{eq:matter}
\mathcal L_{\rm m}=-\tfrac12\dd_\mu\phi\,\dd^\mu\phi-\tfrac12m^2\phi^2-\tfrac\lambda4\,t_{\mu\nu}t^{\mu\nu}\,\phi^2 ,
\end{equation}
where $t_{\mu\nu}$ is the traceless part of $h_{\mu\nu}$ and $\lambda$ is dimensionless.
The general potential of this form, $\tfrac14(\lambda\tb{2}+\lambda_2h^2)\,\phi^2$, differs from \eqref{eq:matter} only in the coefficient of $h^2\phi^2$.
This difference leaves the amplitudes below unchanged.
In \eqref{eq:Wphi}, only the first diagonal entry changes, to $\tfrac12(\lambda+\lambda_2)\phi^2$.

With a kinetic term without constraints, two gravitons produce two quanta of $\phi$ at tree level with the amplitude
\begin{equation}\label{eq:ggphi}
\mathcal M(g\,g\to\phi\,\phi)=-\lambda\,\varepsilon_1^{\mu\nu}\varepsilon_{2\,\mu\nu}
\end{equation}
for traceless polarizations.
On the null polarization $\varepsilon_2=k_2\zeta+\zeta k_2$, it equals $-2\lambda\,k_2^\mu\,\varepsilon_{1\,\mu\nu}\zeta^\nu$.
This vanishes when $\varepsilon_1=e\,e$ is built from a vector $e$ that is spatial in the centre-of-mass frame.
However, it need not vanish upon replacing $e$ by $e+c\,k_1$, which by \eqref{eq:null} describes the same helicity state.
For two null legs, the amplitude is $-2\lambda\,[(k_1\!\cdot\!k_2)(\zeta_1\!\cdot\!\zeta_2)+(k_1\!\cdot\!\zeta_2)(k_2\!\cdot\!\zeta_1)]$.
Thus, the transverse test fails at tree level, already at first order in $\lambda$, which shows that the amplitude \eqref{eq:ggphi} is not a function of the helicity states.

On the other hand, with the Fierz--Pauli kinetic term, the coupling in \eqref{eq:matter} is a potential that is quadratic in $h_{\mu\nu}$, and the matrix \eqref{eq:W} is given by
\begin{equation}\label{eq:Wphi}
W=\phi^2\,{\rm diag}\bigl(\tfrac38\lambda,\,-\lambda,\,-\lambda,\,-\lambda\bigr)
\end{equation}
at all configurations.
The field $h_{\mu\nu}=0$ together with any solution $\phi$ of the Klein--Gordon equation is an exact solution.
For $\lambda\neq0$, all eight constraints are second class on this solution wherever $\phi\neq0$.
Then, six components of $h_{\mu\nu}$ propagate on an arbitrarily weak matter background, with kinetic terms of the gauge modes that are proportional to $\lambda\phi^2$.
This is the strong coupling of section~\ref{sec:pot}, with the matter field in the role of the background.

\emph{Couplings with one derivative.}
Next, we consider the couplings with one derivative, which are not potentials.
The linear ones are $h_{\mu\nu}T^{\mu\nu}$ with a symmetric tensor of dimension three.
For a massive vector $A_\mu$ and a scalar, the tensors of this dimension that are bilinear in the two fields are given by
\begin{equation}\label{eq:T3}
T^{\mu\nu}=g_1\bigl(A^\mu\dd^\nu\phi+A^\nu\dd^\mu\phi\bigr)+g_2\,\phi\,\bigl(\dd^\mu A^\nu+\dd^\nu A^\mu\bigr)+\eta^{\mu\nu}\bigl(g_3\,A^\lambda\dd_\lambda\phi+g_4\,\phi\,\dd_\lambda A^\lambda\bigr),
\end{equation}
where the $g_1$ term alone gives $2g_1\,h_{\mu\nu}A^\mu\dd^\nu\phi$.
For scalar, vector and spinor fields, there are no others with a derivative, apart from the mixings of section~\ref{sec:mixing}, which are linear in the matter field.
Indeed, spinors contribute only $\eta^{\mu\nu}\bar\psi\psi$ and $\eta^{\mu\nu}\bar\psi\gamma_5\psi$ at this dimension, while $\dd^\mu\phi\,\dd^\nu\phi$, $F^{\mu\lambda}F^\nu{}_\lambda$ and $\bar\psi\gamma^{(\mu}\dd^{\nu)}\psi$ have dimension four.

We first take a kinetic term with a gauge symmetry.
With a kinetic term that is invariant under the linearized diffeomorphisms, the field equations imply $\dd_\mu T^{\mu\nu}=0$, while with one that is invariant under TDiff, they imply that this divergence is a gradient.
On the free Proca equations, $\dd_\lambda A^\lambda=0$ removes the $g_4$ term of \eqref{eq:T3}, whereas the $g_3$ term generally survives.
Using also the free scalar equation, conservation for all solutions requires $g_1=g_2=g_3=0$, and a divergence that is a gradient requires $g_1=g_2=0$.
Thus, no nonzero on-shell tensor of the form \eqref{eq:T3} is conserved.
With TDiff, the surviving terms couple only to the trace, as in \eqref{eq:LII}, but the reduced matter interactions have different dimensions.
For example, with the Fierz--Pauli kinetic term and $u\ne0$, eliminating the trace on the decaying branch produces $(g_3 A^\lambda\dd_\lambda\phi+g_4\phi\,\dd_\lambda A^\lambda)^2/(2u)$ in the Lagrangian, where the operator multiplying $1/(2u)$ has dimension six.
For the other values of the $g_i$, the field equations impose these conditions on the matter fields, whatever the size of the coupling is.
This is the counterpart for matter of the conditions \eqref{eq:bianchi}.
The tensor $(\dd^\mu\dd^\nu-\eta^{\mu\nu}\Box)\phi$, which is conserved identically, gives a mixing with the linearized curvature and belongs to the free theories of section~\ref{sec:mixing}.

With a kinetic term without constraints, the test is again \eqref{eq:ward}.
We take $m_A>m_\phi$, so that the decay $A\to h\,\phi$ is allowed for real momenta.
For a vector with momentum $P$ and polarization $e$, and a null polarization $k\zeta+\zeta k$ of the graviton with $k\!\cdot\!\zeta=0$, the amplitude is proportional to
\begin{equation}\label{eq:Ahphi}
(g_1-g_2)\,\bigl[(e\!\cdot\!k)(\zeta\!\cdot\!P)+(e\!\cdot\!\zeta)(k\!\cdot\!P)\bigr] .
\end{equation}
Thus, the coupling $2g_1\,h_{\mu\nu}A^\mu\dd^\nu\phi$ fails the test at three points.
For $g_1=g_2$, the coupling is $-2g_1\,\dd^\mu h_{\mu\nu}\,\phi A^\nu$ plus couplings of the trace, up to a total derivative, and a transverse graviton does not couple through it at all.
We have not classified the couplings that are bilinear in $h_{\mu\nu}$ and contain a derivative, such as $h\,h_{\mu\nu}\dd^\mu A^\nu$.

In the examples of this subsection, the outcome is the one found for the pure potential, i.e. the coupling gives the gauge modes kinetic terms, produces unphysical states, or does not involve the physical graviton.

\subsection{Spectral positivity and loop-induced graviton interactions}\label{sec:spectral}

The coupling in \eqref{eq:matter} also induces interactions among the gravitons.
We show that, to second order in the coupling, positivity of the matter sector and the transverse test exclude a nonlocal contribution to the four-graviton amplitude.
For this purpose, let us consider the more general coupling
\begin{equation}\label{eq:LO}
\mathcal L_{\rm int}=-\tfrac12\,t_{\mu\nu}t^{\mu\nu}\,\mathcal O,\qquad \mathcal O=\sum_ac_a\,\mathcal O_a ,
\end{equation}
where the $\mathcal O_a$ are Hermitian scalar operators of a matter sector with a positive-definite space of states and the $c_a$ are real, and \eqref{eq:matter} is the case $\mathcal O=\tfrac\lambda2\phi^2$.
The vacuum expectation value of $\mathcal O$ shifts the mass term for $t_{\mu\nu}$ at first order.
We put $\widetilde{\mathcal O}_a=\mathcal O_a-\langle0|\mathcal O_a|0\rangle$ and write
\begin{equation}\label{eq:KL}
\langle0|\widetilde{\mathcal O}_a(x)\,\widetilde{\mathcal O}_b(0)|0\rangle
=\int_{[0,\infty)}\!\Delta^+(x;\sigma)\,d\rho_{ab}(\sigma)
\end{equation}
for the connected two-point functions, where $\Delta^+(x;\sigma)$ is the two-point function of a free field of mass squared $\sigma$ and $d\rho_{ab}$ is a positive semidefinite matrix measure.
At first order in the $c_a$, and to all orders in the interactions of the matter sector, two gravitons produce a matter state $|n\rangle$ orthogonal to the vacuum with the amplitude $-\varepsilon_1^{\mu\nu}\varepsilon_{2\,\mu\nu}\langle n|\mathcal O(0)|0\rangle$.
The induced four-graviton amplitude at second order is
\begin{equation}\label{eq:Pi}
\mathcal M=(\varepsilon_1\!:\!\varepsilon_2)(\varepsilon_3\!:\!\varepsilon_4)\,\Pi(s)+\text{two crossed channels}+\text{local terms},
\end{equation}
where $s=-(k_1+k_2)^2$ for incoming momenta.
The crossed terms interchange leg 2 with leg 3 or 4.
Writing $d\rho_c=c^{\rm T}d\rho\,c$ and denoting its distributional density by $\rho_c$, we have
\begin{equation}\label{eq:ImPi}
\Pi(s)=\int_{[0,\infty)}\!\frac{d\rho_c(\sigma)}{\sigma-s-i0}\ \ \text{up to subtractions},\qquad
{\rm Im}\,\Pi(s)=\pi\,\rho_c(s)\ \geq0 .
\end{equation}
For a free scalar in \eqref{eq:matter}, $\rho_c(\sigma)=\lambda^2(1-4m^2/\sigma)^{1/2}/(32\pi^2)$ above threshold and zero below it.
Up to a subtraction, $\Pi(s)=\lambda^2\mathcal{B}(-s)/(32\pi^2)$, with the function $\mathcal{B}$ of \eqref{eq:bubble} and $m^2$ in place of $4ru$.
The substitutions $\lambda=16\,r\,b_2$ and $m^2=4ru$ reproduce the coefficient and the bubble integral in \eqref{eq:bubble}.
This is an algebraic correspondence.
In particular, we do not assume a positive-definite space of trace states for $r<0$ or apply the positive spectral representation for $4ru<0$.

For set $A$ of \eqref{eq:sets}, the polarization factors in \eqref{eq:Pi} are $0,1,1$ in the order $12|34$, $13|24$, $14|23$.
Both crossed channels are spacelike and have the same invariant $-x$, where $x=2E^2>0$.
The transverse test therefore requires $2\Pi(-x)+P(x)=0$, where $P$ is a local polynomial.
Taking enough derivatives to remove this polynomial and the subtraction terms and to make the integral convergent, we obtain
\[
 0=2(-1)^N N!\int_{[0,\infty)}\frac{d\rho_c(\sigma)}{(\sigma+x)^{N+1}} .
\]
Since $d\rho_c$ is non-negative and the kernel is strictly positive, the measure must vanish, including any atom at zero.
Hence, the connected correlator gives no nonlocal four-graviton amplitude at this order.
With an indefinite matter sector, the inference from the integral to the measure would fail.
The sign constraint is on the scalar spectral measure, while the local part of the amplitude depends on the renormalization prescription.
In the model \eqref{eq:matter}, we obtain
\begin{equation}\label{eq:Vind}
\mu\frac{dV}{d\mu}=\frac{1}{32\pi^2}\Bigl(m^2+\frac\lambda2\,I_2\Bigr)^2 ,
\end{equation}
with $I_2=t_{\mu\nu}t^{\mu\nu}$ as in section~\ref{sec:wave}, i.e. the loop generates the mass term $\lambda m^2I_2/32\pi^2$ for the traceless components and the quartic term $\lambda^2I_2^2/128\pi^2$, which renormalizes $b_3$ in \eqref{eq:Vtr}.

We note that the scope of this argument is limited, since it is of second order in the couplings $c_a$, the gravitons are treated at tree level, and it concerns only the couplings \eqref{eq:LO}.
We have not shown that the absorptive part cannot be compensated when other couplings of $h_{\mu\nu}$ to the same matter fields are present, such as those of \eqref{eq:T3}.
Nor have we excluded a deformation of the gauge transformations that involves the matter fields and leaves a combination of such couplings invariant.
Such a general statement is not proven in this paper.

In summary, for $\beta\neq1$ and $D_0\neq0$, the potential is renormalizable by power counting once the allowed lower-dimensional counterterms are included, and the strong coupling of section~\ref{sec:pot} is absent.
Through one loop, the transverse test and a regular massless graviton pole leave only potentials for which the gravitons do not scatter.
The examples with matter illustrate the corresponding restrictions on couplings of non-negative mass dimension.
In the next section, we return to the kinetic terms with a gauge symmetry and ask whether a deformation of this symmetry can protect a potential.

\section{Deformations of the gauge symmetry and non-derivative interactions}\label{sec:gauge}

A generic potential breaks the gauge symmetry of the free theory.
In this section, we investigate whether another symmetry can take its place. We look for a transformation that reduces to the linearized one at lowest order, contains terms that depend on the field and leaves the action with the potential invariant. Such a symmetry would remove the unwanted components as in the free theory.
The question concerns the kinetic terms with $\beta=1$, since for $\beta\neq1$ the free action has no gauge symmetry of this kind. The transformation \eqref{eq:chisym} of the traceless part at $\beta=\tfrac23$ is not a counterexample, because it is not a symmetry of the quadratic action when the propagator exists.
For the Fierz--Pauli kinetic term and its invertible trace rescalings, the canonical analysis already constrains the answer. A gauge symmetry requires first-class constraints, and the matrix \eqref{eq:W} makes no reference to the form of the transformation.
For other kinetic terms with $\beta=1$, the primary constraints have to be identified separately, as discussed in section~\ref{sec:quad}.
Here, we address the question in the form in which it is usually posed, i.e. as a problem of consistent deformations of the gauge transformations \cite{Wald:1986bj,Boulanger:2000rq}.
The first step of the analysis does not use the kinetic term and gives the reduced potential of section~\ref{sec:wave} a second meaning. The kinetic term is taken into account in the second step (section~\ref{sec:kinobst}).

\subsection{Conditions order by order in the derivatives}\label{sec:grading}

Let us consider the action $S=S_{\rm kin}-\int d^4x\,V$, where every term of $S_{\rm kin}$ has two derivatives, whether or not it is quadratic in the field, and $V$ is analytic at the origin and has no linear term.
We consider transformations
\begin{equation}\label{eq:gt}
\delta_\xi h_{\mu\nu}=\dd_\mu\xi_\nu+\dd_\nu\xi_\mu+O(h),
\end{equation}
linear in a parameter $\xi_\mu$ that is either arbitrary or transverse, $\dd\!\cdot\!\xi=0$.
We assume that they are local, i.e. polynomials in the derivatives of $\xi_\mu$ and $h_{\mu\nu}$, analytic in $h_{\mu\nu}$ at the origin, Lorentz covariant and without explicit dependence on the coordinates.
We denote by $\delta^{(n)}$ the terms with $n$ derivatives, where $n$ is odd by Lorentz covariance and $\delta^{(1)}$ contains the linear part.
The variation of the action is a sum of terms with different numbers of derivatives, which have to vanish separately, so that we have
\begin{align}
\int d^4x\,\frac{\dd V}{\dd h_{\mu\nu}}\,\delta^{(1)}h_{\mu\nu}&=0,\label{eq:N1}\\
\int d^4x\,\Bigl[\frac{\delta S_{\rm kin}}{\delta h_{\mu\nu}}\,\delta^{(n)}h_{\mu\nu}-\frac{\dd V}{\dd h_{\mu\nu}}\,\delta^{(n+2)}h_{\mu\nu}\Bigr]&=0,\qquad n=1,3,\dots.\label{eq:Nn}
\end{align}
We note that the first condition does not contain the kinetic term.
The variation of the potential under $\delta^{(1)}$ has one derivative, while the variation of a kinetic term has at least three. Without inverse derivatives, the two cannot cancel each other.
Therefore, the terms of the transformation with one derivative leave the potential invariant by themselves.

\emph{Arbitrary parameter.}
We denote by $V_m$ the term of lowest degree of the potential, with $m\ge2$.
At lowest order in the field, \eqref{eq:N1} requires $\dd_\mu(\dd V_m/\dd h_{\mu\nu})=0$ for every field, i.e.
\begin{equation}\label{eq:hess}
\frac{\dd^2V_m}{\dd h_{\mu\nu}\,\dd h_{\alpha\beta}}\,\dd_\mu h_{\alpha\beta}=0 .
\end{equation}
Since the derivatives $\dd_\mu h_{\alpha\beta}$ are arbitrary at a point, the second derivatives of $V_m$ vanish, and $V_m=0$.
Therefore, a deformation of the full linearized diffeomorphisms admits no potential, the $u$ term included, whatever the kinetic term.
For the Fierz--Pauli kinetic term, this agrees with the classification of the deformations with at most two derivatives \cite{Boulanger:2000rq}.
We note that the cosmological term $\sqrt{-\det(\eta_{\mu\nu}+\kappa h_{\mu\nu})}$, which this classification allows, is not a counterexample, since it has a term linear in the field, and the vacuum is then not flat.

\emph{Transverse parameter.}
In this case, the left-hand side of \eqref{eq:hess} must be a gradient.
To see what this implies locally, we take its curl and set the first derivatives of the field to zero at a point. The second derivatives there are arbitrary, so that we may choose $\dd_\lambda\dd_\mu h_{\alpha\beta}=p_\lambda p_\mu s_{\alpha\beta}$.
Writing $K^{\mu\nu,\alpha\beta}$ for the Hessian of $V_m$, we find that $p_\mu K^{\mu\nu,\alpha\beta}s_{\alpha\beta}$ must be parallel to $p^\nu$ for every $p$ and $s$.
A linear map that leaves every line invariant is a multiple of the identity.
Thus, $K$ is proportional to $\eta^{\mu\nu}$ in its first index pair and, by pair symmetry, to $\eta^{\mu\nu}\eta^{\alpha\beta}$.
It follows that $V_m$ depends only on the trace. For a homogeneous polynomial of degree at least two in a traceless field, the Hessian is also traceless in each pair, so that the polynomial must vanish. We refer to this argument as the traceless Hessian test.
If the transformations contain in addition a Weyl transformation, $\delta h_{\mu\nu}=\eta_{\mu\nu}\sigma+O(h)$, their terms without derivatives require $\dd V_m/\dd h=0$, and no potential remains.

Let us first consider $u=0$ in \eqref{eq:V}.
If the cubic term vanishes, the preceding argument applies directly to the quartic term.
Otherwise, the cubic term is $a_1h^3$ with $a_1\ne0$.
At the next order of \eqref{eq:N1}, the correction to the transformation multiplies $3a_1h^2$.
Setting $h=0$ therefore requires $b_3 I_2^2+b_5 I_4$ to pass the traceless Hessian test, giving $b_3=b_5=0$.
The term linear in the trace is now $b_4\int d^4x\,h\,\delta_0 I_3$, where $\delta_0$ denotes the linear transformation. Since $h$ is arbitrary and $\delta_0 I_3$ need not vanish pointwise, $b_4=0$.
If $b_2\ne0$, the equation $\dd V/\dd h=0$ has a second branch through the origin, with
\[
 h_s(t)=-\frac{2b_2}{3a_1}I_2+O(t^4),\qquad
 V(t,h_s(t))=\frac{4b_2^3}{27a_1^2}I_2^3+O(t^8).
\]
On this branch, the variation of the trace drops out of \eqref{eq:N1}, and the derivative of the restricted potential equals the partial derivative with respect to $t_{\mu\nu}$.
The leading term of the restricted potential must therefore pass the same traceless Hessian test, which excludes $b_2\ne0$.
Thus, for $u=0$, only $V=U(h)$ remains.

For $u\neq0$, the lowest term $\tfrac u2h^2$ is invariant, and we obtain the following result.

\emph{Proposition.}
For $u\neq0$, there is a transformation \eqref{eq:gt} with transverse parameter whose terms with one derivative satisfy \eqref{eq:N1} if and only if the reduced potential \eqref{eq:Vred} vanishes identically, i.e. if and only if $V=\tfrac u2\,\mathcal C^2$ as in \eqref{eq:square}.

To prove this statement, we first suppose that $V=\tfrac u2\mathcal C^2$. We then let the traceless part transform as $\delta t_{\mu\nu}=\dd_\mu\xi_\nu+\dd_\nu\xi_\mu$ and the trace in such a way that $\delta\mathcal C=0$, i.e.
\begin{equation}\label{eq:gtC}
\delta h_{\mu\nu}=\dd_\mu\xi_\nu+\dd_\nu\xi_\mu-\frac14\,\eta_{\mu\nu}\,\Bigl(\frac{\dd\mathcal C}{\dd h}\Bigr)^{-1}\frac{\dd\mathcal C}{\dd t_{\alpha\beta}}\,\bigl(\dd_\alpha\xi_\beta+\dd_\beta\xi_\alpha\bigr),
\end{equation}
which is analytic because $\dd\mathcal C/\dd h=1+O(h)$.
Conversely, let us evaluate \eqref{eq:N1} on fields with $h=h_*(t)$.
On these fields, we have $\dd V/\dd h=0$ and $\dd V/\dd t_{\mu\nu}=\dd\Vr/\dd t_{\mu\nu}$, so that $\Vr(t)$ is invariant under the induced transformation of the traceless part, $\delta t_{\mu\nu}=\dd_\mu\xi_\nu+\dd_\nu\xi_\mu+O(t)$.
Suppose that $\Vr$ has a first non-vanishing term $\Vr_m$. This term must be invariant under the linear transformation.
By the same gradient argument, its Hessian must be proportional to $\eta^{\mu\nu}$ in the first index pair. Since it is also traceless in that pair, the Hessian vanishes, contradicting $\Vr_m\neq0$.

For \eqref{eq:V}, this property characterizes families (A) and (B) of section~\ref{sec:wave}.
Thus, for $u\ne0$, the reduced potential vanishes exactly when the potential alone admits the one-derivative symmetry in the proposition.
On the branch $\mathcal C=0$ its source vanishes, as in the free wave solutions of section~\ref{sec:wave}.
For instance, in family (B), \eqref{eq:gtC} gives $\delta h=-4\gamma\,t^{\alpha\beta}\dd_\alpha\xi_\beta/[1+(2\kappa+\tfrac12\gamma)h]$ for the trace.

\subsection{The kinetic term}\label{sec:kinobst}

Whether the action is invariant depends on the kinetic term through \eqref{eq:Nn}.
In this subsection, we consider $V=\tfrac u2\mathcal C^2$.
We show that, for the quadratic kinetic terms \eqref{eq:Lkin} with $\beta=1$, the only quartic potentials of this form compatible with \eqref{eq:gt} are functions of the trace, unless the kinetic term is Weyl invariant.

First, $\delta^{(1)}$ must preserve the surface $\mathcal C=0$.
Indeed, we vary \eqref{eq:N1}, which reads $\int d^4x\,\mathcal C\,\delta^{(1)}\mathcal C=0$, about any field with $\mathcal C\equiv0$, varying only the trace by a smooth function $\varphi$ of compact support.
The result is $\int d^4x\,\varphi\,(\dd\mathcal C/\dd h)\,\delta^{(1)}\mathcal C=0$. Since $\dd\mathcal C/\dd h$ is nonzero near the vacuum, $\delta^{(1)}\mathcal C$ vanishes on these fields.
There, $h=h_*(t)$ and $\dd V/\dd h_{\mu\nu}=0$.
It follows from \eqref{eq:Nn} at $n=1$ that the reduced kinetic action
\begin{equation}\label{eq:Sred}
S_{\rm red}[t]=S_{\rm kin}\bigl[t_{\mu\nu}+\tfrac14\eta_{\mu\nu}h_*(t)\bigr]
\end{equation}
is invariant under a transformation of $t_{\mu\nu}$ that starts with $\dd_\mu\xi_\nu+\dd_\nu\xi_\mu$.

Let us consider the kinetic terms \eqref{eq:Lkin} with $\beta=1$, which coincide on a traceless field.
The common equations for the traceless field, $E_t^{\mu\nu}=0$, are invariant under transverse diffeomorphisms and satisfy $\dd_\mu E_t^{\mu\nu}=-\tfrac12\dd^\nu R$, where $R=\dd_\mu\dd_\nu t^{\mu\nu}$ is the linearized curvature scalar.
Thus, $R$ is constant on solutions but need not vanish.
The trace of the equations of $\mathcal L_{\rm kin}(1,a,b)$ on a traceless field is $(4a-2)R$, and we obtain
\begin{equation}\label{eq:Sred2}
S_{\rm red}[t]=S_{\rm kin}[t]+\bigl(a-\tfrac12\bigr)\int d^4x\,R\,h_*(t)+O(h_*^2).
\end{equation}

In family (B), we have $h_*=-\gamma\,I_2+O(t^4)$, and the cubic term of \eqref{eq:Sred2} varies by $-4(a-\tfrac12)\gamma\int R\,t^{\mu\nu}\dd_\mu\xi_\nu$ under the linear transformation.
Any local correction to the transformation multiplies $E_t^{\mu\nu}$ in the variation of the free action. Invariance therefore requires the variation of the cubic term to vanish on every free solution.
However, this is not the case, since the field
\begin{equation}\label{eq:tstar}
t_{\mu\nu}=\frac{\Lambda}{18}\bigl(x_\mu x_\nu-\tfrac14\eta_{\mu\nu}x^2\bigr)
\end{equation}
solves the free equations with $R=\Lambda$, and so does every gauge transform of it.
Since the condition is a local identity for all fields and the parameter has compact support, the growth of this field at infinity is immaterial.
On these solutions, the variation is proportional to $\Lambda\int\xi_\nu\,\dd_\mu t^{\mu\nu}$, which vanishes for all transverse $\xi_\mu$ of compact support only if $\dd_\mu t^{\mu\nu}$ is a gradient.
However, a gauge transformation with $\zeta^\nu=\omega^\nu{}_\rho x^\rho x^2$, $\omega_{\nu\rho}=-\omega_{\rho\nu}$, adds $\Box\zeta^\nu=12\,\omega^\nu{}_\rho x^\rho$ to it, which is not a gradient, and therefore we obtain $(a-\tfrac12)\gamma=0$.
The obstruction arises from the solutions of constant curvature and is invisible to plane waves, on which $R=0$ and the cubic term vanishes.
Consequently, the vertex $R\,t_{\mu\nu}t^{\mu\nu}$ cannot furnish a first-order deformation of the free traceless theory or be removed by a local field redefinition.

On the other hand, in family (A), we have $h_*=0$ and the reduced action is free, so that the obstruction appears at the next order of the expansion in derivatives.
At fixed $t_{\mu\nu}$, the exact trace equation for a perfect square is
\[
 \bigl(a-\tfrac12\bigr)R-\bigl(b-\tfrac a2-\tfrac18\bigr)\Box h
       =u\mathcal C\,\frac{\dd\mathcal C}{\dd h}.
\]
In family (A), $h_*=0$, so that the solution starts at two derivatives. To this order, we find
\begin{equation}
\mathcal C=\frac{(a-\tfrac12)R}{u\sqrt{1+2b_2I_2/u}}+\dots .
\end{equation}
Substituting this solution gives the effective action
\begin{equation}\label{eq:Seff}
S_{\rm eff}[t]=S_{\rm kin}[t]+\frac{(a-\tfrac12)^2}{2u}\int d^4x\,\frac{R^2}{1+2b_2I_2/u}+\dots,
\end{equation}
where the omitted terms have at least six derivatives. Since $u\ne0$, the iterative elimination uses only the inverse of an algebraic coefficient at each order.
A symmetry of the action induces a symmetry of $S_{\rm eff}$ order by order, since the eliminated field satisfies its own equation.
At four derivatives, there is no cubic vertex, and the variation of the quartic term under the linear transformation is proportional to $(a-\tfrac12)^2 b_2\int R^2\,t^{\mu\nu}\dd_\mu\xi_\nu$.
On the free solutions used above, the variation of the two-derivative term by any correction multiplies $E_t^{\mu\nu}=0$, and that of the quadratic term $\int R^2$ vanishes after integration by parts because $R$ is constant.
The same choice of gauge transform in \eqref{eq:tstar} therefore gives $(a-\tfrac12)^2 b_2=0$.
The relation between $\mathcal C$ and $R$ used here holds to leading order in derivatives, since the exact trace equation also contains $\Box h$ in general.

For $a=\tfrac12$, the trace does not mix with the traceless part.
If also $b=\tfrac38$, the kinetic term is invariant under Weyl transformations, the trace is an auxiliary field whose equation is $\mathcal C=0$, and what is left is the free theory of the traceless part.
Thus, with this kinetic term, every perfect square is invariant under \eqref{eq:gtC}, and the graviton is free.
On the other hand, for $b\neq\tfrac38$, the trace has a kinetic term of its own.
In family (B), the first interaction in \eqref{eq:Sred} is then $\tfrac12(b-\tfrac38)\gamma^2(\dd_\mu I_2)^2$ at fourth order in the field.
Its variation on free solutions requires $\dd_\mu[(\Box I_2)t^{\mu\nu}]$ to be a gradient.
Here, we need different polarizations from \eqref{eq:packet}, on which $\Box I_2=0$. We take
\[
 t_{\mu\nu}={\rm diag}(0,f,-f+g,-g),\qquad
 f=\cos(x^3-x^0),\qquad g=\cos(x^1-x^0).
\]
These are transverse traceless free waves, with $\Box I_2=4f'g'$, where the primes denote derivatives with respect to the wave arguments.
The time component of the required gradient is zero, whereas the component with $\nu=1$ is $4ff'g''$ and depends on time.
This excludes family (B).

For family (A) with $b_2\ne0$, we set $t_{\mu\nu}=0$ and choose a spatially homogeneous trace with small nonzero initial value.
The traceless equations hold identically and the trace equation is a regular ordinary differential equation since $b\ne\tfrac38$.
On an interval with $h\ne0$, the block $W_{ij}=-4b_2h^2\delta_{ij}$ is invertible.
By section~\ref{sec:quad}, all six constraints are then second class, which excludes a gauge symmetry on this open set.

As a result, for the quadratic kinetic terms that are invariant under transverse diffeomorphisms, other than the Weyl-invariant one, the only quartic potentials with which the action has a gauge symmetry of the form \eqref{eq:gt} are the functions of the trace. For these potentials, the linear transformation is a symmetry.
With the Weyl-invariant kinetic term, the perfect squares are invariant as well, and the graviton is free.
Therefore, under the assumptions stated above, no such deformation gives a self-interaction of the graviton with couplings of non-negative mass dimension.

We note that the assumption that the kinetic term is quadratic is essential for the second step, but not for the first.
With terms of higher order in the field and two derivatives, whose couplings have negative dimension, the conditions can be met.
Indeed, the Einstein--Hilbert action with a function of $\det(\eta_{\mu\nu}+\kappa h_{\mu\nu})$ is invariant under the diffeomorphisms of unit Jacobian \cite{Alvarez:2006uu,Lopez-Villarejo:2010uib,Blas:2007pp}.
The determinant depends on the field through $\mathcal C=h+\kappa e_2+\kappa^2e_3+\kappa^3e_4$. When the potential is stationary at the origin and $u\ne0$, it can thus be written locally as a perfect square after subtracting the constant and redefining $\mathcal C$ analytically.
Its reduced kinetic action is that of unimodular gravity \cite{vanderBij:1981ym,Barcelo:2014mua}.

\emph{Scope.}
The assumptions exclude transformations with inverse derivatives or with infinitely many derivatives, transformations that are singular at the vacuum, and constraints on the parameter that depend on the field and cannot be brought to the form $\dd\!\cdot\!\xi=0$ by a redefinition of the parameter.
For the Fierz--Pauli kinetic term and its invertible trace rescalings, the canonical argument constrains even this last possibility without assuming a form for the symmetry.
For other kinetic terms, the corresponding constraint analysis depends on the trace sector, as in section~\ref{sec:quad}.
In addition, symmetries that act on additional fields are not covered, apart from the examples of section~\ref{sec:mixed}.

\section{Representative theories}\label{sec:actions}

Table~\ref{tab:three} compares the generic potential of section~\ref{sec:pot} with three actions that illustrate the four requirements of the Introduction.
For each action, we specify a choice of parameters that meets three of the four requirements.

\emph{Modified Fierz--Pauli theory with a potential.}
The first action is given by
\begin{equation}\label{eq:LI}
\mathcal L_{\rm I}=-\tfrac12\dd_\lambda h_{\mu\nu}\dd^\lambda h^{\mu\nu}+\tfrac b2\,\dd_\mu h\,\dd^\mu h-\tfrac12m_1^2\,h_{\mu\nu}h^{\mu\nu}+\tfrac12m_2^2\,h^2-V_3(h_{\mu\nu})-V_4(h_{\mu\nu}),
\end{equation}
where $b\neq\tfrac14$ and $V_3$ and $V_4$ are the cubic and quartic parts of \eqref{eq:V}.
For a concrete interacting example, we take $m_1=m_2=0$, $V_3=0$ and $V_4=b_3\tb{2}^2$ with $b_3\neq0$.
The propagators of all ten components decay as $1/k^2$, and the constraint count is independent of the background.
However, the same vertex that scatters gravitons gives $\mathcal M_A=-16b_3$ in \eqref{eq:MAB}, so that a null state fails to decouple.
Appendix~\ref{app:rg} gives the one-loop running, including the mass counterterms needed for more general choices of the couplings.

\emph{Fierz--Pauli theory with couplings of the trace.}
For a scalar $\phi$, the second action is given by
\begin{equation}\label{eq:LII}
\mathcal L_{\rm II}=\LFP-\tfrac u2\,h^2-\tfrac g2\,h\,\phi^2-\tfrac12\dd_\mu\phi\,\dd^\mu\phi-\tfrac12m^2\phi^2-\tfrac{\lambda}{4!}\phi^4 ,\qquad u\neq0 .
\end{equation}
This action is invariant under TDiff.
The divergence of the equations of $h_{\mu\nu}$ gives $\dd_\nu(u\,h+\tfrac g2\phi^2)=0$, so that, with vanishing boundary values, we have $h=-g\phi^2/(2u)$. Eliminating the trace shifts the quartic coupling according to
\begin{equation}
\lambda\ \longrightarrow\ \lambda-\frac{3g^2}{u}.
\end{equation}
Equivalently, for the local modes we can use the trace as the coordinate along the free gauge orbit left after quotienting by TDiff.
Its Gaussian integral has a field-independent determinant and yields the same shift.
For $m^2\geq0$ and $\lambda_{\rm eff}=\lambda-3g^2/u\geq0$, the reduced theory consists of a free graviton and a stable, perturbatively unitary scalar theory with renormalizable interactions.
Thus, the trace mediates a contact interaction between matter fields, and all amplitudes with an external graviton vanish.
A dynamical trace gives a related example. For $\Delta<0$, the theory $\LFP+\tfrac12\Delta\,\dd_\mu h\,\dd^\mu h-U(h)$ of section~\ref{sec:quad} describes a free graviton alongside a renormalizable scalar sector when $U$ is at most quartic.

\emph{Fierz--Pauli theory with its gauge-invariant completion.}
The third action, which keeps the gauge symmetry and gives up the potential, is the Einstein--Hilbert action for $g_{\mu\nu}=\eta_{\mu\nu}+\kappa h_{\mu\nu}$,
\begin{equation}\label{eq:LIII}
\mathcal L_{\rm III}=\frac{2}{\kappa^2}\sqrt{-g}\,R[g]=\LFP+O(\kappa\,h\,\dd h\,\dd h),
\end{equation}
up to a total derivative.
Diffeomorphism invariance leaves two local degrees of freedom on regular weak backgrounds.
Gravitons interact, and perturbative unitarity holds order by order in the low-energy effective theory around flat space.
However, the coupling $\kappa$ has dimension $-1$, and the theory is not renormalizable \cite{Goroff:1985th}.

\begin{table}[t]
\centering\small
\setlength{\tabcolsep}{4pt}
\begin{tabular}{@{}lcccc@{}}
\toprule
action & no strong coupling & power counting & unitarity & graviton interactions \\
\midrule
$\LFP-V$, generic $V$ & no & -- & -- & -- \\
$\mathcal L_{\rm I}$, eq.~\eqref{eq:LI} & yes & yes & no & yes \\
$\mathcal L_{\rm II}$, eq.~\eqref{eq:LII} & yes & yes & yes & no \\
$\mathcal L_{\rm III}$, eq.~\eqref{eq:LIII} & yes & no & yes & yes \\
\bottomrule
\end{tabular}
\caption{The four requirements for the examples specified in section~\ref{sec:actions}. Power counting and perturbative unitarity refer to the vacuum, with action III treated as an effective theory for the unitarity test. Dashes indicate that we do not apply the remaining tests once the ordinary vacuum expansion fails.}
\label{tab:three}
\end{table}

\section{Discussion and conclusions}\label{sec:disc}

None of the theories examined here meets all four requirements.
With a Fierz--Pauli kinetic term, a function of the trace preserves the two local degrees of freedom but leaves the graviton free.
Every other analytic potential in our class admits arbitrarily weak local solutions with additional degrees of freedom.
Making the kinetic operator non-degenerate removes this strong coupling and restores ordinary power counting for potentials of degree at most four.
In the single-tensor theories of section~\ref{sec:gf}, however, the decoupling of transverse null states and a regular massless graviton pole through one loop together exclude graviton scattering.

These results show what the analysis of the action adds to on-shell arguments.
A three-point graviton amplitude has a coupling of dimension $1-|h_1+h_2+h_3|$, hence $-1$ or $-5$ for helicities $h_i=\pm2$ \cite{Benincasa:2007xk}, and the consistency conditions on four-point amplitudes built from three-point ones likewise exclude marginal or relevant graviton interactions under the assumptions of ref.~\cite{McGady:2013sga}.
Such arguments assume a perturbative S-matrix on a positive space of physical states, whereas here the existence of that expansion and its restriction to the physical states are themselves at issue.
For example, the quartic vertex proportional to $b_4$ contains a trace, so that it is invisible in the four-graviton contact test, but two such vertices can contribute to a six-point tree amplitude by trace exchange.

\emph{Weak solutions and boundary conditions.}
The local constructions of section~\ref{sec:pot} and appendix~\ref{app:weak} give five degrees of freedom for the pseudo-linear potentials and six for every other non-trace potential.
In particular, the radial solution in appendix~\ref{app:radial} covers the purely quartic pseudo-linear theory on an open annulus.
The count is local and does not establish the well-posedness of inhomogeneous evolution.
For instance, \eqref{eq:bdot} cannot in general be used to continue a solution through a zero of $\det W_{ij}$.
It also remains open in general whether the local data with additional degrees of freedom extend to regular asymptotically flat solutions.
For families (A) and (B) with $u\neq0$, the transport equation instead selects the free branch under the decay and integrability hypotheses of section~\ref{sec:pot}, which is compatible with the local existence of the other branches.

\emph{Range of the classification.}
The seventh-order bound in section~\ref{sec:wave} assumes a single symmetric tensor, a potential of degree at most four and a prescribed spatial transverse traceless first-order field, with no additional first-order pure-gauge contribution.
Eliminating auxiliary fields can generate higher powers for which this bound fails, and section~\ref{sec:aux} gives an example in which the reduced potential is nonzero but the wave expansion still exists.
For a scalar multiplier combined with a potential, the corresponding bound is established for a constraint of degree at most two (section~\ref{sec:aux}), while several multipliers or non-scalar multipliers with degenerate equations remain unclassified.
The on-shell redundancy discussed in section~\ref{sec:hel} does not by itself fix the off-shell constraint algebra.
Our results on mixing apply to the scalar and vector couplings analysed in section~\ref{sec:mixed}, and appendix~\ref{app:dirac} checks the quadratic examples for the tensor alone.
The deformation analysis is restricted to the local, analytic transformations specified in section~\ref{sec:gauge}.

\emph{Amplitudes and matter.}
The transverse test is necessary for unitarity in the single-tensor theory, and passing it would leave the positivity and invariance of the full physical state space to be demonstrated.
In the non-degenerate class, varying the scattering angle removes the apparent exception at $\beta=2$ in the four-point test of $a_3$.
For $\beta=\tfrac23$ and $a_2\ne0$, the self-energy \eqref{eq:selfen} obstructs a regular massless pole at the order considered, although this argument does not determine the exact infrared spectrum and we have not evaluated the transverse test at order $a_2^4$.
The logarithms in \eqref{eq:b4loop} exclude $b_4$ independently of the finite terms omitted there.
A BRST construction with additional ghost fields would require a consistent gauge theory, and the constraints of ref.~\cite{Boulanger:2000rq} apply to deformations satisfying its hypotheses.

For the scalar-operator couplings in \eqref{eq:LO}, integrating out matter produces a functional of $t_{\mu\nu}t^{\mu\nu}$, whose nonlocal part at second order in these couplings is governed by a connected spectral measure.
Under the positivity and subtraction assumptions of section~\ref{sec:spectral}, the transverse test forces the projected measure to vanish, including any atom at zero.
This calculation generates no Einstein--Hilbert kinetic term.
We have not classified all derivative couplings bilinear in $h_{\mu\nu}$, cancellations between couplings to the same matter sector, or gauge symmetries acting also on matter.
Whether a gauge symmetry could emerge at long distances in a different theory remains open.

\section*{Data availability}

No experimental data were used. Programs for the constraint counts in table~\ref{tab:quad} and selected checks of the weak solutions, perturbative wave expansion, scattering amplitudes and one-loop coefficients are available from the author upon reasonable request.

\acknowledgments
\noindent\textbf{Use of generative AI.}
Claude (Anthropic) assisted with symbolic and numerical calculations, formula checks, and drafting and revision of the manuscript.
ChatGPT (OpenAI) assisted with the development and verification of arguments in sections~\ref{sec:pot}--\ref{sec:gauge} and the appendices, including the radial solution, the vector constraint analysis, the scattering-angle and spectral arguments, and the checks of the one-loop coefficients.
It also assisted with writing verification scripts and revising the text.
The author is responsible for the content of the paper.

\appendix
\raggedbottom

\section{Construction of weak solutions}\label{app:weak}

We give the details of the local construction of section~\ref{sec:six}, discuss the reduction to one coordinate and construct weak solutions for the pseudo-linear potentials of section~\ref{sec:trace}.

\subsection{Static solutions through a prescribed configuration}\label{app:static}

In the construction, we use one spatial coordinate, $x^3$, as the evolution coordinate, and let barred indices run over $0,1,2$.
The four equations $\mathcal E^{3\mu}=J^{3\mu}$ contain no second derivatives with respect to $x^3$, and thus constrain the data on $x^3=0$.
In the remaining six equations, these derivatives enter through $\dd_3^2h^{\bar\mu\bar\nu}-\eta^{\bar\mu\bar\nu}\dd_3^2h^{\bar\rho}{}_{\bar\rho}$, which can be solved for $\dd_3^2h_{\bar\mu\bar\nu}$.
On the other hand, the second derivatives of the remaining components $h_{3\mu}$, which the Fierz--Pauli equations leave undetermined, are supplied by the potential through \eqref{eq:bianchi}.

For a potential that is neither a function of the trace nor pseudo-linear, we choose a constant diagonal configuration $\bar x$ at which both $W$ and the Hessian of $V$ with respect to $h_{3\mu}$ are invertible.
The latter has the same non-degeneracy conditions as \eqref{eq:Wdiag} with the index 3 in place of 0, so that such configurations exist arbitrarily close to zero.
On the surface $x^3=0$, we take $h_{3\bar\mu}=0$, $\dd_3h_{\bar\mu\bar\nu}=0$ and a diagonal field with the constant entries of $\bar x$, except for $h^0{}_0=f(x^1)$ with $f(0)=\bar x_0$ and $f'(0)=0$.
Then, the three equations $\mathcal E^{3\bar\mu}=J^{3\bar\mu}$ hold, and the $33$ component of the field equations reduces to $-f''=v_3$.
This analytic ordinary differential equation determines $f$ locally.
The coefficients of $\dd_3 h_{3\mu}$ in \eqref{eq:bianchi} form the Hessian with respect to $h_{3\mu}$ up to nonzero row factors from the symmetric components.
It remains invertible near the spatial origin for these data and determines these derivatives on $x^3=0$.
The six equations $\mathcal E^{\bar\mu\bar\nu}=J^{\bar\mu\bar\nu}$ and the four equations $\dd_3(\dd_\mu J^{\mu\nu})=0$ now determine the second derivatives with respect to $x^3$ of all ten components, and the Cauchy--Kowalevski theorem \cite{John:1982} then gives an analytic solution near the origin.

To check the constraints off the initial surface, we first note that $\dd_\mu J^{\mu\nu}$ is independent of $x^3$ by the differentiated equations and vanishes in the initial data.
Thus, $\dd_\mu(\mathcal E^{\mu\nu}-J^{\mu\nu})=0$.
For $\nu=0,1,2$, the six evolution equations give $\dd_3(\mathcal E^{3\bar\nu}-J^{3\bar\nu})=0$.
Once these constraints hold, the same argument for $\nu=3$ preserves the $33$ component.
Uniqueness and invariance of the data under time translations and time reversal imply that the solution is static with $h_{0i}=0$.
At the origin, the field equals $\bar x$ and its first derivatives vanish.

\subsection{Solutions depending on one coordinate}\label{app:onecoord}

For a static diagonal field depending only on $x^3$, the field equations reduce to \eqref{eq:plane}.
Where $v_{33}\neq0$, one can solve $v_3=0$ locally for $x_3$ as an analytic function of the other eigenvalues and integrate the remaining three ordinary differential equations.
At the origin $v_3=0$ and $v_{33}=u$, so that this reduction is regular there for $u\neq0$.
The surface $v_3=0$ need not contain any nearby points with $\det W\neq0$, as seen in section~\ref{sec:wave}.

For fields depending only on time, $C$ and $j_i$ vanish identically.
Where $\det W\neq0$, the equations \eqref{eq:sec} determine $h_{0\mu}$ at a stationary point of $V$ with respect to these four components.
The remaining six components $h_{ij}$ obey the equations of
\begin{equation}\label{eq:hom}
L_{\rm hom}=\tfrac12\bigl(\dot h_{ij}\dot h_{ij}-\dot h_{kk}^2\bigr)-V ,
\end{equation}
with $V$ evaluated at this stationary point.
For a diagonal field, this reads $\ddot x_i=-v_i+\tfrac12(v_1+v_2+v_3)$ with $v_0=0$.
For $x_0\neq x_i$, \eqref{eq:Wdiag} gives $W_{ii}=2v_i/(x_0-x_i)$, with the original divided difference evaluated by continuity at coincident eigenvalues.
The kinetic term of \eqref{eq:hom} is indefinite, and non-trivial homogeneous fields do not decay at spatial infinity.

For either reduction, a nonzero initial $\det W$ remains nonzero locally, and any zeros on the same connected interval of analyticity are isolated.

\subsection{Local solutions for the pseudo-linear potentials}\label{app:radial}

We write $k=c_3$ and $d=c_4$, with $(k,d)\neq(0,0)$.
On an annulus about $r_0>0$, we set $r=|\mathbf x|$ and $n_i=x^i/r$, and take the static field
\[
 h_{00}=-a(r),\qquad h_{0i}=0,\qquad
 h_{ij}=b(r)(\delta_{ij}-n_i n_j)+s(r)n_i n_j .
\]
With primes denoting radial derivatives, we define
\[
 \begin{gathered}
 f=(s-b)/r-b',\qquad A=2kb+db^2,\qquad B=k(b+s)+dbs,\\
 D=k(a+b)+dab,\qquad R=kb^2+aA .
 \end{gathered}
\]
The radial and tangential eigenvalues of $A_{ij}$ in \eqref{eq:pseudoP} are $A$ and $B,B$, respectively.
Using $\dd_i n_j=(\delta_{ij}-n_i n_j)/r$, the time and radial field equations and the radial component of \eqref{eq:bianchi} give
\[
 2(f'+2f/r)=kb^2+As,\qquad 2(f-a')/r=R,\qquad Aa'=2Df .
\]
Indeed, the radial and tangential spatial sources are $R$ and $R+D(s-b)$, and $R'=Aa'+2Db'$.
Differentiating the radial equation and using conservation gives the tangential equation
\[
 f'+f/r-a''-a'/r=k(ab+as+bs)+dabs .
\]
The mixed time-space equations vanish identically.
With $F(a,b)=RA/[2(A-2D)]$ we obtain a first-order system for $a,b$,
\[
 \begin{aligned}
 f&=rF,\qquad a'=2DrF/A,\qquad s=b+rb'+r^2F,\\
 (2F_b-A)rb'&=kb^2+Ab-6F+Ar^2F-2rF_a a' .
 \end{aligned}
\]
In \eqref{eq:Jdef}, we have $w_i=w n_i$, so that
\[
 w=A'+2(A-B)/r=-2(k+db)f,\qquad
 \mathcal J=A^2/2-2AB+w'+2w/r-2w^2/A .
\]

We set $a(r_0)=b(r_0)=\epsilon$ and take $L=k\epsilon$ for $k\neq0$ and $L=d\epsilon^2$ for $k=0$.
At the initial point, we have $A=D$, $F=-R/2$ and $F_b=-A-R(k+d\epsilon)/A$.
Substituting for $b'$ and using the time equation to evaluate $w'$ gives, as $\epsilon\to0$,
\[
 \left(\frac A L,\frac{r_0 b'}{\epsilon},\frac B L,
       \frac{2F_b-A}{L},\frac{\mathcal J}{L^2}\right)_{r_0}
 \longrightarrow
 \begin{cases}
 (2,-4/3,2/3,-9,-1) & k\neq0,\\
 (1,-4/5,1/5,-5,-9/10) & k=0 .
 \end{cases}
\]
In the variables $a/\epsilon,b/\epsilon$, the coefficients $A/L$, $(A-2D)/L$ and $(2F_b-A)/L$ have nonzero limits at the initial point.
The function $F/(\epsilon L)$ is analytic near the scaled data, so that the rescaled system is regular even at $\epsilon=0$.
The same scaling gives regular expressions for $s/\epsilon$, $B/L$ and $\mathcal J/L^2$.
Local existence and continuous dependence therefore give a common smaller annulus on which the fields and their first derivatives tend to zero, with $\det(A_{ij})=AB^2\neq0$ and $\mathcal J\neq0$ for sufficiently small nonzero $\epsilon$.
Thus, every nonzero pseudo-linear potential admits weak local solutions with five degrees of freedom.

\section{Constraint counts for the quadratic examples}\label{app:dirac}

We describe how to reproduce table~\ref{tab:quad} directly from the quadratic Lagrangian.
We consider a nonzero spatial momentum along the third axis.
In one real Fourier sector, we take $h_{\mu\nu}$ proportional to $\cos(kz)$ if an even number of its indices equal 3, and to $\sin(kz)$ otherwise.
A translation by a quarter wavelength gives the other sector with the same count.
Let $q$ be the ten independent real amplitudes and $v=\dot q$.
After spatial averaging and removal of an overall positive factor, we write
\[
 L_k=\tfrac12v^{\mathsf T} Mv+v^{\mathsf T} Bq+\tfrac12 q^{\mathsf T} Cq ,
 \qquad M=M^{\mathsf T},\quad C=C^{\mathsf T}.
\]
The Euler--Lagrange equations and the definition of $v$ give $E\dot X=KX$, with
\[
 X=\binom{q}{v},\qquad E=\begin{pmatrix}\mathbf 1&0\\0&M\end{pmatrix},
 \qquad K=\begin{pmatrix}0&\mathbf 1\\ C&B^{\mathsf T}-B\end{pmatrix}.
\]
For singular $M$, the initial data must satisfy algebraic constraints.
We start with $U=\mathbf 1_{20}$ and represent the current space of data as $X=Uy$.
Evolution tangent to this space exists only if $KUy$ lies in the image of $EU$.
Letting the columns of $N$ span $\ker\bigl((EU)^{\mathsf T}\bigr)$, we replace $U$ by $UT$, where the columns of $T$ form a basis of $\ker(N^{\mathsf T}KU)$, and iterate until the dimension no longer changes.
At this point, every admissible datum has a tangent evolution.

Since $p=Mv+Bq$, the columns of $P$ below span the corresponding phase-space data.
With the canonical symplectic matrix $J$, we have
\[
 P=\begin{pmatrix}\mathbf 1&0\\ B&M\end{pmatrix}U,\qquad
 J=\begin{pmatrix}0&\mathbf 1\\-\mathbf 1&0\end{pmatrix},\qquad
 2d=\operatorname{rank}(P^{\mathsf T}JP).
\]
Here, $d$ is the number of canonical pairs, i.e. of degrees of freedom, after quotienting by the null directions of the restricted symplectic form.
The number of first-class constraints is $F=\operatorname{rank}P-2d$.
The codimension of the constraint surface then gives $S=20-2F-2d$ second-class constraints.
The signs of the quadratic energy follow from the inertia of $U^{\mathsf T}\operatorname{diag}(-C,M)U$, with null directions from the redundant variables and gauge freedom discarded.

The checks use exact rational arithmetic at $k=1$ and $5/3$ in fixed units, with the trace coefficient $u$ or the squared Fierz--Pauli mass set to one where present.
For the two non-degenerate ranges with $\beta=a=0$, we take $b=1/2$ and $0$.
These evaluations check the representative cases in the table, while the arguments for continuous parameter ranges are given in the main text.

\section{One-loop renormalization of the modified Fierz--Pauli theory}\label{app:rg}

We compute the one-loop running of the potential in \eqref{eq:Lrho}.
With the field-space metric $G=\mathbf 1-b\,\eta\,\eta$, the one-loop effective potential gives $\mu\,dV/d\mu=(32\pi^2)^{-1}{\rm tr}[(G^{-1}V'')^2]$.
One can evaluate this invariant polynomial on a diagonal background with distinct eigenvalues $x_i$ of $h^\mu{}_\nu$.
Let $V_i=\dd V/\dd x_i$, $H_{ij}=\dd_i\dd_j V$ in these variables, and $\mathbf e=(1,1,1,1)^{\mathsf T}$.
On the diagonal subspace, the inverse metric is $D=\mathbf 1+(r-1)\mathbf e\mathbf e^{\mathsf T}/4$, where $r=1/(1-4b)$.
Each off-diagonal variation mixes two eigenvectors, giving the divided difference $(V_i-V_j)/(x_i-x_j)$ in the metric-raised Hessian.
Thus
\[
 {\rm tr}[(G^{-1}V'')^2]={\rm tr}[(DH)^2]
 +\sum_{i<j}\left(\frac{V_i-V_j}{x_i-x_j}\right)^2 .
\]
Projecting the result onto the five quartic invariants of \eqref{eq:V}, we obtain
\begin{equation}\label{eq:beta}
\begin{aligned}
32\pi^2\beta_{b_1}&=2304r^2b_1^2+960r^2b_1b_2+192r^2b_1b_3+144r^2b_1b_4+4(25r^2-8r+9)b_2^2\\&\quad+8(r-1)(5r+1)b_2b_3+6(5r^2-4r+9)b_2b_4+8b_2b_5+4(r-1)^2b_3^2\\&\quad+6(r-1)^2b_3b_4+\tfrac94(r^2-2r+5)b_4^2,\\
32\pi^2\beta_{b_2}&=768r^2b_1b_2+384r^2b_1b_3+576r^2b_1b_4+288r^2b_1b_5+32r(5r+4)b_2^2\\&\quad+16(7r^2+8r+11)b_2b_3+48r(3r+1)b_2b_4+4(15r^2-12r+19)b_2b_5\\&\quad+16(r-1)(r+3)b_3^2+12(3r^2+2r+5)b_3b_4+4(3r^2-6r+7)b_3b_5\\&\quad+18(r^2+2)b_4^2+3(3r^2-6r+19)b_4b_5,\\
32\pi^2\beta_{b_3}&=64r^2b_2^2+64r^2b_2b_3+96r^2b_2b_4+48r^2b_2b_5+16(r^2+17)b_3^2+48r^2b_3b_4\\&\quad+8(3r^2+19)b_3b_5+18r(2r-1)b_4^2+36r(r-1)b_4b_5+3(3r^2-6r+11)b_5^2,\\
32\pi^2\beta_{b_4}&=192r\,b_2b_4+192r\,b_2b_5+96(r+1)b_3b_4+96(r-1)b_3b_5+72r\,b_4^2\\&\quad+24(3r+4)b_4b_5+32b_5^2,\\
32\pi^2\beta_{b_5}&=192b_3b_5+72r\,b_4^2+144r\,b_4b_5+8(9r+8)b_5^2 .
\end{aligned}
\end{equation}
Here, the de Donder case $b=\tfrac12$ corresponds to $r=-1$.
Two checks are available.
First, for $b_1$ alone, the coefficient is that of a single scalar, $144\,(\eta\!\cdot\!G^{-1}\!\cdot\!\eta)^2=2304r^2$.
Second, for the quartic $g\,(\tb{2}-b\,h^2)^2$, which is invariant under the pseudo-orthogonal group of $G$, we find $32\pi^2\beta_g=288g^2$ for all $b$, which is the value $16(N+8)g^2$ of the $O(N)$ model with $N=10$.
For all $b$, the trace potential $b_2=\dots=b_5=0$ is invariant under the flow, and around it the deviations $b_3$, $b_4$, $b_5$ do not run at linear order.
The leading principal minors of the quadratic form $32\pi^2\beta_{b_3}$ in the ordered variables $(b_2,b_3,b_4,b_5)$ are
\[
 64r^2,\qquad 17408r^2,\qquad -313344r^3,\qquad -3686400r^3 .
\]
The form is indefinite for $r>0$ and positive definite for $r<0$.
In the latter case, $b_3$ increases with $\ln\mu$ away from the trace subspace.
This monotonicity alone does not determine attraction to that subspace.
For instance, the invariant quartic above with $g>0$ approaches the free point in the infrared at one loop.
In particular, the coupling $b_2$ of the family \eqref{eq:tr} generates $b_3$, with the coefficient $64r^2$, so that the family that passes the transverse test at tree level is not closed under renormalization.

We can now ask whether the quartic couplings that pass the tree-level transverse test form an invariant subspace.
On the surface $b_3=b_4=b_5=0$, which is the quartic part of \eqref{eq:tr}, \eqref{eq:beta} gives
\begin{equation}\label{eq:betasurf}
32\pi^2\beta_{b_3}=64\,r^2b_2^2,\qquad \beta_{b_4}=\beta_{b_5}=0,\qquad 32\pi^2\beta_{b_2}=768\,r^2b_1b_2+32\,r\,(5r+4)\,b_2^2 ,
\end{equation}
so that the flow leaves the surface unless $b_2=0$, and $b_2=0$ is preserved.
Therefore, within the quartic potential, the functions of the trace are the only family that passes the transverse test at tree level and is invariant under the one-loop flow.
The flow is also consistent with the amplitude of section~\ref{sec:loop}.
Since $\dd\mathcal{B}/\dd\ln\mu=2$, the dependence on $\mu$ of the one-loop term \eqref{eq:bubble} is $2\times256\,r^2b_2^2/16\pi^2$, and it is cancelled by that of the tree term $-16\,b_3(\mu)$ of \eqref{eq:MAB}, which is $-16\times64\,r^2b_2^2/32\pi^2$.
On the other hand, no choice of $b_3(\mu)$ removes the non-polynomial part of \eqref{eq:bubble}.
For the general kinetic term, $r$ is given by \eqref{eq:D0R}, so that the coefficient $64\,r^2$ vanishes at $\beta=\tfrac23$. In this case, $b_4$ drives the flow away from the surface that passes the test at tree level, as shown in \eqref{eq:beta23}.

Returning to \eqref{eq:Lrho}, we can use the same effective potential to find the running of the lower-degree terms.
For the potential \eqref{eq:V} supplemented by $\tau\,h+\tfrac w2\tb{2}$, and for general $b$, we obtain
\begin{equation}\label{eq:flow2}
\begin{aligned}
16\pi^2\mu\frac{dw}{d\mu}&=2r\,(4a_2+3a_3)^2+36a_3^2+2r^2(4u+w)(8b_2+4b_3+6b_4+3b_5)\\
&\quad+(88b_3+38b_5)\,w,\\
32\pi^2\mu\frac{d\tau}{d\mu}&=3r^2(4u+w)(16a_1+4a_2+a_3)+9\,(4a_2+3a_3)\,w .
\end{aligned}
\end{equation}
Here, the combination $r(4u+w)$ is the mass squared of the trace.
For a function of the trace, the first line vanishes at $w=0$, and the traceless components stay massless.
On the other hand, for the family \eqref{eq:tr}, it is $64r^2u\,b_2$ at $w=0$, which shows that with $u\neq0$ the coupling $b_2$ generates a mass for the traceless components as well.
In the notation of \eqref{eq:LI}, we have $w=m_1^2$ and $u=-m_2^2$.

\bibliographystyle{JHEP}
\bibliography{references}

\end{document}